\documentclass[11pt,a4paper]{article}

\def\proofcommit{341f3b2552e00b1f947ebc34538823625f095c9d}
\def\PalomarURL{https://palomar-registry.org/entry?id=PALOMAR-2026-12-19-000131\&version=2}

\usepackage[margin=28mm,top=27mm,bottom=29mm,headheight=14pt]{geometry}
\usepackage[T1]{fontenc}
\usepackage{lmodern}
\usepackage{array}
\usepackage{amsmath,amssymb,mathtools,amsthm,enumitem,booktabs}
\usepackage{microtype}
\usepackage{tikz}
\usetikzlibrary{arrows.meta,calc,positioning,decorations.pathreplacing,patterns}
\usepackage[font=small,labelfont=bf,labelsep=period]{caption}
\usepackage{fancyhdr,placeins}
\usepackage{hyperref}
\usepackage{bookmark}
\definecolor{pine}{HTML}{006B66}
\definecolor{wine}{HTML}{AA3D2D}
\definecolor{sea}{HTML}{18588D}
\definecolor{ink}{HTML}{19212B}
\hypersetup{colorlinks=true,linkcolor=black,citecolor=pine,urlcolor=sea,
 pdftitle={Weighted Triangle-Free 2-Matchings},pdfauthor={Tobias M\"omke},
 pdfsubject={Combinatorial optimization},
 pdfkeywords={triangle-free 2-matchings, 2-factors, linear programming, Lean}}
\newtheorem{theorem}{Theorem}
\newtheorem{lemma}[theorem]{Lemma}
\newtheorem{proposition}[theorem]{Proposition}
\newtheorem{corollary}[theorem]{Corollary}
\newtheorem{claim}{Claim}[section]
\theoremstyle{definition}

\newtheorem{example}[theorem]{Example}
\newcommand*{\releaseurl}{https://github.com/tmoemke/trianglefree-lean}
\newcommand*{\leanfile}[2]{\href{\releaseurl/blob/\proofcommit/#1.lean}{\texttt{#2}}}
\newcommand*{\lean}[1]{\href{\releaseurl/blob/\proofcommit/TriangleFree/#1.lean}{\mbox{\textsf{#1}}}}
\DeclareMathOperator{\cone}{cone}
\DeclareMathOperator{\conv}{conv}

\newcommand{\E}{\mathbb E}
\setlist{itemsep=2pt,topsep=5pt,parsep=0pt,leftmargin=*}
\allowdisplaybreaks[1]
\tikzset{pt/.style={circle,inner sep=0pt,minimum size=4pt,fill=ink},
 op/.style={circle,inner sep=0pt,minimum size=5.5pt,draw=ink,line width=.8pt,fill=white},
 treeedge/.style={draw=ink,line width=1.1pt},spoke/.style={draw=pine,line width=1pt},
 old/.style={draw=wine,line width=1.3pt},new/.style={draw=sea,densely dashed,line width=1.25pt},
 chord/.style={draw=wine,dashed,line width=1.15pt},
 lab/.style={font=\small,fill=white,inner sep=1.4pt},
 arr/.style={-{Stealth[length=2.2mm,width=1.6mm]}},
 boxgate/.style={rectangle,draw=ink,line width=.8pt,rounded corners=1.5pt,
 fill=white,minimum width=11mm,minimum height=7mm,inner sep=1.3pt}}
\begin{document}
\title{\vspace{-2.15em}\bfseries Weighted Triangle-Free 2-Matchings}
\author{Tobias M\"omke\\[3pt]
  \small Department of Computer Science, University of Augsburg, Germany\\
  \small\href{mailto:moemke@informatik.uni-augsburg.de}{\texttt{moemke@informatik.uni-augsburg.de}}}
\date{\vspace{-.58em}\small December 26, 2026}
\maketitle
\vspace{-1.3em}
\begin{abstract}
A simple $2$-matching is a collection of vertex-disjoint paths and
cycles. In 1984, Hartvigsen gave a polynomial-time algorithm for
finding a triangle-free $2$-matching of maximum cardinality and
conjectured that the weighted problem can also be solved in polynomial
time. We prove this conjecture for arbitrary simple graphs. We also
find a maximum-weight triangle-free $2$-factor or decide that none
exists. For arbitrary real weights both algorithms use a polynomial
number of exact additions, subtractions and comparisons with zero.
For rational weights they are strongly polynomial.

Our main result is a polynomial-size extended formulation for the
cone of feasible directions at any given triangle-free $2$-matching.
Optimizing over a section of this cone allows us to maximize the
gain per edge changed. The main difficulty is that an edge may
belong to arbitrarily many triangles. We show that if we forbid an
inclusion-minimal family of triangles that preserves the optimum,
the edges shared by these triangles form a forest. We use this
structure to prove that the formulation gives exactly the desired
cone.

We verify in Lean that the same system describes the cone over
the rationals and the reals. We also verify the reduction from real
to integer weights and polynomial time and space bounds for
optimization and strong separation on rational inputs.
\end{abstract}

\section{Introduction}

Let $G=(V,E)$ be a simple undirected graph with edge weights
$w\colon E\to\mathbb R$. A \emph{$2$-matching} is a set $M\subseteq E$
such that each vertex is incident to at most two edges of $M$.
We call $M$ \emph{triangle-free} if no three of its edges form a
triangle. Thus we may use two edges of a triangle and all four
edges of a four-cycle. A $2$-matching in which every vertex has
degree two is a \emph{$2$-factor}.

We seek a triangle-free $2$-matching $M$ of
maximum weight $w(M)=\sum_{e\in M}w_e$. Cornu\'ejols and
Pulleyblank~\cite[Sections~4 and~5]{CP} gave a polynomial-time
algorithm for the variant in which an edge may be used twice.
They asked whether the problem can also be solved in polynomial
time if each edge may be used only once. For this variant,
Hartvigsen~\cite{Hartvigsen} solved the cardinality case and
conjectured that the weighted problem is in~P~\cite[p.~30]{Hartvigsen}.
We prove this conjecture.

Let $\mathcal M$ be the family of triangle-free $2$-matchings of $G$.
We identify an edge set with its incidence vector and write
$P=\conv\{\chi^M:M\in\mathcal M\}$. Fix $M\in\mathcal M$.
A vector $y\in\mathbb R^E$ is a \emph{feasible direction} at $M$ if
$M+\varepsilon y\in P$ for some $\varepsilon>0$. For instance,
the direction $N-M$ towards $N\in\mathcal M$ has a $1$ on each
edge we insert, a $-1$ on each edge we delete and a zero elsewhere.
These differences generate the cone of feasible directions at $M$.

\begin{theorem}\label{thm:main}
For every fixed integer $k\ge462$, given $G$ and $M\in\mathcal M$,
we can construct in polynomial time the homogeneous linear system
of Section~\ref{sec:formulation} with integer coefficients of absolute
value at most $k$. Its projection onto the edge coordinates satisfies
\[
           C_k(M)=\cone(P-M)
                 =\cone\{N-M:N\in\mathcal M\}.
\]
Over $\mathbb Q$ the same system projects onto the set of all
nonnegative rational combinations of these differences.
\end{theorem}

\begin{corollary}\label{cor:algorithm}
For arbitrary real edge weights we can find a maximum-weight
triangle-free $2$-matching. We can also find a maximum-weight
triangle-free $2$-factor or decide that none exists. The number of
exact additions, subtractions and comparisons with zero on the
weights and the number of bit operations on discrete data are
polynomial in $|V|+|E|$.

For rational weights the algorithms are strongly polynomial.
In the bit model, optimization and strong separation for both
polytopes take polynomial time and space. At a rational query point
outside either polytope we obtain a strictly violated inequality
with integer coefficients.
\end{corollary}

Consider the Traveling Salesman Problem (TSP) on a complete graph
with at least four vertices. A tour is a connected $2$-factor.
Dropping connectivity gives the minimum-cost $2$-factor problem.
We can strengthen this relaxation by excluding the shortest subtours,
the triangles. By Corollary~\ref{cor:algorithm}, applied to the
negated costs, we can still solve it in polynomial time.

For example, take two groups of three vertices with cost one within
each group and cost $c>1$ between groups. The cheapest $2$-factor
consists of the two triangles and costs six. A triangle-free
$2$-factor is already a tour and must cross between the groups at
least twice. Its minimum cost is $4+2c$.

\subsection{How to use the cone}

How much do we lose by describing the cone at $M$ instead of the
whole polytope? Consider a triangle and let $M=\varnothing$.
Each single edge is feasible, so the cone is the entire nonnegative
orthant. It contains $(1,1,1)$, although the triangle is forbidden.
Indeed, $(1/3,1/3,1/3)$ is the average of the three single-edge
vectors, so we can move part of the way in this direction.

The cone still tells us whether $M$ is optimal. Indeed, there is
a direction $y$ with $w\cdot y>0$ if and only if one of the
generators $N-M$ has positive gain. If $M$ is not optimal, we
choose $N\in\mathcal M\setminus\{M\}$ maximizing the gain per edge
changed,
\[
                        \frac{w(N)-w(M)}{|M\triangle N|}.
\]
If the gap to the optimum is $\gamma$, taking an optimum for $N$
gives a ratio of at least $\gamma/|E|$. A step attaining the best
ratio changes at least one edge and hence closes at least a
$1/|E|$ fraction of the gap.

How can we find such a step? Since $M$ is fixed, an edge in $M$
can only be deleted and an edge outside $M$ can only be inserted.
Thus for $d=N-M$ we have
\[
 |M\triangle N|=\sum_{e\notin M}d_e-\sum_{e\in M}d_e.
\]
The right-hand side is a linear function of the coordinates of $d$.
We maximize $w\cdot y$ over the cone subject to the single equation
$\sum_{e\notin M}y_e-\sum_{e\in M}y_e=1$. Every nonzero generator
meets this section after scaling by the reciprocal of the number of
edges changed. Every point of the section is a convex combination
of these scaled generators. Thus the LP gives the best ratio.
Even so, on the triangle with unit weights an optimal LP solution
may have all three edges in its support. In Section~\ref{sec:algorithm}
we show how to recover a matching attaining the best ratio by
successively fixing coordinates to zero.

\paragraph{Why is the cone easier to describe?}
Suppose we can partition $M\triangle N$ into two nonempty sets
$A$ and $B$ such that $N_1=M\triangle A$ and $N_2=M\triangle B$
are both triangle-free $2$-matchings. Then
\[
                   N-M=(N_1-M)+(N_2-M).
\]
A cone containing both summands already contains their sum.
For example, if $M$ is empty and $N$ consists of two disjoint
edges, we obtain $N$ by adding the two single-edge vectors.
No convex combination of these vectors and $M$ gives $N$.

Each of the two changes affects fewer edges. Repeating the argument,
we see that it suffices to represent the directions $N-M$ for
\emph{indecomposable} pairs, those for which no such partition
exists. We can also see this directly from the objective. The gain
per edge changed for $N$ is the weighted average of the two ratios
for $N_1$ and $N_2$, with weights $|A|$ and $|B|$. One of the two
smaller changes therefore does at least as well.

What do we gain by restricting ourselves to these pairs?
In $M\cup N$, group the triangles into components by linking two
triangles whenever they share an edge. For an indecomposable pair,
each such component has at most $13$ vertices
(Appendix~\ref{sec:structure}). There is no such bound for the
triangles of the input graph.

This observation suggests the following LP. At each vertex we ask
which of its incident edges belong to $N$. For every set of at
most $k$ vertices we specify a distribution on the answers. Two
distributions have to agree on the vertices common to the two sets.
For an indecomposable pair, once we find a triangle we can
explore its whole component by asking at most $13$ questions.
The bound applies to each component separately, even if the
change from $M$ to $N$ affects arbitrarily many edges. Section~\ref{sec:tests} describes the additional
information we ask for and the four tests we impose on the answers.

\subsection{How to account for overlapping triangles}\label{sec:local-example}

Can we put the local distributions together to obtain a distribution
on $2$-matchings? Consider a graph consisting of $k+1$ disjoint
edges and let $M=\varnothing$. Suppose the queried vertices meet
$t\le k$ edges. For each of these edges give probability $1/k$ to
selecting just this edge, and with probability $1-t/k$ select none.
These distributions agree on their intersections. Yet in any joint
distribution we could select at most one edge, since we can ask
about any two edges together. The expected number of selected
edges would have to be $(k+1)/k$, a contradiction.
The individual edge probabilities alone cause no difficulty here.
Selecting each edge independently with probability $1/k$ gives
the same marginals, but allows two edges to be selected together.

Let $x_e$ be the probability that edge $e$ is selected, as given
by the answer at either endpoint. To prove the reverse inclusion
$C_k(M)\subseteq\cone(P-M)$ it suffices to show that $x-M$
belongs to the cone. Otherwise a separating linear function $w$
would give $w\cdot(x-M)>0$ while
$w\cdot(N-M)\le0$ for every $N\in\mathcal M$. In other words, $M$
would be optimal for $w$, yet the LP would claim an improvement.
We show that this is impossible.

Fix such weights. Starting with all triangles forbidden, allow
one triangle at a time as long as the optimum stays the same.
Allowing any one of the remaining triangles now increases the
optimum. Thus we have singled out a family of triangles by their
effect on the optimum. We use this family only in the proof.
The description of the cone is independent of the weights.

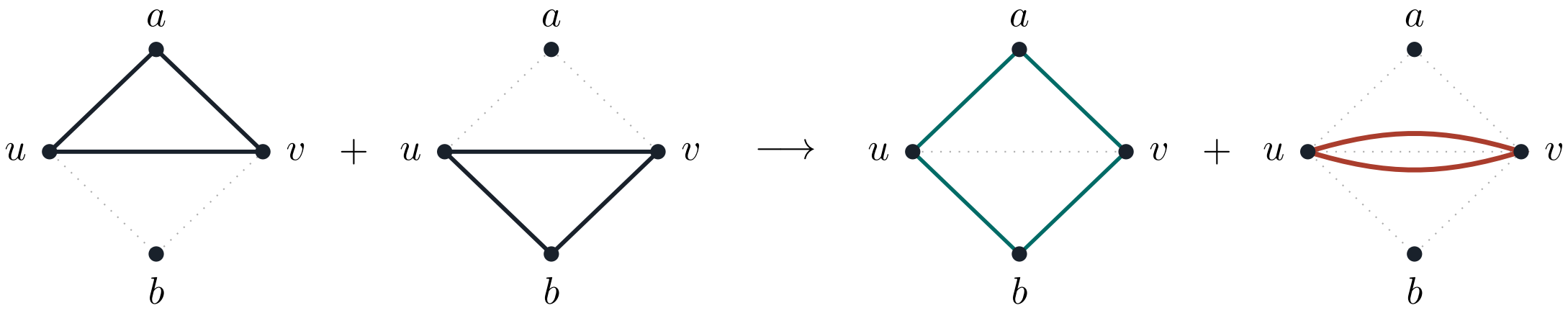
\begin{figure}[htbp]
\centering
\begin{tikzpicture}[font=\small,x=1cm,y=1cm]
\foreach \x/\k in {0/1,3.63/2,7.93/3,11.56/4}{
 \begin{scope}[xshift=\x cm]
 \coordinate (u) at (0,0); \coordinate (v) at (1.96,0);
 \coordinate (a) at (.98,.94); \coordinate (b) at (.98,-.94);
 \draw[gray!65,thin,dotted] (u)--(a)--(v)--(b)--cycle (u)--(v);
 \ifnum\k=1 \draw[treeedge] (u)--(a)--(v)--cycle;\fi
 \ifnum\k=2 \draw[treeedge] (u)--(b)--(v)--cycle;\fi
 \ifnum\k=3 \draw[spoke] (u)--(a)--(v)--(b)--cycle;\fi
 \ifnum\k=4 \draw[old] (u) to[bend left=17] (v) to[bend left=17] (u);\fi
 \foreach \p/\pos in {u/left,v/right,a/above,b/below}
    \node[pt,label=\pos:$\p$] at (\p) {};
 \end{scope}}
\node at (2.795,0) {$+$}; \node at (6.76,0) {$\longrightarrow$};
\node at (10.725,0) {$+$};
\end{tikzpicture}
\caption{Two triangles sharing an edge. On the right we obtain a
four-cycle and two copies of $uv$. The latter are used only to compare
weights. The other edges of the two solutions are omitted.}
\label{fig:two}
\end{figure}

Consider two remaining triangles $uva$ and $uvb$ sharing the edge
$uv$, as in Figure~\ref{fig:two}. An optimum when we allow $uva$
must contain all three edges of $uva$, since otherwise its weight
could not have increased. Similarly we get a second solution
containing $uvb$. Their combined weight exceeds twice the old
optimum. Thus we cannot redistribute their edges into two solutions
avoiding all the remaining triangles. What goes wrong? The four
edges incident to $a$ or $b$ in the figure form a four-cycle,
which we could put into one solution. This leaves us with two copies of
$uv$ for the other solution.

How much would we gain if we could use $uv$ twice? Write $z(uv)$
for the loss in optimum weight on deleting $u$ and $v$. Using two
copies of $uv$ leaves us free to take an optimum in the remaining
graph, so the gain is $2w_{uv}-z(uv)$. If $D_K$ denotes the gain
from allowing just the triangle $K$, we prove in Lemma~\ref{lem:shared}
that
\[
                     2w_{uv}-z(uv)\ \ge\ D_{uva}+D_{uvb}.
\]
The figure suggests this inequality. To prove it we have to take
care of the edges outside the figure, in particular those incident
to $a$ and $b$.

In Section~\ref{sec:prices} we use such comparisons to prove that the
shared edges form a forest. We then distribute the loss from deleting
a tree among its vertices (Section~\ref{sec:tree}). This allows us to
replace the triangles on the tree by simpler constraints without
changing the optimum (Section~\ref{sec:book}).

\subsection{How to bound the gain}

Even if the change proposed by the LP looks feasible at every
vertex, an odd cut may prevent the change, as happens already
for perfect matchings. Theorem~\ref{thm:dual} gives a generalization
of the odd cut inequalities to systems in which a vertex can assign
a rational value to each allowed subset of its incident edges. The values
have to satisfy an exchange property. For a feasible system with $m'$
edges, at most $2m'$ parity inequalities suffice to certify the
optimum. Moreover, at each vertex the sets on which we test parity
form a laminar family, that is, any two are disjoint or one
contains the other. We prove this result in Appendices~\ref{sec:dual} and~\ref{sec:restore}.

Why is laminarity useful? Consider a set of edges that we want to
change at a vertex. Suppose that two of these edges cross an odd
cut. Changing either of them changes the parity on the cut, whereas
changing both together preserves it. A laminar family allows us to
group the changes so as to account for all its parity requirements
at once (Lemma~\ref{lem:cycles}).

There is one difficulty with this approach. An edge has two ends,
and the two ends may require different groupings. In particular,
if we know how much we gain by changing two edges together at one
end, how much of this gain should we attribute to each edge? In
Section~\ref{sec:compare} we assign a price to each individual
change before forming the groups. We show that these prices add up
to the improvement claimed by the LP, contradicting the upper bound
from the parity inequalities.

The forest property gives no bound on the number of shared edges
incident to a vertex. We therefore cannot afford to ask for the
star at the far end of every such edge. In Section~\ref{sec:final}
we show that $154$ questions suffice to determine the contribution
of one tree edge, including the payments to adjacent edges. We need
to compare two such contributions after conditioning on a third
observation of the same size. This gives $k=3\cdot154=462$.

\subsection{Related work}

Hartvigsen~\cite{HartvigsenFactors} later gave a different algorithm
for the cardinality problem and for finding a triangle-free $2$-factor. Paluch~\cite{Paluch}
proposed a different augmenting path algorithm for the cardinality
problem. Bosch-Calvo, Grandoni and Jabal Ameli~\cite{BGJA} studied
a local search approximation scheme for this problem.
Paluch~\cite[Theorem~1]{Paluch} and Kobayashi and
Noguchi~\cite[Theorem~1]{KN} gave decompositions of the symmetric
difference of two triangle-free $2$-matchings. We need to switch
\emph{any} subcollection of the parts simultaneously, keeping the
degrees between the two original degrees at each vertex. In
Section~\ref{sec:reservations} we explain how this follows from
the decomposition of Kobayashi and Noguchi for a prescribed family
of forbidden triangles. We also give a direct proof.

Hartvigsen~\cite[Section~1.1]{HartvigsenFactors} credits
Vornberger~\cite{Vornberger} with a polynomial-time algorithm for
weighted triangle-free $2$-factors in cubic graphs. Hartvigsen
and Li~\cite{HL07} noted that the reduction extends to subcubic
graphs. For weighted $2$-matchings in
subcubic graphs, Hartvigsen and Li~\cite{HL07,HL} gave a polyhedral
description and a strongly polynomial algorithm. Other algorithms
for this case were given by Kobayashi~\cite{Kobayashi10} and Paluch
and Wasylkiewicz~\cite{PW}. B\'erczi~\cite{Berczi} extended the
polyhedral description to $b$-matchings with a prescribed family of
forbidden triangles when each vertex on such a triangle has degree
at most three and capacity two. Kobayashi~\cite{Kobayashi} gave a polynomial-time algorithm for
arbitrary degrees and an edge-disjoint family of forbidden triangles.
For arbitrary graphs, Bosch-Calvo, Grandoni, Kobayashi and
Noguchi~\cite{BGKN} gave a polynomial-time approximation scheme
for the weighted problem. For weighted triangle-free $2$-factors,
Vercesi and Buchanan~\cite{VB} obtained a running time of
$2^t n^{O(1)}$, where $t$ is the number of triangles and $n$ the
number of vertices.

Triangle-free $2$-factors have been used in approximation algorithms
for $(1,2)$-TSP. Papadimitriou and Yannakakis~\cite{PY} and
Adamaszek, Mnich and Paluch~\cite{AMP} start from a minimum-cost
triangle-free cycle cover. Here the cost of a cover is twice the
number of vertices minus the number of edges of length one in the
cover. Thus it suffices to maximize the number of such edges.
A different use of $2$-matchings in this context is to find one
with few components in the support of an optimal solution to the
subtour LP~\cite{MM}.

One can also ask which degree sequences occur.
Cunningham~\cite{Cunningham}
showed that the degree sequences of triangle-free $2$-matchings form
a jump system in the sense of Bouchet and Cunningham~\cite{BC}.
Kobayashi~\cite{Kobayashi14} showed that the optimum weight as a
function of the degree sequence is $M$-concave in the sense of
Murota~\cite{Murota06}. The difficulty is to evaluate this function.
Even at the all-twos vector we have to solve the weighted $2$-factor
problem. Theorem~\ref{thm:main} works directly with the edge variables.

\paragraph{Formal verification.}
In Lean~\cite{Lean} we prove Theorem~\ref{thm:main} over both
$\mathbb Q$ and $\mathbb R$. For rational inputs we verify two
deterministic multitape Turing machines, one for optimization and
one for strong separation. Their polynomial time and space bounds
include constructing and solving the linear programs. For real
weights we verify the reduction to integer objectives, including
the preservation of all optimal solutions. Appendix~\ref{sec:formal}
gives the algorithms and identifies the corresponding Lean theorems.

\paragraph{Use of AI.}
Over several months I provided OpenAI's ChatGPT with mathematical
background on the problem and directed the search for a proof.
I used ChatGPT extensively in obtaining the result, formalizing
the proof in Lean and writing this paper. I reviewed the introduction
and the theorem statements and checked critical steps of the argument.
For the correctness of the formalized results I rely on the proofs
checked by Lean. I take responsibility for the entire paper.
\clearpage
\pdfbookmark[1]{Guide to the proof}{proofguide}
\markboth{Guide to the proof}{Guide to the proof}
\section*{Guide to the proof}
The two inclusions in Theorem~\ref{thm:main} use different families
of triangles.

\smallskip
\noindent$\boldsymbol{\cone(P-M)\subseteq C_k(M)}$.
Fix a pair $M,N$ for which the change from $M$ to $N$ cannot be
split into two feasible changes. The triangles in $M\cup N$ form
small components under edge sharing. This allows us to represent
the direction $N-M$ in the LP.

\smallskip
\noindent$\boldsymbol{C_k(M)\subseteq\cone(P-M)}$.
Suppose the LP gives a direction outside $\cone(P-M)$.
A separating weight function makes $M$ optimal and gives the
proposed direction positive gain. Among
such weights take one maximizing the number of optimal matchings.
Keep a minimal family of forbidden triangles preserving the optimum.
Its shared edges form a forest. We use this forest to show that
the claimed gain is at most zero.

\subsection*{Where to find the arguments}
\begingroup
\newcommand{\entry}[2]{\noindent
\makebox[2.55em][l]{\textbf{\ref{#1}}}\hyperref[#1]{#2}\dotfill
\makebox[1.8em][r]{\pageref{#1}}\par}
\setlength{\parskip}{3.5pt}
\entry{sec:lp}{The algorithm and the local linear program}
\entry{sec:certificate}{Parity inequalities and a certificate of optimality}
\entry{sec:prices}{Why the edges shared by indispensable triangles form a forest}
\entry{sec:tree}{How much is lost on deleting a tree}
\entry{sec:book}{How to replace a tree without increasing the optimum}
\entry{sec:compare}{How to pay for each change independently of the grouping}
\entry{sec:final}{Why $462$ questions suffice}
\smallskip
\entry{sec:structure}{The structural bound for a pair of matchings}
\entry{sec:dual}{The search for a laminar family of parity inequalities}
\entry{sec:restore}{How to undo contractions in the required order}
\entry{sec:formal}{Encoding lengths and formal verification}
\entry{sec:machine}{Rational optimization and strong separation}
\entry{sec:real}{How to optimize with real weights}
\entry{sec:lean}{Correspondence with the Lean proof}
\endgroup

\subsection*{Notation for the comparison}
\begingroup\small
\renewcommand{\arraystretch}{1.2}
\begin{tabular}{@{}p{.17\linewidth}>{\raggedright\arraybackslash}p{.795\linewidth}@{}}
\toprule
$M$, $N$ & The given matching and the second matching. In a local
observation we use $N$ only on the stars that have been read.\\
$x$, $y$ & The edge marginals of the LP and a nonnegative multiple
of the direction $x-M$.\\
$R$, $W$ & The assignment representing $M$ after the replacements
and its value $w(M)$.\\
$\mathcal T$, $D_K$ & The remaining prescribed triangles and the
increase in optimum value on allowing $K\in\mathcal T$.\\
$z(U)$, $r_e$ & The loss on deleting $U$ and the saving
$z_u+z_v-z(\{u,v\})$ on deleting the endpoints of $e=uv$ together.\\
$q_e$, $Q_e$ & The gain $2w_e-z(\{u,v\})$ from using $e$ twice
and its adjusted value $2w_e-t_u-t_v$ after assigning vertex prices.\\
$D'_K$ & The adjusted charge for a page. For a centered page we
also use $D'_g$, where $g$ is its chord.\\
$V_e$, $G_e$ & The value of a book at a terminal word and the
contribution in the lower bound~\eqref{eq:compare-book}.\\
$R_e$, $I_e$, $H_e$ & The old and new charges assigned to the book
and its net receipt from transfers.\\
\bottomrule
\end{tabular}
\endgroup
\clearpage
\section{A linear program at a given 2-matching}\label{sec:lp}

In this section we first show how to use the description of the cone.
We then give the linear program. Throughout, $n=|V|$ and $m=|E|$.
For $U\subseteq E$ we write $x(U)=\sum_{e\in U}x_e$. We use
$\delta(v)$ for the edges incident to $v$ and $d_X(v)$ for the
degree of $v$ in $X$.

\subsection{How to obtain a better 2-matching}\label{sec:algorithm}

Suppose that we are given $M\in\mathcal M$. Let $s_e=1-2M_e$.
Thus $s_e$ is $+1$ outside $M$ and $-1$ on $M$.
For every $N\in\mathcal M$ we have
$s_e(N_e-M_e)=|N_e-M_e|$. Summing gives
$s\cdot(N-M)=|M\triangle N|$. Consequently,
\begin{equation}\label{eq:section}
 \left\{y\in\cone(P-M):s\cdot y=1\right\}
 =\conv\left\{\frac{N-M}{|M\triangle N|}:
                      N\in\mathcal M,\ N\ne M\right\}.
\end{equation}
Indeed, write $y=\sum_{N\ne M}\lambda_N(N-M)$ with $\lambda_N\ge0$.
The equation $s\cdot y=1$ says precisely that the coefficients
$\lambda_N|M\triangle N|$ sum to one. These are the coefficients of
$y$ in the convex combination on the right. Conversely, each vector
on the right lies in the section on the left. We regard the convex
hull of the empty set as empty.

Maximizing $w\cdot y$ over~\eqref{eq:section} amounts to maximizing
the gain per edge changed. This is the \emph{maximum-ratio
augmentation} rule for $0/1$-optimization. We discuss its relation to
earlier work below. For us the important question is how to recover
the edges that we should change. Even if we are given an optimum
$y$, taking its support need not work.

\begin{example}\label{ex:zero}
Let $G$ consist of a triangle with unit edge weights and let
$M=\varnothing$. The three unit vectors are optimal in~\eqref{eq:section}.
So is their average. Taking the support of the average would give us
the entire triangle. If, however, we first require one coordinate and
then a second coordinate to be zero, the remaining unit vector is
forced. This observation extends to an arbitrary graph.
\end{example}

\begin{lemma}\label{lem:recover}
Given the linear program of Theorem~\ref{thm:main}, we can either
certify optimality of $M$ or find a $2$-matching in $\mathcal M$
maximizing the gain per edge changed. This requires one optimization
and at most $m$ feasibility tests.
\end{lemma}
\begin{proof}
Maximize $w\cdot y$ over~\eqref{eq:section}. If the program is
infeasible or its optimum is nonpositive, $M$ is optimal. Otherwise,
let $\rho$ denote the optimum. Add the constraint $w\cdot y=\rho$.
Consider the edges in an arbitrary order. Whenever we can add the
equation $y_e=0$ without losing feasibility, we do so, keeping all
previous equations. Let $Z$ be the set of edges for which we added
the equation.

Consider a convex combination on the right of~\eqref{eq:section}
representing any feasible point of the resulting system. Each term of
positive coefficient attains the optimum $\rho$. On each coordinate
all terms have the same weak sign. Thus every such term vanishes on
$Z$. If it vanished on some further edge $e$, the term itself would
have witnessed feasibility when we considered $e$. Hence the support
of each of these terms is precisely $E\setminus Z$. Since the support
of $(N-M)/|M\triangle N|$ is $M\triangle N$, every such term gives
the same $2$-matching $M\triangle(E\setminus Z)$. We can read it off
from $Z$ without computing the convex combination.
\end{proof}

The proof uses only that the points are binary. In particular, we do
not need an optimal basic solution in the extended space. The
relationship between augmentation and optimization for binary sets
was studied by Schulz, Weismantel and Ziegler~\cite{SWZ}.
Schulz and Weismantel~\cite{SW} studied scaling for primal
augmentation. See also Le Bodic, Pavelka, Pfetsch and
Pokutta~\cite{LPPS}. For the connection between the $\ell_1$-steepest
direction and a steepest edge of a $0/1$-polytope, see
De Loera, Kafer and Sanit\`a~\cite{DKS}.
Deza and Pokutta~\cite[Theorem~4.3]{DP} give the sharper bound
$\frac32 m^2\ln m$ on the number of maximum-ratio augmentations
for $m\ge2$. We include the following short counting argument since
it also gives the stopping rule used in the formal proof.

\begin{lemma}\label{lem:iterations}
For $m>0$, starting at any $M\in\mathcal M$, at most
\[
 T=m^2\min\{2m,\,4(\lfloor\log_2 m\rfloor+1)\}
\]
iterations of Lemma~\ref{lem:recover} suffice to reach an optimum.
\end{lemma}
\begin{proof}
Fix an optimum $X$. If the current gap is $\gamma=w(X)-w(M)>0$,
the direction towards $X$ gives $\rho\ge\gamma/m$. Thus the gain
in this iteration is at least $\gamma/m$. After $m$ iterations the
gap has at least halved. Indeed, if it stayed above $\gamma/2$,
we would have gained more than $\gamma/(2m)$ in each iteration.

Suppose that the gap is still positive after $b=T/m$ blocks of
$m$ iterations. For $0\le i<b$ let $M_i$ be the matching at the
start of block $i$ and $\gamma_i$ its gap. Since
$\gamma_{i+j}\le 2^{-j}\gamma_i$, the sum of the finitely many
subsequent gaps is strictly smaller than $\gamma_i$.
Thus all $2^b$ subset sums are different. Indeed, the first index
at which two subsets differ determines which sum is larger.
On the other hand, each is the scalar product of $w$ with a sum
of vectors $X-M_i$. On
an edge of $X$ the summands are zero or one and on every other
edge they are zero or minus one. Hence there are at most $(b+1)^m$
different sums.

To see the contradiction, put $a=b/m$. If $a=2m$, then
$2m^2+1<4^m$ by induction on $m\ge1$. If $a=4h$ with
$h=\lfloor\log_2 m\rfloor+1$, then $m,h<2^h$ and
$4hm+1<2^{4h}$. In either case $(b+1)^m<2^{am}=2^b$.
\end{proof}

\begin{proof}[Proof of Corollary~\ref{cor:algorithm}]
First suppose that the weights are rational. We start with the
empty matching. When $m=0$ this is already optimal.
Otherwise we apply Lemmas~\ref{lem:recover} and~\ref{lem:iterations}.
The only additional rational number to be passed from an optimization
to a feasibility test is $\rho$. By~\eqref{eq:section}, it is a
signed sum of input weights divided by an integer between $1$ and
$m$. Clearing denominators by their product shows that its binary
length is polynomial in the input length. Thus we can solve all the
linear programs in polynomial time by Khachiyan's theorem~\cite{Khachiyan,Schrijver}.
Appendix~\ref{sec:machine} gives an implementation using only
feasibility tests.

To find a $2$-factor we add $2(1+\sum_{e\in E}|w_e|)$ to the weight
of each edge. One additional edge now outweighs any difference in
original weights. Every $2$-matching has at most $n$ edges and it
has $n$ edges if and only if it is a $2$-factor. Consequently, if
the returned matching leaves a vertex unsaturated, there is no
triangle-free $2$-factor. Otherwise the bonus is identical for
every $2$-factor and our solution is optimal for the original weights.

Finally, strong optimization gives strong separation for the
$0/1$-polytope $P$ by the equivalence of Gr\"otschel, Lov\'asz and
Schrijver~\cite{GLS81}, in the form of~\cite[Theorem~6.4.9]{GLS}.
Indeed, $P$ is full-dimensional since it contains the empty
matching and all single-edge matchings. For $m>0$ each facet contains
$m$ affinely independent binary vectors. The signed maximal minors
of the matrix with these vectors as rows and an additional column
of ones give integral coefficients of magnitude at most $m!$.
Thus the facet encoding lengths are polynomially bounded.
The $2$-factor polytope is obtained by
intersecting $P$ with $x(\delta(v))=2$ for every $v$, since these
equations make valid inequalities tight. Thus for separation it
suffices to check these equations in addition. Clearing denominators
gives an integer inequality. Appendix~\ref{sec:machine} gives a direct
separation algorithm for either hull.

For real weights we use the rational algorithm only on small integer
objectives. For either problem, let $X$ be the set of feasible
incidence vectors. A call with zero weights detects whether $X$ is
empty. Otherwise Proposition~\ref{prop:prices} in Appendix~\ref{sec:real}
constructs an integer objective with exactly the same maximizers
on $X$ as $w$. The number of calls, the bit lengths of the integer
weights and the remaining work are polynomial in $m$. Thus the
total number of operations is polynomial in $n+m$. For rational $w$
all intermediate numbers have polynomial encoding length, as shown
in the proof of the proposition.
\end{proof}

\subsection{Which changes do we have to represent?}\label{sec:split}

Call $M,N\in\mathcal M$ \emph{indecomposable} if
\[
        M+N=U+V,\quad U,V\in\mathcal M
           \qquad\Longrightarrow\qquad U=M\ \text{or}\ V=M .
\]
The equality is coordinatewise. On a common edge both $U$ and $V$
must agree with $M$, and on each edge of $M\triangle N$ exactly one
of them differs from $M$. Edges outside $M\cup N$ occur in neither.
Thus a nontrivial decomposition is precisely a partition of the
changes into two nonempty sets, either of which we can apply to $M$.
This definition applies to any family of binary vectors. The following
observation lets us dispense with a characterization of the neighbors
of $M$ in $P$.

\begin{lemma}\label{lem:split}
The vectors $N-M$ for indecomposable pairs $M,N$ generate $\cone(P-M)$.
\end{lemma}
\begin{proof}
Otherwise take a counterexample $N-M$ with $|M\triangle N|$ minimum.
There is a decomposition $M+N=U+V$ with neither $U$ nor $V$ equal
to $M$. Consequently
\[
 N-M=(U-M)+(V-M),\qquad
 M\triangle N=(M\triangle U)\,\dot\cup\,(M\triangle V).
\]
Both summands are generated by the indicated vectors, by minimality.
\end{proof}

To pair each deletion at a vertex with an insertion there, we would
like the two matchings to have the same degree at every vertex.
We achieve this by filling unused units of degree as follows.
Take two copies of $G$ and join corresponding vertices by two
distinguishable parallel edges, called \emph{slack edges}. In each
copy forbid all triangles. A doubled solution has degree two at
every vertex of the doubled graph. Every $M\in\mathcal M$ extends to
such a solution $\widehat M$ by using $M$ in both copies and filling
up the degrees with $2-d_M(v)$ slack edges at each $v$, in a fixed
order. Fix this extension throughout.
We allow a second doubled solution $\widehat N$ to use
different matchings in the two copies. These matchings still have the
same degree at corresponding vertices, since each slack edge uses
one unit at both. We denote the first matching by $N$.

Color the edges of $\widehat M$ red and those of $\widehat N$ blue.
Common edges carry both colors. We call a triangle in the first
copy \emph{visible} if all three edges belong to $M\cup N$. Two visible
triangles belong to the same \emph{component} if we can get from one
to the other by a sequence of visible triangles in which consecutive
triangles share an edge. A component consists of the union of their
edges. In counting degrees we count a common edge twice.

Why should the union of two matchings have small components? In
general it need not. However, if we can interchange red and blue
on some, but not all, of the differing edges of the first copy,
preserving degrees and triangle-freeness in both colors, we obtain
a decomposition of the doubled pair. The consequences of this
observation are proved in Appendix~\ref{sec:structure}. In particular
a component for an indecomposable doubled pair has at most $13$
vertices. A component of the triangles of the \emph{input graph} may
have arbitrarily many vertices.

\subsection{The answers at a vertex}\label{sec:tests}

A question at $v\in V$ asks for the two stars of $\widehat N$ at
the copies of $v$. An answer specifies up to two ordinary edges in
each copy and the subset of the two slack edges in use. In addition
we store a sign in $\{-1,0,1\}$ at each incidence of
$\widehat M\cup\widehat N$ at the two copies of $v$. There are at most
eight such positions, which we order once and for all. The signs
will allow us to orient changes without tracing an alternating walk
through the entire graph.

A \emph{record} on $S\subseteq V$ gives one answer at every vertex
of $S$. Write $N_S$ for the union of the ordinary edges reported in
the first copy. We say that a record is \emph{legal} if it passes
the following four tests.

\begin{enumerate}[label=\textup{(\roman*)},leftmargin=2em]
\item \emph{Stars.} All reported edges are incident to the specified
vertex. The ordinary and slack edges together give degree two at
each of its copies. Whenever both endpoints have been asked, the
answers agree about their edge. In neither copy do the reported
edges contain a triangle. Reports from either endpoint count.

\item \emph{Signs.} At each queried incidence the sign is nonzero
exactly when the edge changes. The signs sum to zero at each
copy of a queried vertex. The two signs of an edge are opposite
whenever both are available, in particular on every queried slack edge.

\item \emph{Size.} In $M\cup N_S$ each edge belongs to at most
two triangles. Each component of visible triangles has at most
thirteen vertices, including vertices outside $S$.

\item \emph{Completed components.} Consider a component $C$ of visible
triangles in $M\cup N_S$ with $V(C)\subseteq S$. It has at most two
vertices of odd degree, counting multiplicities. At $v\in V(C)$
let $z_C(v)$ be the sum of the signs on the incidences of $C$ at $v$.
Require
\[
       |z_C(v)|=d_C(v)\bmod 2,\qquad
       \sum_{v\in V(C)}z_C(v)=0 .
\]

\end{enumerate}

The distinction between (iii) and (iv) matters when some vertices
remain unqueried. Further answers can add triangles to $M\cup N_S$,
but cannot undo a violation of (iii). Once both endpoints of an
edge have been queried, all triangles through it are known, since
the other two edges touch these endpoints. Thus a component in (iv)
cannot grow. For an incomplete component we cannot yet prescribe
the net sign at an unqueried vertex.

\subsection{The formulation}\label{sec:formulation}

Fix an integer $k\ge462$. We use consistent local distributions as in
the Sherali--Adams hierarchy~\cite{SA}. The tests just given specify
which records can have positive mass. Denote by $\mathcal A$ the set
of possible answer strings, allowing us to discard invalid strings
by the tests. For every set $S\subseteq V$ of size at most $k$ and
assignment $\sigma\colon S\to\mathcal A$ introduce a variable
$p_S(\sigma)$. We require
\begin{align}
 p_\varnothing(\varnothing)&=1,\qquad p_S(\sigma)\ge0,\notag\\
 p_S(\sigma)&=0\qquad\text{if the record is illegal},\notag\\
 p_S(\sigma)&=\sum_{a\in\mathcal A}
       p_{S\cup\{v\}}\bigl(\sigma\cup\{(v,a)\}\bigr)
           \qquad (|S|<k,\ v\notin S).
 \label{eq:marginal}
\end{align}
Summing over the answers to one new question at a time gives total
mass one on each $S$. More generally, the marginal on any $T\subseteq S$
is $p_T$, irrespective of the order in which the other answers are
summed out.
For $e=uv$, let $x_e$ be the probability that the answer at $u$
includes $e$ in the first copy. By agreement and~\eqref{eq:marginal},
using $v$ gives the same value. Denote the projection onto $x$ by
$K_M$. We have $M\in K_M$ by choosing $\widehat N=\widehat M$ with
all signs zero.

The example with $k+1$ disjoint edges in
Section~\ref{sec:local-example} passes all four tests. Whenever an
edge is selected, use it in both copies and remove one fixed slack
edge at each endpoint. The four changes form a cycle, which we
orient once and for all to obtain the signs. At every other vertex
keep the answer for $\widehat M$. Thus the answer at a vertex depends
only on whether its unique edge is selected, and consistency is
preserved.

We want to represent arbitrary nonnegative multiples of $x-M$.
For this purpose replace $p_\varnothing(\varnothing)=1$ by
$p_\varnothing(\varnothing)=\lambda\ge0$. For each edge $e=uv$ set
\[
 y_e=\sum_{a\in\mathcal A}
  \bigl([a\text{ reports }e\text{ at }u\text{ in the first copy}]-M_e\bigr)
     p_{\{u\}}(a).
\]
Here $[A]$ equals one if $A$ holds and zero otherwise. Include also
$y_e\ge0$ for $e\notin M$ and $y(\delta(v))\le0$ when $d_M(v)=2$.
These rows already follow from the stars. If $\lambda=0$ all masses
vanish by successive marginalization. Otherwise division by $\lambda$
gives a normalized solution with $y=\lambda(x-M)$. Conversely, we
obtain any such multiple by scaling all masses by $\lambda$.
Since $K_M$ is convex, the projected cone is
\begin{equation}\label{eq:ourcone}
                    C_k(M)=\cone(K_M-M).
\end{equation}

\begin{lemma}\label{lem:forward}
For every $M\in\mathcal M$ we have $\cone(P-M)\subseteq C_k(M)$.
\end{lemma}
\begin{proof}
By Lemma~\ref{lem:split} it suffices to consider an indecomposable
pair $M,N$. Choose an extension of $N$ minimizing the number of
edges on which it differs from $\widehat M$. Lemma~\ref{lem:extension}
shows that the doubled pair is indecomposable and admits a single
choice of signs passing the tests on \emph{every} queried set.
Concentrate each local distribution on the corresponding restriction.
These distributions have consistent marginals and give $x=N$.
\end{proof}

\paragraph{Size and construction time.}
An answer can be encoded in at most $A=4\cdot 3^8(m+1)^4$ ways.
For fixed $k$ there are at most $(nA+1)^k$ records. To enumerate
them we generate subsets of vertex-answer pairs of sizes zero through
$k$. Inconsistent pairs of answers at a vertex can simply be given
mass zero. We use $O((n+1)(nA+1)^k+m)$ rows. To perform the tests, list the triangles of $M\cup N_S$,
find the components under edge sharing and sum the signs on the
completed components. All these operations take polynomial time.
In the displayed formulation every coefficient is $0$, $1$ or $-1$.
Appendix~\ref{sec:formal} gives the bounds for the matrix used in Lean.

\paragraph{Using the local distributions.}
We will repeatedly use a question whose choice depends on earlier
answers. For example, after asking for a star we can ask for the
stars at the other ends of its edges. Suppress repeated questions.
The probability of reaching a leaf of the resulting decision tree
is the mass of its record. Provided that the depth is at most $k$,
these probabilities sum to one by~\eqref{eq:marginal}. Several
procedures have a joint distribution with the specified marginals
if the sum of their depths is at most $k$. Indeed, running them in
sequence assigns to a compatible tuple of leaves the mass of the
union of their records, irrespective of the order. The same argument
applies after conditioning on a positive record if we count its size
towards the budget. We use $\E$ for expectation under these local
distributions. We make no assumption that there is a joint distribution
on all the stars.

\section{Certifying an upper bound}\label{sec:certificate}

It remains to show that $C_k(M)\subseteq\cone(P-M)$.
By~\eqref{eq:ourcone} it suffices to show that $x-M\in\cone(P-M)$
for every vector $x$ of first-copy marginals of a normalized solution.
How can we prove this using only the local distributions of
Section~\ref{sec:lp}?

We can avoid constructing a conic combination by testing the
inequalities valid for the cone. Indeed, $\cone(P-M)$ is generated by
the finitely many integral vectors $N-M$ with $N\in\mathcal M$.
It therefore has a description
by homogeneous inequalities with rational coefficients~\cite{Schrijver}.
A homogeneous inequality $w\cdot y\le0$ is valid for this cone
if and only if $M$ is optimal for $w$ over $\mathcal M$, since on a
generator it reads $w(N)-w(M)\le0$.
Consequently, $x-M$ belongs to the cone if and only if
\begin{equation}\label{eq:goal}
                         w\cdot(x-M)\leq 0
\end{equation}
for every rational weight function $w$ with optimum $W=w(M)$.
For a distribution on triangle-free $2$-matchings this would follow
immediately by taking expectations. Our difficulty is that we only
have distributions on small sets of stars.

We first describe a class of optimization problems for which one
can certify an upper bound by means of local distributions.
For example, consider the problem of finding a perfect matching.
At each vertex we have to choose one incident edge. If the two ends of
each edge choose it with the same probability, we obtain a fractional
perfect matching. To bound its weight by that of a maximum-weight
perfect matching, it suffices to add the odd cut inequalities.
Indeed, for odd $|U|$, summing the degree equations over $U$
shows that Edmonds' inequality~\cite{EdmondsWeighted} of at most
$(|U|-1)/2$ edges inside $U$ is equivalent to requiring at least
one edge leaving $U$. The inequalities that we use below
also express a parity condition. We will need them only for the proof.
In particular, we will never have to find the sets defining the
inequalities. Our aim is to represent the matching $M$ by an optimal
assignment in such a system, and to use the answers of the LP to
bound the gain over this assignment. The difficulty will be to
represent triangles that share edges.

\subsection{Edge systems}

Consider a loopless multigraph. We call its vertices \emph{gates},
its edges \emph{wires} and the two ends of each wire \emph{terminals}.
Each gate $v$ chooses a subset $X$ of its terminals. We refer to the
incidence vector of $X$ as a \emph{word} and use $X$ for both the
subset and its word. The choice has value $F_v(X)$, where the value
$-\infty$ means that the word is forbidden. An \emph{assignment}
chooses an allowed word at each gate so that the two bits on every
wire agree. Its value is the sum of the values of the chosen words.
For instance, in the perfect matching example each gate allows the
one-element sets, and we may place the weight of an edge at either end.
The feasibility problem for such systems is a Boolean edge constraint
satisfaction problem in the terminology of Kazda, Kolmogorov and
Rol\'{\i}nek~\cite{KKR}.

We use \emph{valuated even delta-matroids}, or \emph{valuations} for
short~\cite{DressWenzel,WenzelPfaffian}. Recall that in an even
delta-matroid the allowed sets all have the same cardinality modulo two
and satisfy a symmetric exchange property. For background on
delta-matroids see Bouchet~\cite{Bouchet}. Write
$X^{ij}=X\triangle\{i,j\}$. For a valuation, if $X,Y$ are allowed
and $i\in X\triangle Y$, there is a $j\in(X\triangle Y)\setminus\{i\}$
such that $X^{ij},Y^{ij}$ are allowed and
\begin{equation}\label{eq:exchange}
                 F(X^{ij})+F(Y^{ij})\geq F(X)+F(Y).
\end{equation}
In fact, this condition alone implies the assertion about parity.
Indeed, keep $Y$ fixed and replace $X$ by the allowed word $X^{ij}$.
This reduces $|X\triangle Y|$ by two. We cannot end at distance
one, since then there would be no partner $j$. The nonempty tables
satisfying~\eqref{eq:exchange} are precisely the valuations we use.

The sets of a given cardinality with additive weights give one example.
All even subsets with additive weights give another. We may complement
any fixed collection of bits, add an affine function, or fix some bits
provided at least one word remains. These operations preserve
\eqref{eq:exchange}. We next show that we may also hide part of a word,
remembering only its parity.

\begin{lemma}\label{lem:twomax}
A table $F$ with at least one allowed word satisfies~\eqref{eq:exchange}
if and only if, whenever adding prices to the individual bits leaves
exactly two maximizing words, these words differ in exactly two bits.
\end{lemma}

Here adding prices means replacing $F(X)$ by
$F(X)+\sum_{i\in X}p_i$. This preserves the exchange inequality
since each bit is selected equally often on its two sides.

Murota~\cite[Theorem~2.2]{Murota97} characterized valuations on even
delta-matroids by considering all maximizers after adding prices.
Rinc\'on~\cite[Theorem~5.3]{Rincon} gave the corresponding
characterization by subdivisions, with the opposite sign convention.
We give a direct proof of the form needed here, since in our
application we also have to establish exchange for the support of the
new table.

\begin{proof}
Suppose that precisely $X,Y$ maximize after adding prices. Any exchange
between $X$ and $Y$ gives two maximizers again. It must therefore
interchange the two words.

Conversely, suppose exchange fails for some bit $i$. For this $i$
choose a failing pair $X,Y$ minimizing $d=|X\triangle Y|$.
We have $d\ne 2$. Fix the common bits of the two words. This can be
enforced by a sufficiently large penalty after choosing prices for the
remaining bits. For each $j\in(X\triangle Y)\setminus\{i\}$ choose
$a_j$ such that
\[
             F(Y^{ij})-F(Y)<a_j<F(X)-F(X^{ij}),
\]
omitting a bound when its changed word is forbidden. The failure of
exchange makes these inequalities consistent. Give a change from
$X$ at $i$ price $-t$, and a change at $j$ price $a_j+t$, where
\[
                  t=\frac{F(X)-F(Y)-\sum_j a_j}{d-2}.
\]
These are prices on the individual bits up to an additive constant.
The total price for moving from $X$ to $Y$ is
$\sum_j a_j+(d-2)t=F(X)-F(Y)$, so $X,Y$ have equal value.
Changing $i$ and $j$ together adds $a_j$ to the price at $X$
and subtracts $a_j$ at $Y$. By our choice of $a_j$, the priced value
strictly decreases in either case.

If any word $Z$ other than $X,Y$ attained the maximum, it would
differ at $i$ from one of $X,Y$, say $X$. Since the common bits
are fixed and $Z\ne Y$, its distance from $X$ is less than $d$.
By minimality we can exchange at $i$ between $X$ and $Z$.
This would decrease the value at $X$
and hence increase it at $Z$, a contradiction. Thus precisely $X,Y$
maximize, contrary to the hypothesis.
\end{proof}

The operation we need hides the distinction between $00$ and $11$,
and between $01$ and $10$. In particular, fixing the new bit to
zero will enforce agreement between the old bits.

\begin{lemma}\label{lem:parity}
Replacing two bits by their parity and maximizing over all choices
of the old bits giving this parity preserves valuations.
\end{lemma}

\begin{proof}
Suppose that precisely two projected words maximize after adding
prices. Take maximizing lifts $X,Y$ and incorporate all prices except
that of the parity bit into $F$. Call the two bits being replaced the
pair. If the parities differ, exactly one bit of the pair differs.
Exchange there. The partner lies outside the pair, and the total price
of the two parity bits is unchanged. Hence the projected words again
maximize. Each has changed in exactly two positions, so they have
interchanged. If the two pairs are identical, exchange at any
differing bit gives the same conclusion.

It remains to consider the case where both bits of the pair differ.
Write $A$ for the maximum of $F$ at their common parity and $B$ for
its maximum at the opposite parity. If $B<A$, exchange at a differing
exterior bit must have an exterior partner, and we are done as before.

If $B\ge A$, take a word $Z$ of value $B$ at the opposite parity.
Exchange against $X$ at the unique bit on which their pairs differ.
The two words interchange parities, so the sum of their values cannot
exceed $A+B$. The new word obtained from $Z$ thus has value $A$ and
agrees with $X$ on the pair. If it projects to the projection of
$Y$, we have lifts with identical pairs. Otherwise it must be $X$
itself, since there are only two maximizing projections. Applying
the same argument to $Y$, we may assume that $X$ and $Y$ each differ
from $Z$ in just one exterior bit. Their projections are distinct and
therefore differ in two bits. Lemma~\ref{lem:twomax} proves the claim.
\end{proof}

Lemma~\ref{lem:parity} also follows from the composition
theorem of Kobayashi, Murota and Tanaka~\cite[Section~5]{KMT}
(Theorem~13 of the technical report). Indeed, on a Boolean domain,
their $M$-convex exchange condition for $-F$ is precisely
\eqref{eq:exchange} for $F$. Compose $-F$ on the two old bits with
the function which is zero on even triples and $+\infty$ elsewhere.
Minimizing over the two common bits gives the negative of the new
table. No infimum can be $-\infty$ since the domains are finite.

We will often leave some terminals of an edge system free.
Take the sum of the tables on their disjoint
sets of terminals. This sum is again a valuation, since we can
exchange within the table containing the specified bit.
On each internal wire replace its two bits by
their parity and fix this parity to zero. This enforces agreement.
It follows that the maximum value as a function of the free bits is
a valuation whenever the system has a feasible choice.

\subsection{Parity inequalities}

At a gate $v$ we may test whether the number of selected terminals
in a set $S$ is odd, or whether it is even. Write the test as
$b_{v,S}(X)=c_{v,S}\oplus (|X\cap S|\bmod 2)$, where $\oplus$
denotes addition modulo two. For $c_{v,S}=0$ the test reads one
on an odd count, and for $c_{v,S}=1$ it reads one on an even count.
To form a \emph{row} $r$ choose disjoint sets at each gate
such that either both ends of a wire are covered or neither end is
covered. Choose the constants so that their sum is odd. Denote by
$b_{rv}(X)$ the number of these tests at $v$ that read one on $X$.
Every assignment satisfies
\begin{equation}\label{eq:row}
                       \sum_v b_{rv}(X_v)\geq 1.
\end{equation}
Indeed, the sum is odd, since every selected wire contributes twice
or not at all. The constants may depend on the row.

For example, in the perfect matching problem take an odd set $U$ of
vertices. At each vertex of $U$ use one complemented test on its
terminals of edges inside $U$. It reads one precisely when the chosen
edge leaves $U$. This gives the odd cut inequality, including the
case of a vertex without internal edges, whose test is always one.

A \emph{local distribution} at $v$ is a probability distribution on
its allowed words. We require the two bits of each wire to have the
same mean in the distributions at its ends. The expectation of a row
is the sum of the expectations of its tests. In particular this
definition needs no joint distribution on all the gates.

\begin{theorem}\label{thm:dual}
Consider a feasible edge system of rational valuations. We can choose
at most as many rows~\eqref{eq:row} as there are terminals such that
the following properties hold.
\begin{enumerate}[label=(\roman*)]
\item At each gate, the sets used in all the chosen rows form a
laminar family. Thus any two sets are disjoint or one contains the other.
\item For local distributions with agreeing means that satisfy
the chosen rows in expectation, the sum of the expected gate values
is at most the maximum value of an assignment.
\end{enumerate}
\end{theorem}

We prove Theorem~\ref{thm:dual} in Appendices~\ref{sec:dual}
and~\ref{sec:restore}. The main point for our application is (i).
At each gate we will construct distributions for an arbitrary
\emph{laminar} family. We need not use the same distribution for
different families.

Here is a useful consequence of the theorem. Maximize the sum of
the expected gate values over the local distributions in (ii).
Point masses on an optimal assignment attain the upper bound.
By linear programming duality~\cite{Schrijver} there are rational
prices $\pi_{vi}$ opposite at the ends of each wire, nonnegative
multipliers $\lambda_r$, and bounds $h_v$ such that
\begin{equation}\label{eq:cap}
 F_v(X)+\sum_{i\in X}\pi_{vi}+\sum_r\lambda_r b_{rv}(X)
       \le h_v \qquad\text{for every allowed word }X
\end{equation}
and $\sum_v h_v-\sum_r\lambda_r$ equals the optimum.
Indeed, the wire equalities give the opposite prices, the rows give
the multipliers and the normalizations give the bounds $h_v$.
Discard rows with zero multiplier. Every optimal assignment attains
all bounds~\eqref{eq:cap} and has exactly one test reading one in
each remaining row. Otherwise summing~\eqref{eq:cap} would give
strict inequality.

\subsection{Changing a fixed assignment}

We now use the tightness of the rows at an optimum. In each row
only one test can change from one to zero. If it does, the other
tests must compensate for this loss. The vectors below will let us
prove the required compensation by the triangle inequality, even
when the row involves many more gates than we can observe together.

Fix any optimal assignment $R$. At each terminal $i$ of each gate $v$
we will specify a vector $z_{vi}$, all with the same coordinate set.
The vectors on the ends of a wire must be opposite, and those at
each gate must sum to zero. For $S$ a set of terminals at $v$ put
\[
 q_{v,S}=\left\|\sum_{i\in S} z_{vi}\right\|_\infty,\qquad
 p_S(X)=|(X\triangle R_v)\cap S|\bmod 2 .
\]
Thus $p_S(X)$ specifies whether changing $R_v$ to $X$ changes the
outcome of a test on $S$, independently of its constant. We want
the total mass of changes that flip this test to be $q_{v,S}$.
For a singleton this simply prescribes how much mass changes its bit.

\begin{lemma}\label{lem:cert}
Suppose that for every gate $v$ and every laminar family of terminal
sets there are nonnegative masses $\alpha_X$ on allowed words such that
\[
 \sum_X\alpha_Xp_S(X)=q_{v,S}\quad\text{for each set of the family},
 \qquad
 \sum_X\alpha_X\big(F_v(X)-F_v(R_v)\big)\ge c_v .
\]
We may assume that the family contains all singletons. The bound $c_v$
must be independent of the family. Then $\sum_v c_v\leq 0$.
\end{lemma}

\begin{proof}
Choose the rows of Theorem~\ref{thm:dual}, discarding those of zero
multiplier as above, and add the singletons to the family at each
gate. Subtract~\eqref{eq:cap} at $R_v$, where it holds with equality,
from~\eqref{eq:cap} at $X$. Multiply by $\alpha_X$ and sum over all
words and gates.

Consider a terminal $i$. Its bit changes by a total of
$(1-2R_{vi})q_{v,\{i\}}$, with the sign indicating the direction.
This quantity is the same at the two ends of a wire, since their
reference bits agree and their opposite vectors have equal norms.
Hence the terms with the prices $\pi_{vi}$ cancel.

In a row let $(v,S)$ be the unique test reading one at $R$. Its
change is $-q_{v,S}$, whereas every other test $(u,A)$ contributes
$+q_{u,A}$. The vectors under the norms of all these tests sum to
zero, since the row covers both ends of every wire it uses. By the
triangle inequality the sum of the increases is at least $q_{v,S}$.
Thus the contribution of the row is nonnegative. It follows that
$\sum_v c_v\le 0$.
\end{proof}

Observe that the masses in Lemma~\ref{lem:cert} need not sum to one.
In particular, we may put one unit of mass on each of several ways of
changing the word of a gate.

\subsection{Constructing the vectors from the LP}

Suppose first that for each gate $v$ we have a procedure asking at
most $d$ questions and reporting an integer $\beta_{vi}$ at each of its
terminals. We call these integers \emph{signals}. Their sum at the
gate is zero. Whenever we read the ends of a wire together, the two
signals must sum to zero. We require these conditions on every
outcome of positive probability. We assume $3d\le k$, so that any
three such procedures can be run together.

For a fixed outcome, the construction below will give masses for
which the parity change on $S$ is $|\sum_{i\in S}\beta_{vi}|$.
Taking the expected masses gives the expected absolute value.
Simply using the means of the $\beta_{vi}$ would give the absolute
value of the expectation, which may be smaller.

For instance, a signal equally likely to be $+1$ and $-1$ has
mean zero although its absolute value is always one.
We remedy this by using one coordinate for every choice of a gate
$u$ and a subset $A$ of its terminals. For this coordinate put
\[
 t_{u,A}=
 \begin{cases}
 +1&\text{if }\sum_{j\in A}\beta_{uj}\ge0,\\
 -1&\text{otherwise},
 \end{cases}
 \qquad z_{vi}^{\,u,A}=\E[t_{u,A}\beta_{vi}].
\]
The expectation uses at most two procedures. To check a coordinate
at the ends of a wire, read the procedure for $t_{u,A}$ and the
procedures at both ends together. The two signals cancel on every
positive outcome, and we multiply both by the same sign $t_{u,A}$. Thus the
vectors at opposite ends of a wire cancel in each coordinate.
They sum to zero at a gate by linearity. Now
\begin{equation}\label{eq:norm}
 \left\|\sum_{i\in S}z_{vi}\right\|_\infty
 =\E\left|\sum_{i\in S}\beta_{vi}\right|.
\end{equation}
In fact, $|t_{u,A}|\le 1$ gives the upper bound in every coordinate,
and $(v,S)$ gives equality. Thus the expected masses satisfy the
equalities in Lemma~\ref{lem:cert}. We can take for $c_v$ the expectation
of any lower bound valid for the outcome independently of the laminar
family. No vector coordinate has to be represented in the LP.

\paragraph{Gates with a parity constraint.}
There will be gates with an arbitrarily large number of terminals
where we can read only one terminal at a time. Such a gate allows
all even subsets and has an affine value. We use a separate procedure
of at most $d$ queries per terminal and only singletons to define the
coordinates $t_{v,S}$ at this gate. To get vector balance
it suffices that, conditional on any positive record of at most $d$
queries, the sum of the conditional means of its individual signals
is zero. Indeed, condition on each outcome of the procedure computing
a given $t_{u,A}$. This proves $\sum_i z_{vi}^{\,u,A}=0$.
Equation~\eqref{eq:norm} still holds for singletons. Consequently, if
the coefficient of terminal $i$ is $a_i$, the required change in the
affine value will be
\[
                  \sum_i a_i(1-2R_{vi})\,\E|\beta_{vi}|.
\]

It remains to realize the parity changes for all the sets of the
family, including those for which the LP gives us no joint observation.
Take a tree with the terminals as its leaves such that every nonempty
proper set in the family is one side of an edge cut. To obtain it,
take the inclusion tree after adding the full set and the singletons,
refine vertices of high degree by binary trees and suppress a root
of degree two. Each internal vertex now has degree three. Give every
edge the length $q_{v,S}$ for the leaves $S$ on either side. Both
sides give the same length by vector balance.

We claim that these lengths are sums of nonnegative masses of
leaf-to-leaf paths using the respective edges. At an internal vertex
the three incident lengths $a,b,c$ satisfy the triangle inequalities,
again by vector balance. Route $(a+b-c)/2$ units between the first
two edges, and define the other two amounts analogously. The total
on each edge is its prescribed length at both ends. Hence we may
join the routes across an edge, splitting masses if necessary. More
explicitly, whenever a positive amount remains, follow positive
routes in both directions until reaching leaves. No route turns back
along an edge, and the tree has no cycles. Subtract the minimum
remaining amount along the path. This preserves agreement across
every internal edge and exhausts at least one route. For two leaves
take the single path with the given length, and for at most one leaf
balance implies that no path is needed.

For each path change the two leaf bits of $R_v$ and put the mass of
the path on the resulting word. Its parity is even. A test on $S$
changes precisely when the path crosses the corresponding tree edge.
Thus we obtain all required parity changes, including zero on the
empty and the full set. The singleton rates give the displayed
change of the affine value.
\subsection{Which changes can we make together?}

We return to gates for which we can read all the signals together.
Fix one outcome. To obtain the masses in Lemma~\ref{lem:cert},
we will change the reference word along groups of directed trails.
For the moment we need only their endpoints.
A trail either has no terminal or starts and ends at terminals,
possibly at the same one. Give every start sign $-1$ and every end
sign $+1$. Denote by $\beta_i$ the sum of the signs at terminal $i$.
For a group of trails we change the bit at $i$ if and only if the
number of ends there, counting starts as well, is odd.
Thus a group changes the parity on $S$ if and only if an odd
number of its trails have exactly one endpoint in $S$.

\begin{figure}[htbp]
\centering
\begin{tikzpicture}[font=\small]
\foreach \offset/\flag in {0/0,7.5/1}{
\begin{scope}[xshift=\offset cm]
\coordinate (l) at (1.35,0); \coordinate (r) at (3.85,0);
\coordinate (a) at (0,1.02); \coordinate (b) at (0,-1.02);
\coordinate (c) at (5.2,1.02); \coordinate (d) at (5.2,-1.02);
\ifnum\flag=0
 \fill[sea!5,rounded corners=6pt] (-.45,-1.32) rectangle (2.43,1.32);
 \draw[treeedge] (a)--(l)--(b) (l)--(r) (c)--(r)--(d);
 \draw[sea,thick,dashed] (2.6,-1.4)--(2.6,1.4);
 \node[sea] at (.6,0) {$S$};
 \node[lab] at (2.6,0) {$0$};
\else
 \draw[gray!65,densely dotted] (l)--(r);
 \foreach \i/\j in {b/l,l/a,c/r,r/d} \draw[spoke,arr,shorten >=2pt] (\i)--(\j);
\fi
\draw[old,arr,shorten >=2pt] (a)--(c);
\draw[old,arr,shorten >=2pt] (d)--(b);
\foreach \p in {l,r} \node[op] at (\p) {};
\foreach \p/\n/\pos in {a/1/left,b/2/left,c/3/right,d/4/right}
  \node[pt,label=\pos:{$\n$}] at (\p) {};
\end{scope}}
\end{tikzpicture}
\caption{The two trails from $1$ to $3$ and from $4$ to $2$ both
cross the cut of $S=\{1,2\}$. The signed sum on $S$ is zero.
The balancing flow on the tree puts both trails on the same cycle.
Changing them together preserves the parity on $S$.}
\label{fig:cycles}
\end{figure}
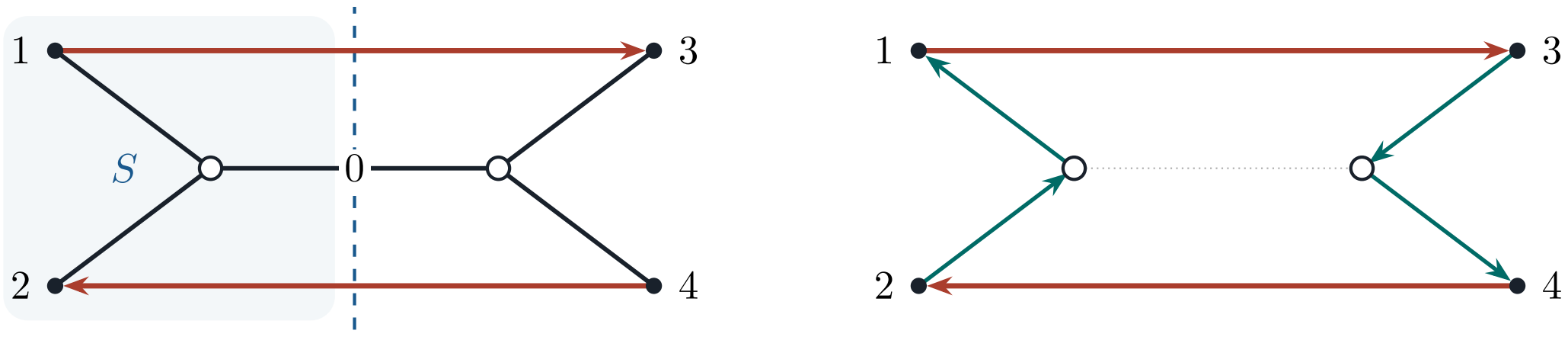

Why do we have to group the trails? Consider the two trails in
Figure~\ref{fig:cycles}. Applied separately, each changes the parity
on $S=\{1,2\}$. But their net contribution on $S$ is zero, so we
must use them together. We show that we can satisfy all the parity
requirements of a given laminar family simultaneously.

\begin{lemma}\label{lem:cycles}
For each laminar family of terminal sets we can partition the trails
into groups with the following properties.
\begin{enumerate}[label=(\roman*)]
\item For every set $S$ in the family, precisely
$|\sum_{i\in S}\beta_i|$ groups change its parity.
\item Within a group all starts are distinct and all ends are distinct.
A terminal may be both a start and an end.
\item Each trail without terminals forms a group by itself.
\end{enumerate}
\end{lemma}
\begin{proof}
Set aside the trails without terminals. If none remain, we are done.
Use the same tree as in the preceding construction and represent
each remaining trail by an arc
from its start to its end. Balance these arcs by sending integral flow
on the tree. In fact, root the tree at any vertex and let the signed
flow out of a subtree with leaf set $S$ be $\sum_{i\in S}\beta_i$.
The flow balances each leaf by definition and each internal vertex
by addition. At the root we use $\sum_i\beta_i=0$.

Replace each nonzero flow by parallel unit arcs in its direction and
decompose the resulting circulation into simple directed cycles,
allowing loops. Each cycle contains a nontree arc since the copies
of a tree edge all have the same direction. Put the trails represented
by the nontree arcs on a cycle into one group.

A simple cycle uses at most one copy of each tree edge. It crosses
the cut defined by the edge an even number of times. Thus an odd
number of its nontree arcs cross the cut if and only if the cycle
uses the tree edge. Thus each copy of this edge gives one group that
changes the parity on $S$, and all other groups preserve it.
This proves~(i), since there is one copy per unit of absolute flow.
The empty and full sets never change parity.
Simplicity of the cycle at each leaf gives~(ii). With only one terminal
all arcs are loops and we use one group per loop.
\end{proof}

For each group take one unit of mass on the word obtained by making
its changes in the reference word. By~(i) we obtain all required
parity changes. It remains to show that each of the resulting words
is allowed and that their gains add up to the claimed lower bound.
It suffices to do this for groups as in~(ii) and~(iii). In particular,
if we give each trail a contribution and every such group gains at
least the sum of its contributions, then we may add up the contributions
of all the trails. The resulting bound is independent of the laminar
family.

\subsection{Orienting the changes and assigning slots}\label{sec:turns}

We explain how to obtain the trails at the original vertices and at
a triangle. We refer to the vertices of the doubled graph as
\emph{physical vertices}. At each of them we have a gate requiring
exactly two selected bits. As before, we color the old edges red and
the reported edges blue. We call an edge with just one color a
\emph{change}. A \emph{turn} at a vertex pairs a red change and a blue
change incident to the vertex. An incidence can be used in at most one
turn. An incidence with sign $+1$ enters the vertex, one with sign $-1$
leaves it. The color tells us whether we delete or insert an edge.
The sign tells us in which direction we traverse it.

For each completed component of visible triangles we shall prescribe
some turns using only edges of the component. The prescriptions may
depend on the component and the stars of its vertices. We fix all
other data and tie-breaking rules in advance. We need the two members
of each turn to have opposite signs. The original labels need not
satisfy this condition.

\begin{lemma}\label{lem:reorient}
We can orient the changes in each completed component so that the
prescribed turns have opposite signs and the sum of the signs at
each vertex of the component stays unchanged. After this reorientation
we can complete the turns at each physical vertex so that they pair
all changes there, with opposite signs in every pair.
\end{lemma}
\begin{proof}
Within the component temporarily pair the incidences left over at
each vertex in any order, ignoring colors and leaving one incidence
unpaired at each odd vertex. Common edges count twice for degrees,
so deleting them does not affect parity. The changes now form closed
trails and, if there are two odd vertices, one open trail joining
them. Orient the closed trails arbitrarily. By the completed component
test of Section~\ref{sec:tests}, the net signs at the two odd vertices
are $-1$ and $+1$. Orient the open trail from the former to the
latter. Remove only
the temporary pairs. This preserves the required sums and each
prescribed turn consists of an entering and a leaving incidence.

Keep the original signs on all remaining changes, including those
in the second copy and on slack edges. At a physical vertex the
two colors have equal degree and the signs sum to zero. This remains
true after deleting the incidences of the prescribed turns. Thus
among the remaining changes half the incidences are red and half
are leaving. Subtracting the leaving red incidences from both
counts shows that there are as many entering red incidences as
leaving blue incidences. The same holds with the colors reversed.
Pair them in a fixed order.
\end{proof}

The lemma is used locally. Before completing the turns at a first-copy
vertex, ask also for the other endpoints of its incident edges of
either color. We now see every triangle through any of these edges.
Complete the incident components as in Lemma~\ref{lem:explore}.
A component has the same edges and vertex stars whenever two
procedures encounter it on a common positive record. We therefore
obtain the same prescribed turns and the same orientation of the
component in both procedures. The completion at the vertex itself
can then use a fixed order of the incidences there. The decisions
require no extension to a matching on the whole graph.

\paragraph{Representing several incidences by two slots.}
At a physical vertex we shall sometimes replace a set of incidences
by two labeled bits, called \emph{slots}. The physical gate needs
to know only how many units of degree the set uses. The identities
of the selected edges will matter in the system representing the set.
Such sets at the same vertex are disjoint.
They will arise from a triangle or from a part of the
graph which we replace in Section~\ref{sec:book}. We give each
occurrence of a vertex as the tip of a leaf triangle its own pair of
slots. At a hub of a tree we use one pair for all incidences of that
tree at the hub, excluding any separately represented tip occurrences.
Different trees use different pairs. Incidences represented individually
retain their original bits.

Suppose that a set uses $p$ units of degree in $\widehat M$. Set the first $p$
slots to one in the reference word. A turn with both incidences in
the set exchanges one edge for another, so we omit it at the physical
gate. For each turn with just one incidence in the set assign this
incidence a distinct slot, occupied if it is red and unoccupied if
it is blue. There are enough slots. Indeed, there are at most $p$
red changes in the set and each blue change needing a slot is paired
with a different old edge outside the set. There are only $2-p$ such
edges. Keep the incidence sign at each assigned slot, and use zero
at every unchanged position. By the same argument any choice of
changes respecting the internal turns uses at most two units of degree
in the set.

Each remaining turn at the physical gate gives a trail from its
negative to its positive terminal. Every subset of these turns
preserves the required degree two. Each changed bit occurs once,
so with affine weights the gains add up to the full change in value.
At the other end of every slot wire use the opposite sign. These
conventions also apply to an ordinary edge. Such an edge might
belong to a visible triangle, in which case we use its sign
\emph{after} reorientation.

\paragraph{A triangle represented separately.}
Later we will be left with a family of edge-disjoint triangles to
forbid. We can then assign each of their edges to a unique triangle
and account for its weight there. We use a gate on six slots for
each such triangle, two at each of its vertices.
Each slot is joined to its physical vertex.
The gate allows exactly the words whose three counts of occupied
slots are the degrees of a proper subset of the triangle. Its value
is the weight of this subset.

\begin{lemma}\label{lem:triangle-gate}
The six-slot table is a valuation. If the triangle is visible, prescribe
one turn within the triangle. With this prescription the changes at
the gate can be grouped as in Lemma~\ref{lem:cycles}, and their total
gain is the weight of the inserted edges minus that of the deleted edges.
The same holds for an invisible triangle without a prescription.
\end{lemma}
\begin{proof}
The possible degree triples are $(0,0,0)$ and the permutations of
$(1,1,0)$ and $(2,1,1)$. Each determines the edges uniquely. On a
triangle $abc$ give each slot at $a$ price
$(w_{ab}+w_{ac}-w_{bc})/2$, and define the other prices cyclically.
The sum of the prices at the ends of each edge equals its weight.
Thus the value is additive on allowed words.

Consider two such words and a specified differing bit. If there is
an opposite difference at the same vertex, exchange the two there.
Otherwise the specified difference is in the direction of the
difference of the counts at this vertex. If the triples are at
distance two in the $\ell_1$-norm, choose a second differing bit so
as to interchange the triples. The only other possibility for distinct
triples is $(0,0,0)$ and, up to permutation, $(2,1,1)$. Exchange
one bit at the vertex with count two and one at a vertex with count
one, including the specified bit. Both new triples represent single
edges. In each case the sum of the values is preserved.

In a visible triangle there is a red change and a blue change,
since neither color contains the whole triangle. We prescribe the
turn between them at their common vertex. Distinct triangles of our
edge-disjoint family cannot prescribe turns on the same incidence.
After applying Lemma~\ref{lem:reorient}, join the changes at all
turns internal to the triangle
and end the remaining incidences at their assigned slots. This gives
directed trails, using the negatives of the physical signs at their
terminals. On changing any collection of whole trails, the counts
at the three vertices agree with the resulting slot counts. An
invisible triangle has an edge missing in both words. In a visible
triangle the prescribed turn keeps one of its two edges missing,
whether we change the trail containing the turn or leave it unchanged.
Thus the resulting edge set is always proper. The gain is precisely
the signed weight of the changed edges. Adding over the groups counts
every changed edge once.
\end{proof}

\subsection{Which triangles do we have to consider?}\label{sec:facet}

We now return to~\eqref{eq:goal}. Fix a normalized solution with
edge marginals $x$. Suppose for a contradiction that some rational
weight function $w$ satisfies
\[
  w(M)=\max_{X\in\mathcal M}w(X)=W,\qquad w\cdot(x-M)>0.
\]
Of all such weight functions choose one for which the number of
optimal matchings in $\mathcal M$ is largest. There are only
finitely many matchings, so such a choice exists. We will use the
ties to ensure that every edge occurs in some optimum and that every
vertex has spare degree in some optimum.

\begin{lemma}\label{lem:more-ties}
Let $a$ be a rational weight function for which $M$ is optimal
in $\mathcal M$, some matching in $\mathcal M$ is strictly worse,
and $a\cdot(x-M)\le 0$. Then some $w$-optimum is strictly worse
than $M$ for $a$.
\end{lemma}
\begin{proof}
Otherwise put
\[
 t=\min_{\substack{X\in\mathcal M\\a(X)<a(M)}}
              \frac{w(M)-w(X)}{a(M)-a(X)}.
\]
Every numerator is positive. In passing from $w$ to $w-ta$, the
gap between $M$ and $X$ decreases by $t(a(M)-a(X))$. Thus all
previous optima remain optimal and a minimizer of the displayed
ratio also becomes optimal.
But $(w-ta)\cdot(x-M)\ge w\cdot(x-M)>0$, contrary to our choice
of $w$.
\end{proof}

In particular every edge occurs in some $w$-optimum. Indeed, if it
is absent from $M$, apply Lemma~\ref{lem:more-ties} with weight $-1$
on this edge and zero elsewhere. The matching containing just this
edge witnesses strict slack, and $x$ is nonnegative. It follows that
$w$ itself is nonnegative, since deleting an edge of negative weight
would improve an optimum containing it. Also, for each vertex there
is a $w$-optimum leaving at least one unit of its degree unused. If
$M$ saturates the vertex, use the incidence vector of the vertex star
for $a$. The degree bound on $x$ applies and the empty matching
witnesses strict slack. The optima witnessing these properties need
not coincide.

\paragraph{What if we allow all triangles?}
We claim that this strictly increases the optimum for $w$. Suppose
otherwise. Make each vertex of the doubled graph a degree-two gate
and use all the edges as wires, imposing no triangle constraints.
Give each edge in the first copy its weight at one of its ends and
set all other prices to zero. The fixed extension of $M$ is an optimal
assignment. Indeed, every assignment projects to a $2$-matching
of weight at most $W$.

Now ask one question for each gate individually. Use the original
incidence signs, without reorientation. They sum to zero at the gate
and have opposite signs on a wire. Pair the changes into turns as
in Lemma~\ref{lem:reorient} with no prescriptions. As shown above,
Lemma~\ref{lem:cycles} supplies the masses for these turns, with gain
equal to the change in the weights assigned to the gate. Taking
expectations and adding up over the gates gives $w\cdot(x-M)$,
contradicting Lemma~\ref{lem:cert}. This argument needs only $k\ge3$.

Choose an inclusion-minimal family $\mathcal T$ of triangles such
that the maximum weight of a $2$-matching avoiding $\mathcal T$ is
still $W$. By the preceding paragraph $\mathcal T$ is nonempty.
Each triangle of $\mathcal T$ is \emph{indispensable}, i.e., allowing
it increases the optimum strictly. We shall replace parts of this
family successively, retaining all systems constructed earlier.
These systems interact with the remaining graph only through the
units of degree they use at each vertex.

For each replacement we prove that the new optimum is at most $W$
and that every choice satisfying the constraints being replaced
can be represented at no loss in weight and with the same degree at
each vertex. All other choices remain fixed. Consequently the original
optimal solutions remain optimal. For each remaining triangle the
solution witnessing its indispensability can be represented in the
same way, since it avoids all triangles being replaced. This proves
that the triangle remains indispensable and that the required
properties of the optima persist throughout the sequence.
\section{The forest of shared edges}\label{sec:prices}

Suppose that an edge $uv$ belongs to at least two forbidden
triangles. For each of these triangles, how many of its other two
edges can again be shared by forbidden triangles? We will see that
at most one can be shared. In fact, all shared edges form a forest.
For this we use that each remaining prohibition is indispensable
for the given objective.

We need this property even after replacing some of the triangles.
Recall the two requirements of Section~\ref{sec:facet}. At the
current step we have a simple graph and a family $\mathcal T$ of
triangles, of which only those in $\mathcal T$ are forbidden. The
systems constructed so far contribute a valuation on binary
\emph{occupancy variables}. Each of these variables belongs to a
vertex and, when selected, uses one unit of its degree bound. Several
variables, even from different systems, may belong to the same vertex.
Their combined load plus the number of selected ordinary edges there
is at most two. We add the value of the occupancy word to the weight
of the ordinary edges. We require the all-zero word to be allowed
and to have value zero. Initially there are no occupancy variables.

The proof has two steps. We first show how to exchange units of
capacity between two solutions. We then compare the gain from
allowing a triangle with the gain we would obtain if we could use
one of its edges twice. The latter gains will rule out cycles of
shared edges.

\subsection{Exchanging two reservations}\label{sec:reservations}

Why is it useful to keep track of individual units of the degree
bound? Suppose that we delete a vertex $a$ in one solution and a
vertex $b$ in a second solution. We would like to compare their total
weight with what we obtain by deleting both vertices in one solution
and neither in the other. We will see that there is just one other
outcome to consider. Each solution may have one unit available at
each of $a$ and $b$.

We start with two ordinary $2$-matchings $A$ and $B$. Color their
edges red and blue, respectively, allowing both colors on a common
edge. A \emph{turn} pairs an exclusively red and an exclusively blue
edge at a common endpoint. We may use each incidence in at most one
turn. For $P\subseteq A\triangle B$ put
\[
  \sigma_P(v)=d_{A\cap P}(v)-d_{B\cap P}(v).
\]
Interchanging the colors on $P$ changes the red degree at $v$ by
$-\sigma_P(v)$ and the blue degree by $\sigma_P(v)$.

\begin{lemma}\label{lem:switch}
Let $A$ and $B$ avoid a prescribed family of triangles. There is a
partition of $A\triangle B$ into parts $P$ with
$\sum_v|\sigma_P(v)|\le 2$. We may interchange the colors on the
union of \emph{any} subfamily of the parts. Both resulting matchings
avoid the prescribed triangles, and both degrees at each vertex lie
between the two original degrees there.
\end{lemma}

There is a short way to obtain this lemma from Theorem~4 of the
preprint of Kobayashi and Noguchi~\cite{KN}. They partition
$A\triangle B$ into alternating trails, each of which can be switched
individually in both matchings. Consider a prescribed triangle in
$A\cup B$. One of the two exclusive colors occurs just once, say on
edge $e$. The trail containing $e$ must contain an edge of the
opposite exclusive color in the triangle. Otherwise switching this
trail alone would complete the triangle. These two edges keep opposite
colors under \emph{any} choice of trails to switch. Moreover, only the
ends of a trail contribute to its degree difference. It remains to
merge parts as in the last paragraph of the proof below.

\begin{proof}[Direct proof of Lemma~\ref{lem:switch}]
A prescribed triangle in $A\cup B$ contains edges of both exclusive
colors. If we put two such edges in the same part, we may switch this
part without making the triangle monochromatic. The difficulty is
that turns doing this for different triangles might use the same
incidence. Fortunately, the denser the graph, the easier it is to
put many edges in a single part.

Consider \emph{all} triangles in $A\cup B$, joining two if they
share an edge. Take the edges of one connected component of triangles
and call the resulting graph $J$. Single edges outside all triangles
can be treated as separate parts. Write $s=|V(J)|$ and $a=|E(J)|$.
For $P=E(J)\cap(A\triangle B)$ we have
\[
 |\sigma_P(v)|+d_J(v)
 \le 2\max\{d_{A\cap E(J)}(v),d_{B\cap E(J)}(v)\}\le4.
\]
Thus $\sum_v|\sigma_P(v)|\le4s-2a$. If $a\ge 2s-1$, we can take
$P$ as a single part, omitting it if empty.

We show next that for $a\le 2s-2$ we can cover all prescribed
triangles of $J$ by turns. For now we consider only the edges of $J$.
A turn covers a triangle if both of its edges belong to the triangle.
Call a vertex touched if it is incident to a common edge.
At every touched vertex pair its two exclusive incidences if
both exist. Also, for each prescribed triangle with a common edge,
pair the two other edges at the opposite vertex. These turns are
compatible. Indeed, at a touched vertex there is at most one
exclusive incidence of each color. At an untouched vertex $x$, two
turns forced by common edges could use the same incidence $xy$
only if $y$ were incident to two common edges in addition to $xy$.
Every prescribed triangle meeting a touched vertex is now covered.
Every turn used so far involves a touched vertex, so no triangle on
three untouched vertices needs one of its incidences.

Suppose that some remaining triangles cannot be covered. Let
$\mathcal F$ be an inclusion-minimal such family and $D$ the union
of its edges, all singly colored. We use only turns belonging to
triangles that we want to cover, one per triangle. In particular,
\emph{every possible turn of a triangle in $\mathcal F$ must conflict
with a possible turn of another triangle of $\mathcal F$}. Otherwise
we could first cover all the other triangles and then add this turn.
Also, $\mathcal F$ is connected under edge sharing, since turns on
edge-disjoint families do not interfere.

\smallskip
\noindent\emph{No vertex of $D$ has degree two.}
Suppose that $x$ has neighbors $a,b$ only. The edges $ax,bx$ have
the same color, say red, since a turn at $x$ would have no conflict.
Thus $ab$ is blue. Cover $\mathcal F-\{abx\}$. To prevent us from
adding a turn at $a$ or $b$, the edge $ab$ must be paired at $a$
with some red edge $ac$ and at $b$ with some red edge $bd$.
These turns cover $abc$ and $abd$, so $c\ne d$. The edges $ad,bc$
exist and must be blue. This accounts for every incidence at $a,b$.

Now discard all triangles containing $a$ or $b$ and cover the
remaining ones. We can put back $abx,abc,abd$ using the turns
$(ax,ab)$ at $a$, $(ca,cb)$ at $c$ and $(da,db)$ at $d$.
The only other possible triangles to put back are $acd,bcd$.
Use $(ac,ad)$ at $a$ and $(bc,bd)$ at $b$ for these if needed.
All the new turns are disjoint in their incidences, a contradiction.

\smallskip
\noindent\emph{A vertex of degree three forces a small graph.}
Starting from any set of vertices containing a triangle of $J$, we
can add all other vertices of $J$ one at a time with at least two
neighbors already present. To see this, follow the order in which the
triangles are reached from the initial triangle. Hence a set of $t$
vertices containing a triangle spans at most $2t-2$ edges of $J$.
Applying this to $V(D)$ gives a vertex $x$ of degree three in $D$.
Let $xa,xb$ be red and $xc$ blue, interchanging colors if necessary.
At least one triangle of $\mathcal F$ uses $xc$, and both $xca$ and
$xcb$ must belong to $\mathcal F$ by the conflict condition at $x$.

If $ab\in E(D)$, these four vertices induce a $K_4$. Otherwise
$ca,cb$ cannot both be blue, since $cx$ is already blue. Also,
$ca,cb$ cannot both be red. Indeed, cover the family without $xca,xcb$.
At $x$ either triangle can be covered and at $c$ the incidence of
$cx$ is still free. At most one of $ca,cb$ is paired at $c$, since
there is room for at most one further blue incidence. Thus we can
cover one triangle at $c$ and the other at $x$.

We are left, up to symmetry, with $ca$ blue and $cb$ red. The
turn $(ax,ac)$ at $a$ must conflict with another turn. It cannot
conflict on $ax$, since $ab$ is absent and $x$ has only the three
neighbors given above. Hence $ac$ belongs to a second triangle $acd$.
Similarly the turn $(cx,cb)$ at $c$ cannot conflict on $cx$, since
$ca$ is blue. Thus $bc$ belongs to a second triangle $bcd'$.
Since $c$ has degree at most four, $d=d'$. We obtain a four-cycle
$x,a,d,b,x$ with center $c$ adjacent to all four vertices.

In either case we have found $2t-2$ edges on $t$ vertices, for
$t=4$ or $t=5$, containing a triangle of $\mathcal F$. There can be
no further vertex of $D$. Otherwise we grow this set within $D$,
using the connectivity of $\mathcal F$. Each new vertex contributes
at least two edges and the last one contributes at least three. This
contradicts the bound on $V(D)$.

\smallskip
\noindent\emph{Neither small graph is possible.}
On four vertices each triangle offers two possible centers of a
turn, and each vertex occurs among the choices of at most two
triangles. Hence every $k$ triangles have at least $k$ choices
between them. Hall's theorem~\cite[Theorem~1]{Hall} gives distinct
centers and thus compatible turns. On five vertices the four-cycle
and its four spokes already use all eight possible edges of $D$.
Each rim edge belongs to just one triangle, necessarily a member of
$\mathcal F$. At a rim vertex the two rim edges must have the same
color. Otherwise exactly one makes a turn with the spoke, and this
turn has no conflict. All rim edges therefore have the same color
and all spokes have the opposite color, violating the degree bound
at the center. This proves the claimed cover.

\smallskip
\noindent\emph{Forming the parts.}
In each sparse component follow the chosen turns. Each resulting
trail, possibly closed or consisting of one edge, gives one part.
All internal incidences cancel, so the sum of absolute degree
differences of a part is at most two. The parts obtained in both
the sparse and the dense cases preserve all prohibitions under
arbitrary simultaneous switches.

Finally, if two parts $P,Q$ have opposite nonzero differences at
some vertex, merge them. By integrality,
\[
 \|\sigma_{P\cup Q}\|_1
 \le \|\sigma_P\|_1+\|\sigma_Q\|_1-2\le2.
\]
This only restricts the allowed switches. When no such merge is
possible, all differences at a vertex have the same weak sign and
sum to $d_A(v)-d_B(v)$. Hence the two degrees stay between the
original ones under every switch.
\end{proof}

We now allow occupancy variables. Label the two units at each
vertex separately and call a set of units a \emph{reservation} if
they are to remain unused. Deleting a vertex amounts to reserving
both units there, so all its occupancy variables have to be zero.
We add a label $d$ that consumes no capacity. Include $d$ precisely
when the number of reserved units is odd. This makes every label
set even. Exchanging a label together with $d$ exchanges just one
unit of capacity.

\begin{lemma}\label{lem:exchange}
Consider two reservations and a feasible solution for each. Given
any label in their symmetric difference, we can exchange it together
with a second label in the symmetric difference and obtain two
solutions of at least the original total weight. No ordinary edge
absent from both solutions is introduced. At every vertex deleted in
one input the combined multiplicity of each incident ordinary edge
and each occupancy variable is preserved.
\end{lemma}

\begin{proof}
Represent each reservation label at a vertex and each occupancy
variable by an edge to a separate new leaf. We complete the two
solutions so that only leaves can have different degrees in them.
To this end give each original vertex two private neighbors. Join
all these neighbors in a clique, add two more vertices to the clique
and attach the leaf for $d$ to one of the latter. Require degree two
at every original vertex and degree one at each clique vertex.
All new edges have weight zero and only the original prohibitions
apply. Use as many private neighbors as needed at each vertex.
The number of occupied variables is even, since their valuation
allows the empty word. Ordinary edges use an even number of units
as well. Thus the number of private neighbors used has the same
parity as the number of reserved units. Counting also the edge for
$d$ if selected, an even number of clique vertices are matched
outside the clique.
Pair the remaining clique vertices arbitrarily.

Ignore the valuation for the moment and apply Lemma~\ref{lem:switch}
to the completions. All degrees except those of the leaves agree.
Thus each part affects at most two leaves, and by the degree-sum
formula it affects an even number. Each differing leaf occurs in
exactly one part. We obtain a pairing of all differing labels,
including the occupancy variables.

For each part affecting two leaves we may take either of its two
color classes. On the two leaf bits this gives a valuation with
just two complementary allowed words, priced by the corresponding
ordinary edges. For a part affecting no leaves take the better color
class. Add the common edge weights and fix the common leaf bits.
The resulting valuation on the leaf bits realizes both input words
at no loss. Any combination of the individual choices is feasible
by simultaneous switching.

Restore the occupancy valuation by identifying each argument with
its leaf bit. This amounts to fixing the parity of the two bits to
zero in Lemma~\ref{lem:parity}. Apply~\eqref{eq:exchange} to the
resulting valuation on the reservation labels. The maximizing lifts
of the two new label sets give the required solutions.

For the last assertion consider a vertex deleted in the first
solution. Its two incidences in that completion are reservation
edges. In the part containing any differing ordinary edge or occupancy
edge there, the degree difference at this vertex is zero. Hence the
part also contains a differing reservation edge there. The outputs
still differ at its label, so they use the two color classes of the
part once each.
\end{proof}

We may also attach weighted edges to distinct new leaves and use
their labels as additional arguments. Each selected edge of this
kind uses one unit at its original endpoint. We include $d$ if and
only if the number of reservations plus the number of selected
argument edges is odd. The same proof applies with the additional
weights included in the corresponding parts. Labels common to both
sets stay fixed. When reservations are specified by counts, choose
nested label sets at each vertex.
We may equivalently specify available capacity by complementing both
reservation bits. Adding an affine function of the labels preserves
the exchange inequality.

For example, start with both units reserved at $a$ in the first
solution and both at $b$ in the second. Exchange one label at $a$.
Its partner is either the other label at $a$, giving both deletions
in the same solution, or a label at $b$, giving one reservation at
each vertex in each solution. We will use this argument also when
both inputs have additional reservations in common.

\subsection{The gain from allowing one triangle}

Write $W$ for the current optimum, including the valuation on the
occupancy variables. For a vertex set $U$, let $z(U)$ be the loss
in optimum weight on deleting $U$. We abbreviate
$z(\{i\})$ by $z_i$ and $z(\{i,j\})$ by $z(ij)$. For $K\in\mathcal T$
let $D_K>0$ denote the increase in optimum weight when we allow $K$.
Recall that each prohibition is indispensable. Hence every optimum
after this relaxation contains all of $K$. Its three vertices are
saturated, so the remaining solution is an optimum with these
vertices deleted. Conversely we may add $K$ to any such solution.
It follows that
\[
                         D_K=w(K)-z(V(K)).
\]
For $e=ij$ let
\[
 D_e=\max\bigl(\{0\}\cup\{D_K:K\in\mathcal T,\ e\in K\}\bigr),
 \qquad q_e=2w_e-z(ij),\qquad r_e=z_i+z_j-z(ij).
\]
In particular, $q_e$ is the gain we would obtain by using two
copies of $e$ next to an optimum with $i$ and $j$ deleted. The
second copy appears only in the analysis. We call $r_e$ the
\emph{rebate} on $e$. It measures how much we save by deleting
$i$ and $j$ together instead of charging the two losses separately.
Call $e$ \emph{strong} if $q_e>D_e$, and
\emph{tied} if $q_e=D_e>0$. An edge contained in just one
triangle of $\mathcal T$ is \emph{private}. We call the triangles
of $\mathcal T$ containing $e$ the \emph{pages} of $e$, and their two remaining edges
the \emph{spokes} of the respective page.

\begin{lemma}\label{lem:shared}
For any two distinct pages $K=uva$ and $L=uvb$ of $uv$ we have
\[
                         q_{uv}\ge D_K+D_L.
\]
In particular every edge shared by two or more pages is strong.
\end{lemma}

\begin{proof}
For later use, observe that this proof requires positive gains
only for $K$ and $L$.
Consider an optimum when we allow $K$ and one when we allow $L$.
Remove the respective triangles. In the graph with $u,v$ deleted
we now have solutions with two reservations at $a$ and two at $b$,
respectively. Exchange at one of the labels of $a$ by
Lemma~\ref{lem:exchange}. If both new solutions reserve one unit
at each of $a,b$, insert the paths $auvb$ and $avub$, respectively.
Neither path creates a triangle, even if $ab$ is present. The two
paths together use exactly the six original edge occurrences.
This would give two feasible solutions with total weight at least
$2W+D_K+D_L>2W$.

Thus one solution reserves both units at both vertices and the other
reserves none. Insert the cycle $uavbu$ into the first. This puts
back all four spokes, leaving just the two copies of $uv$ unaccounted
for. The first solution now has weight at most $W$ and the second
at most $W-z(uv)$. Hence
\[
                    2W+D_K+D_L\le W+W-z(uv)+2w_{uv}.
\]
\end{proof}

The next lemma tells us how a triangle on a strong edge can
occur in an optimum. Its last part will be useful when we compare
the optimum with a second matching. If both spokes are present, they
are part of a four-cycle whose other two edges are prescribed by a
second page.

\begin{lemma}\label{lem:page}
Let $K=ijk\in\mathcal T$, let $e_s$ be the edge of $K$ opposite $s$,
and suppose that $e_i$ is strong.
\begin{enumerate}[label=\textup{(\roman*)}]
\item If $q_{e_j}<D_K$, no optimum contains just $e_j$ out of $K$.
\item If $q_{e_j}\ge D_K$, then $q_{e_k}<0$.
\item If an optimum contains the two spokes of $K$ on $e_i$ and
omits $e_i$, these spokes lie on a four-cycle with the two spokes of
another page of $e_i$.
\end{enumerate}
\end{lemma}

\begin{proof}
Delete the three edges of $K$ and keep all remaining prohibitions
whose edges are still present. At each $s\in V(K)$ make $y_s$ units
available to this exterior problem, leaving $2-y_s$ units for the
edges of $K$. Let $F(y)$ be the exterior optimum for capacities
$y=(y_i,y_j,y_k)$ of even sum, plus
\[
  \sum_{s\in V(K)} w_{e_s}
  \left(1+y_s-\tfrac12\sum_{t\in V(K)}y_t\right)-W.
\]
Indeed, to fill the remaining units on $K$ we need a total edge
multiplicity of $3-\frac12\sum_t y_t$. Subtracting the $2-y_s$
incidences at $s$ gives the displayed coefficient of $e_s$.
Some capacities give a virtual choice of edges. For instance,
$200$ uses $e_i$ twice.
By Lemma~\ref{lem:exchange}, $F$ satisfies exchange. Write $q_s=q_{e_s}$
locally and $D=D_K$. We use the following table and its permutations
of $i,j,k$. A string of three digits lists $y_i,y_j,y_k$ in this order.
\[
\begin{array}{lll}
 F(000)=D,&F(200)=q_i,&F(220)=u_k,\\
 F(011)=m_i\le 0,&F(211)=b_i,&F(222)\le 0.
\end{array}
\]
For instance $011$ inserts the path centered at $i$. It creates
no forbidden triangle since $i$ was deleted and $e_i$ is absent. Inserting the single edge for $211$ can violate
at most one other page of $e_i$. Thus whenever $q_i\ge D$, we have
$b_i\le q_i-D$ by Lemma~\ref{lem:shared}. In fact, a newly completed page $L$
would give $b_i\le D_L\le q_i-D$.

Exchange at $i$ between $200$ and $020$. The second label is at
$i$ or $j$, giving $000,220$ or $110,110$, respectively. Exchanging
in reverse between $000$ and $220$ likewise gives $200,020$ or
$110,110$. Thus
\[
 q_i+q_j\le\max\{D+u_k,2m_k\},
 \qquad D+u_k\le\max\{q_i+q_j,2m_k\}.
\]
If an optimum uses just $e_j$, then $b_j\ge0$. Exchange between
$200$ and $121$ at $i$ gives
\[
 q_i+b_j\le\max\{m_k+b_i,m_j+u_k\}.
\]
Since $m_k+b_i\le q_i-D<q_i+b_j$, we obtain $u_k\ge q_i$.
Now $D+u_k>0\ge2m_k$, so $D+u_k\le q_i+q_j$ and hence $q_j\ge D$.
This proves~(i).

For~(ii), $q_j\ge D$ implies $u_k=q_i+q_j-D>D$.
Exchange between $220$ and $002$ at $k$ gives
\[
 u_k+q_k\le\max\{D+F(222),m_j+b_j,m_i+b_i\}<u_k.
\]
For~(iii), take the exterior of the given optimum at $011$ and an
optimum at $200$. Their combined adjusted weight is $q_i$. Exchange
at $i$ gives either $110,101$ or $000,211$. The former has weight at
most zero. In the latter the actual solution obtained for $211$ has
adjusted weight at least $q_i-D>0$. Thus inserting $jk$ completes
another forbidden triangle. Its spokes must come from the given
optimum since both $j$ and $k$ were deleted at $200$. This gives the
four-cycle.
\end{proof}

\subsection{The forest}

Let $H$ consist of all strong and tied edges. We call its edges
\emph{eligible}. Every shared edge is strong by
Lemma~\ref{lem:shared}. Consequently a tied edge is private to one
page. We include the tied edges now because some of them will be
useful when replacing the shared edges later on. For any eligible
edge $e=ij$, the identity
\[
                 2w_e=z_i+z_j-r_e+q_e
\]
relates its weight to the costs of deleting its endpoints. To use
this identity around a cycle, we first compute the cost of deleting
the vertices of a path.

\begin{lemma}\label{lem:forest}
The graph $H$ is a forest. For every $e\in E(H)$ we have $r_e\ge0$,
and for each path $P$ of $H$ we have
\begin{equation}\label{eq:pathloss}
               z(V(P))=\sum_{v\in V(P)}z_v-\sum_{e\in E(P)}r_e.
\end{equation}
\end{lemma}

\begin{proof}
For $e=ij\in E(H)$ exchange between optima deleting $i$ and $j$,
respectively. If we obtain the deletion of both and of neither,
then $z(ij)\le z_i+z_j$. Otherwise both solutions reserve one unit
at each of $i,j$. Insert $ij$ in each. It was absent from both input
solutions. If the two insertions violate a page each, the pages are
distinct by preservation of the multiplicities of the spokes at $i$.
The sum of their gains is at most $q_e$ by Lemma~\ref{lem:shared}.
This also holds for at most one violation since $q_e\ge D_e$. Thus
\[
             2W-z_i-z_j+2w_e\le 2W+q_e,
\]
again giving $r_e\ge0$.

We prove~\eqref{eq:pathloss} by induction, the assertion being
immediate for at most two vertices. Let $A$ and $B$ be the vertex
sets obtained by dropping the first and the last vertex of $P$,
respectively. Write $I=A\cap B$ and $U=A\cup B$. Exchange between
the deletions of $A$ and $B$. Add $2w(P)$ to every combined weight
in this comparison. Denote the input weight after this addition by $S$. We have
\[
 S=2W-z(A)-z(B)+2w(P)
   =2W+\sum_{e\in E(P)}q_e+\sum_{e\in E(P[I])}r_e
\]
by induction. Here every internal vertex is counted twice in both
$z(A)+z(B)$ and the sum of the endpoint costs along $P$, and only
the edges inside $I$ contribute a rebate twice in $z(A)+z(B)$.
If both outputs delete $I$ and reserve one unit
at each end, insert $P$ in both. The endpoints were deleted in
different inputs, so the edge joining them is absent from both
outputs. No triangle is created. This gives total weight at most
$2W<S$, a contradiction. Thus the exchange must give the deletions
of $I$ and $U$, and their optimum total, with the same addition, is
at least $S$.

Exchange in the reverse direction, starting with these two optima.
Now the edge joining the endpoints can occur, but in at most one
output by Lemma~\ref{lem:exchange}, since one input deletes both
endpoints. In the split case the two path insertions can therefore
complete at most one forbidden triangle $K$, and only when $P$ has
two edges. Even then $q_e\ge D_K>0$ on both edges, so the total is
at most $2W+D_K<S$. This rules out the split again. We conclude that
$z(I)+z(U)=z(A)+z(B)$, proving~\eqref{eq:pathloss}.

Suppose that $H$ contains a cycle $C$. Omit an edge $f$ of minimum
$r$-value to get a path on $V(C)$. By~\eqref{eq:pathloss}, deleting
$V(C)$ and inserting the entire cycle gives a gain of
\[
 w(C)-z(V(C))=\tfrac12\sum_{e\in E(C)}(q_e+r_e)-r_f
              \ge \tfrac12\sum_{e\in E(C)}q_e>0.
\]
Thus $C$ itself must be a prescribed triangle. But then the gain is
at least $3D_C/2$, although allowing $C$ alone gives exactly $D_C$.
\end{proof}

We next show that on the strong edges of any one tree all but at most
one of the $r$-values vanish. Here we use that each edge occurs in some
optimum and that for each vertex there is an optimum leaving at least
one unit of its capacity unused.

For vertices $i,j$ let $\rho_{ij}$ be the loss incurred by reserving
one unit at each of them, so that $\rho_{ii}=z_i$. Then
\begin{equation}\label{eq:rho}
 0\le \rho_{ij}\le\min\{z_i,z_j\},
 \qquad \rho_{ik}\ge\min\{\rho_{ij},\rho_{jk}\},
 \qquad w_e=\rho_{ij}+\max\{q_e,D_e\}\quad(e=ij).
\end{equation}
To see the second inequality, exchange between the reservations
$\{j,d\}$ and $\{i,k\}$ at $j$, using distinct labels for repeated
vertices. The first loss is zero. The result either includes one of
the pairs $ij,jk$, or reserves all four labels in one solution. In
the latter case use monotonicity of the loss under extra reservations.
To obtain the upper bound on $\rho_{ij}$, apply the second
inequality to the triple $i,j,i$ and use symmetry. When all three
vertices coincide the inequalities are immediate.

For the last identity, deleting $e$ from an optimum using it, or
from an optimum allowing a page of gain $D_e>0$, gives
$\rho_{ij}\le w_e-D_e$. Inserting $e$ alone after deleting its ends
gives $\rho_{ij}\le z(ij)-w_e$. Conversely, in an optimum for the
two reservations, either $e$ is present and isolated, or we can add
it at the expense of violating at most one page. In the first case
the weight is at most $W-z(ij)+w_e$, in the second at most
$W+D_e-w_e$. Thus
\[
 \rho_{ij}=\min\{z(ij)-w_e,w_e-D_e\}
           =w_e-\max\{q_e,D_e\}.
\]
In particular, if $e$ is strong, every optimum
for the two reservations uses $e$.

\begin{lemma}\label{lem:root}
Write $\rho_e=\rho_{ij}$ for $e=ij$. On any nontrivial path $P$
of $H$ with ends $a,b$,
\[
                 \rho_{ab}=z(V(P))-w(P)=\min_{e\in E(P)}\rho_e.
\]
Each tree of $H$ can be rooted at a vertex or at an edge. Orient all
other edges outwards. For every such edge $i\to j$,
\[
                  \rho_{ij}=z_i<z_j,\qquad w_{ij}=z_j-r_{ij}.
\]
If $ij$ is strong, then $r_{ij}=0$.
\end{lemma}

\begin{proof}
Insert $P$ after deleting its vertices.
By~\eqref{eq:pathloss} and~\eqref{eq:rho},
\[
 \rho_{ab}\le z(V(P))-w(P)
       =\sum_{e\in E(P)}\rho_e-\sum_{v\in V(P)\setminus\{a,b\}}z_v.
\]
Fix any edge of the path. Pair every other edge with its endpoint
closer to the fixed edge and use $\rho_e\le z_v$ there. Thus the
right hand side is at most the minimum $\rho_e$. The reverse bound
follows by repeated application of~\eqref{eq:rho}.

Mark the end $v$ of an edge $e$ if $\rho_e<z_v$. By the path equality
for two edges, each vertex receives at most one mark. Every edge
$ij$ receives at least one mark since
$2\rho_{ij}=z_i+z_j-r_{ij}-q_{ij}<z_i+z_j$.
Thus a tree on $s$ vertices has between $s-1$ and $s$ marks.
Consequently there is either one unmarked vertex or one edge
marked at both ends. Take it as root. On an outward edge
$i\to j$ the mark is at $j$ alone, proving the displayed relations.

For a strong outward edge take an optimum leaving one unit at $j$
unused. Exchange its reservations $\{j,d\}$ with those of an optimum
deleting $i$. The combined loss is $z_i$. Reserving all four labels
in one solution would force an optimum for the pair $ij$ omitting
$ij$. Indeed, this solution would have loss at most $z_i=\rho_{ij}$
and both units reserved at $i$. This contradicts the strong edge
property following~\eqref{eq:rho}. Thus we obtain the pair $ij$ and
the pair $\{i,d\}$, with both solutions optimal for their reservations.
The former contains $ij$, which must come from the supplied optimum
deficient at $j$. Removing $ij$ from that optimum deletes $j$ entirely,
so $z_j\le w_{ij}=z_j-r_{ij}$, as desired.
\end{proof}

We are ready to choose the triangles to be replaced. If no edge
is shared, no such replacement is necessary. Otherwise take a
nontrivial connected
component $S$ of the graph of shared edges. It is a tree in $H$.
Take \emph{all} pages containing an edge of $S$. This collection is
closed under edge sharing. Indeed, any other shared edge of such a
page meets the first one, and hence belongs to $S$.

Form a tree $T$ from $S$ by adding the other eligible edges of the
chosen pages. Each added edge is private and pendant. It is incident
to $S$, and its other endpoint must be new by acyclicity. Every
chosen page contains either one or two edges of $T$, including at
least one shared edge. Only one shared edge of $T$ can have positive
rebate, by Lemma~\ref{lem:root}. We will adjust the treatment of the
private edges after computing the cost of the tree.
\section{The cost of a tree}\label{sec:tree}

Suppose that we delete a whole tree and then give back one unit
of capacity at $i$ and one at $j$. By how much can the optimum
increase? On a path from $i$ to $j$ there is a simple way to bound
this gain. Insert the path and compare with the original optimum.
There are two difficulties. The insertion may complete a forbidden
triangle. Also, if the tree has branches, the vertices off the path
are still deleted. We will determine the cost of deleting a subtree
and bound the gain from returning two units of capacity in the same
induction.

\subsection{Deleting a subtree}

Throughout this subsection $U$ is a nonempty subtree of the forest
$H$ of eligible edges. We identify $U$ with its vertex set whenever
convenient.
Give an edge $e$ length $q_e+r_e$ and denote the resulting distance
in the tree by $d$. Let $P_{ij}$ be the path from $i$ to $j$, allowing $P_{ii}$ to
consist of the single vertex $i$. We set
\[
 Z(U)=\sum_{v\in U}z_v-\sum_{e\in E(U)}r_e,\qquad
 B_U=W-Z(U),\qquad L_{ij}=\frac{z_i+z_j-d(i,j)}{2}.
\]
The length of $uv$ is $z_u+z_v-2\rho_{uv}$ by~\eqref{eq:rho}.
Summing along the path and applying Lemma~\ref{lem:root}, we get
\[
 L_{ij}=Z(P_{ij})-w(P_{ij})=\rho_{ij}.
\]
For $i=j$ the same formula gives $L_{ii}=z_i$. Thus $L_{ij}$ is
the loss from reserving one unit at each of $i,j$ in the original
problem at this stage, with all of $U$ still present. We will
use it to bound the gain from making these units available again
when the entire subtree has been deleted. The distance expression
will make the cost of a detour particularly easy to compute.

We call each unit of capacity a \emph{slot}.
A solution for the pair $i,j$ in $U$ has all slots at the vertices of
$U$ reserved except for one at $i$ and one at $j$, or two at $i$ if
$i=j$. The available slots may be used or left empty. We call the
solution \emph{safe} if adding $P_{ij}$ neither
duplicates an edge nor completes a prescribed triangle. Whenever we
insert edges, we release the reservations needed for the insertion.
In particular, inserting the path releases the two reservations at each
of its internal vertices and one at each endpoint when $i\ne j$.
For $i=j$ there is nothing to insert. We write $w(X)$
for the total weight of a solution $X$, including the contributions
from the parts of the graph that we have already processed.

For example, if $U=P_{ij}$ and $X$ is safe, inserting the path
gives $w(X)+w(P_{ij})\le W$. Equivalently, $w(X)\le B_U+L_{ij}$.
The next lemma shows that the same bound holds in the presence of
branches and specifies the extra cost of completing a triangle.

\begin{lemma}\label{lem:subtree}
For every nonempty subtree $U$ we have $z(U)=Z(U)$. For a solution
$X$ for the pair $i,j$ in $U$, let
\[
 E_U(X;i,j)=w(X)-B_U-L_{ij}.
\]
If $X$ is safe, then $E_U(X;i,j)\le 0$. If $ij\in E(U)$ is absent
from $X$ and adding $ij$ completes a prescribed triangle $K$, then
$E_U(X;i,j)\le D_K$.
\end{lemma}

\begin{proof}
We prove the three statements simultaneously by induction on $|U|$.
For one vertex the statements are immediate. For two vertices the
deletion formula follows from the definition of $r_{ij}$. For
distinct terminals we may insert the edge if it is absent and
compare with $W$ or $W+D_K$, as appropriate.

\paragraph{A terminal at a leaf.}
The following observation applies even before we have proved
$z(U)=Z(U)$. Throughout the induction $B_U$ denotes the proposed
value $W-Z(U)$.

Let $k$ be a leaf of $U$ with neighbor $p$, and let $\lambda_k=z_k-r_{kp}$.
By induction the optimum after deleting $U-k$ is
$B_{U-k}=B_U+\lambda_k$. We first consider a safe solution with one
terminal at $k$. For the pair $k,k$ we have the upper bound
$B_U+\lambda_k\le B_U+z_k$. For $k,j$ with $j\ne k$ we add $kp$. The resulting
solution is safe for the pair $p,j$ in $U-k$, since inserting the
remaining path amounts to completing the insertion of $P_{kj}$.
Induction applies, and the bound follows from
\begin{equation}\label{eq:leafshift}
 \lambda_k+L_{pj}-w_{kp}=L_{kj}.
\end{equation}
Indeed, $Z(P_{kj})=Z(P_{pj})+\lambda_k$ and the path weight
increases by $w_{kp}$. This also settles the remaining case for
two vertices.

\paragraph{The deletion formula.}
Let $i$ and $j$ be distinct leaves of $U$, where $|U|\ge 3$.
Apply Lemma~\ref{lem:exchange} to optima obtained by deleting $U-i$
and $U-j$, respectively, exchanging one of the slots at $i$. If both
solutions after the exchange have the pair $i,j$ available, they are
safe. Indeed, $ij$ was absent in both input solutions and the path has
at least two edges. Let $e$ and $f$ be the incident leaf edges of $i$ and $j$,
respectively. By the leaf bound, the sum of the two weights is at most
\[
 2B_U+2L_{ij}<2B_U+\lambda_i+\lambda_j.
\]
Indeed, subtracting $2L_{ij}$ from $\lambda_i+\lambda_j$ gives
$d(i,j)-r_e-r_f\ge q_e+q_f>0$. The right-hand side of the display
is the input weight, a contradiction. Thus the exchange leaves all four slots
in one solution and none in the other. The optimum with all four slots
is $B_U+\lambda_i+\lambda_j$ by induction on $U-\{i,j\}$, and hence
$W-z(U)\ge B_U$. Only slots at $i,j$ can change hands in this
exchange. The other vertices of $U$ remain deleted.

For the reverse inequality exchange between optima with all four
slots and with none. Now the edge $ij$ may be present, but at most
one output can contain it by Lemma~\ref{lem:exchange}. Thus in
the split case at most one output is unsafe. This requires a
two-edge path $ip,pj$ and the prescribed triangle $K=ipj$. For
the unsafe output add $ip$. This insertion is feasible since $p$
was deleted. Inserting $pj$ next would complete $K$. Applying the
last assertion on $U-i$ to the pair $p,j$ and using
\eqref{eq:leafshift} gives the bound $B_U+L_{ij}+D_K$ before
adding $ip$. Since $D_K\le q_e$, the combined weight of the two
outputs is at most
\[
 2B_U+2L_{ij}+q_e\le 2B_U+\lambda_i+\lambda_j-q_f,
\]
strictly less than the input weight by the lower bound just proved.
The exchange therefore gives the two original deletion patterns
$U-i$ and $U-j$. Their combined optimum is
$2B_U+\lambda_i+\lambda_j$, so
\[
 (W-z(U))+(B_U+\lambda_i+\lambda_j)
 \le 2B_U+\lambda_i+\lambda_j .
\]
This proves $W-z(U)\le B_U$.

\paragraph{An exchange outside the path.}
Take any pair $i,j$ and a leaf $k$ different from both terminals.
Exchange between $X$ and an optimum after deleting $U-k$, starting at
a slot of $k$. If all four available slots end up in the same solution,
the other has weight at most $B_U$. In the former, the incidences at
$i,j$ are exactly those of $X$ by Lemma~\ref{lem:exchange}. Thus we
can apply induction to $U-k$, preserving safety or the two spokes of
the violated triangle. Indeed, the internal vertices of the path
are still deleted, and the only possible obstruction on a path of
two edges is the edge joining its terminals. On a path of one edge
both relevant spokes would be incident with the terminals. Comparing
with the input weight $w(X)+B_{U-k}$ gives the required bound on $X$.

Otherwise the two new solutions $X',X''$ have pairs $i,k$ and $j,k$,
respectively. Both $ik$ and $jk$ were absent in both inputs. Thus each new
solution is safe unless its path consists of the single edge $kp$
and adding this edge completes a prescribed triangle. Write
$E'=E_U(X';i,k)$ and $E''=E_U(X'';j,k)$. Since
$w(X)+B_U+\lambda_k\le w(X')+w(X'')$, we obtain
\begin{equation}\label{eq:leafex}
 E_U(X;i,j)\le E'+E''+r_{kp}-d(k,P_{ij})
             \le E'+E''-q_{kp}.
\end{equation}
Indeed, as illustrated in Figure~\ref{fig:detour}, the two new
paths together traverse the path from $k$ to $P_{ij}$ twice. Thus
\[
 L_{ik}+L_{jk}-L_{ij}
 = z_k-\tfrac12\bigl(d(i,k)+d(j,k)-d(i,j)\bigr)
 = z_k-d(k,P_{ij}).
\]
Subtracting $\lambda_k$ gives the first bound. The second follows
since the detour includes $kp$, of length $q_{kp}+r_{kp}$.

\begin{figure}[htbp]
\centering
\begin{tikzpicture}[x=1cm,y=1cm,font=\small]
\foreach \x/\side in {0/1,7.45/2}{
 \begin{scope}[xshift=\x cm]
 \coordinate (c) at (2.4,0); \coordinate (k) at (2.4,-1.85);
 \coordinate (p) at (2.4,-.92);
 \coordinate (i) at (0,0); \coordinate (j) at (4.8,0);
 \draw[gray!85!black,densely dashed,line width=.85pt] (c)--(k);
 \ifnum\side=1
   \draw[treeedge] (i)--node[above,pos=.25]{$P_{ij}$}(j);
   \draw[decorate,decoration={brace,amplitude=4pt},gray!80!black]
    (2.73,-.04)--node[right=5pt,black]{$d(k,P_{ij})$}(2.73,-1.81);
 \else
   \draw[old,rounded corners=3pt] (i)--(2.33,0)--(2.33,-1.67)--(k);
   \draw[new,rounded corners=3pt] (j)--(2.47,0)--(2.47,-1.67)--(k);
   \node[above,wine] at (1.1,0) {$P_{ik}$};
   \node[above,sea] at (3.7,0) {$P_{jk}$};
 \fi
 \foreach \pos in {1.15,3.65} \node[pt] at (\pos,0) {};
 \foreach \v/\dir in {i/left,j/right,c/above,p/left,k/below}
    \node[pt,label=\dir:$\v$] at (\v) {};
 \end{scope}}
\draw[arr,ink] (5.66,-.75)--(6.59,-.75);
\end{tikzpicture}
\caption{The exchange at the leaf $k$. Each edge of $P_{ij}$ belongs
to exactly one of the two new paths. Both paths use the edges from
$c$ to $k$. In particular, we pay twice for $kp$.}
\label{fig:detour}
\end{figure}
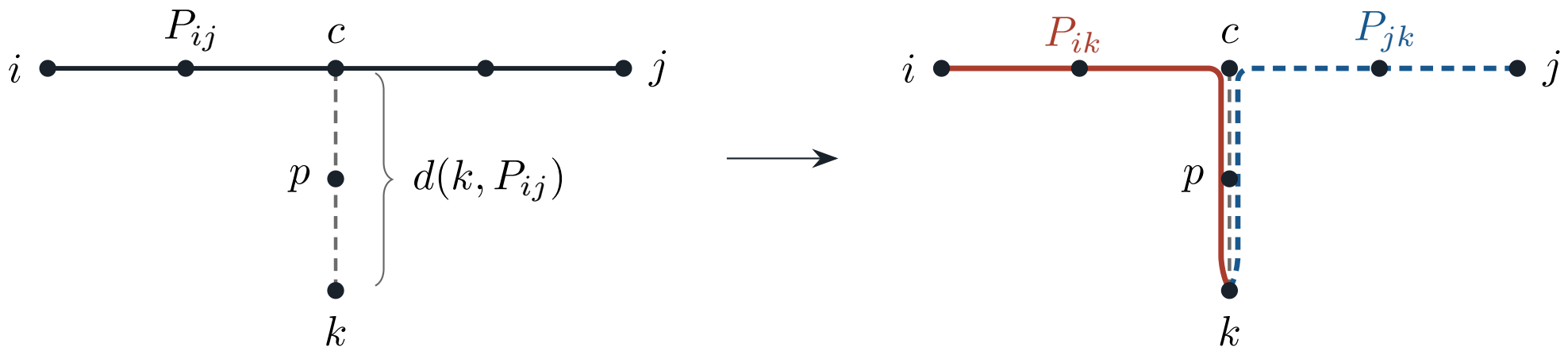

\paragraph{Bounding the excess.}
First we prove the bound for a violated page when one of the
terminals $j$ is a leaf. Suppose the bound fails. Among all such
counterexamples on $U$ choose one of maximum excess. We have
$|U|\ge3$, so the other terminal $i$, being adjacent to $j$, is
not a leaf. Use the preceding exchange with any other leaf $k$.
The case in which all slots go to the same solution has already
been settled.
The pair $j,k$ is safe since the two leaves are nonadjacent, and
has nonpositive excess by the leaf bound.
By~\eqref{eq:leafex}, $E'\ge E_U(X;i,j)+q_{kp}$. In particular
$E'>0$, so $X'$ is unsafe by the leaf bound. The triangle completed
on $kp$ has gain at most $q_{kp}<E'$. Thus $X'$ is another
counterexample with a terminal at a leaf, now with strictly larger
excess, a contradiction.

Finally, if neither terminal is a leaf, choose any leaf $k$. We can
now bound both new excesses. If both are positive, then $i=j=p$
and the two completed triangles are distinct. In fact, all incidences
at $k$ come from the second input and their combined multiplicities
are preserved. Lemma~\ref{lem:shared} gives $E'+E''\le q_{kp}$.
The same bound holds if at most one excess is positive,
since a single page has gain at most $q_{kp}$. We conclude
by~\eqref{eq:leafex}, which gives $E_U(X;i,j)\le0$ in this case
even when inserting $ij$ would complete a page.
\end{proof}

\subsection{Assigning the deletion costs to vertices}

Recall that we chose all pages containing a shared edge of $S$ and
added their other eligible edges to form $T$. Each chosen page thus
contains one or two edges of $T$.
A page with two such edges is \emph{centered}. We call its third
side the \emph{chord} and the two tree edges the \emph{partners} of
the chord. A page $K$ with just one tree edge is a \emph{leaf page}
on that edge. Its tip $x$ lies outside $T$. Indeed, otherwise the two
spokes have tree distances at least two, and one, say $ux$, has
distance at least three. Inserting $P_{ux}$ and $ux$ after deleting
the vertices of the path gives a cycle of length at least four. Its
gain is $w_{ux}-L_{ux}=w_{ux}-\rho_{ux}=D_K>0$ by
Lemma~\ref{lem:root} and~\eqref{eq:rho}, since $ux$ is private
and ineligible. This contradicts optimality.

We want to write $z(T)$ as a sum of vertex prices. Imagine charging
each vertex its individual deletion cost $z_i$. By
Lemma~\ref{lem:subtree} we have overcharged by $r_e$ for every
tree edge $e$. We must decide which endpoint receives this rebate.

Start with $t_i=z_i$.
For each private tree edge $ij$ with pendant vertex $j$, subtract
$r_{ij}$ from $t_j$. Among the shared edges at most one has a positive
rebate $r_e$. Such an edge $ab$ is necessarily the root edge, which
we call the central edge. If it exists, put $r=r_{ab}$
and subtract $r$ from $t_a$, choosing either endpoint as $a$.
If no shared edge has positive rebate, choose any shared edge
$ab$ and put $r=0$. We use brackets for indicators.
For a subtree $U$ of $T$ of order at least two, Lemma~\ref{lem:subtree} gives
\begin{equation}\label{eq:costassign}
 z(U)=\sum_{i\in U}t_i+r[a\in U,\ b\notin U].
\end{equation}
Indeed, whenever $U$ contains a private pendant vertex it also
contains the corresponding edge. Only at $a$ can the price include
a rebate for an edge missing from $U$. Thus the only paths with
distinct endpoints for which we need a stronger bound on the excess
are those containing $a$ and avoiding $b$.

We will route a pair of available slots along its path, paying half
the price of each endpoint and deducting half the length of every edge
of the path. Since we have changed the vertex prices, we have to change
the lengths as well. This also affects the gain of a prescribed triangle
with two tree edges, as the three vertices of the triangle may include
$a$ and avoid $b$.

Set
\begin{equation}\label{eq:adjust}
 Q_{uv}=2w_{uv}-t_u-t_v,\qquad D'_K=D_K+r[a\in K,\ b\notin K].
\end{equation}
We call $Q_e$ the budget of a tree edge and $D'_K$ the charge
of a page. By~\eqref{eq:costassign} applied to the two endpoints,
$Q_e=q_e+r[a\in e,\ b\notin e]$. For a centered page $K$ the three
vertices induce a subtree, so $D'_K=w(K)-\sum_{i\in K}t_i$.
Recall the two-page bound in Lemma~\ref{lem:shared}. Does it still
hold for these new prices? Two pages on $ai$ may each cost $r$
more whereas the budget of $ai$ increases by only $r$. To account
for the missing $r$ we will apply the two-page bound in the graph
with $b$ deleted.

\begin{lemma}\label{lem:adjustedpair}
For any two different pages $K,L$ on a tree edge $e$ we have
$D'_K+D'_L\le Q_e$.
\end{lemma}
\begin{proof}
For $r=0$ the assertion follows from Lemma~\ref{lem:shared}.
Suppose $r>0$. On $e=ai\ne ab$ the increase $Q_e-q_e$ equals $r$, which suffices to cover the increase of a single charge. On an
edge avoiding $a$, at most one page has gained $r$. Consequently,
by Lemma~\ref{lem:shared} we need only consider the following two
cases. Either $e=ai\ne ab$ and both pages avoid $b$, or
$e=ij$ is disjoint from $ab$ and $K=aij$ is centered, say with
$ai\in E(T)$. In the second case $L$ avoids $b$, since otherwise
its tip would be in $T$ and its second tree edge would create a cycle.

In both cases let $R$ be the path starting at $a$ and ending with $e$,
with $e=uv$ in this order. Thus $R$ is $ai$ or $aij$. These path
edges are shared, since a private side would be pendant. As
$ab$ is the root edge, all paths starting at $a$ and avoiding $b$
are directed outwards. In particular $w_{uv}=z_v$ and
$\rho_{uv}=z_u$. For any page $L=uvx$ with
$x\notin R\cup\{b\}$, let $s=z(uvx)-z(uv)$. We claim that
\begin{equation}\label{eq:pageoutside}
 z(R\cup\{b,x\})\le z(R)+z_b-r+s .
\end{equation}
If $L$ is centered, this follows with equality from
Lemma~\ref{lem:subtree}, since its second tree edge attaches $x$ to
$R$. Otherwise put $c=w_{ux}$ and $\ell=w_{vx}$. By
Section~\ref{sec:prices},
\[
 c=\rho_{ux}+D_L,\qquad \ell=\rho_{vx}+D_L,\qquad
 \ell\ge c,\qquad s=c+\ell-z_u-D_L.
\]
Indeed, both spokes are private and ineligible, so the first two
equalities follow from~\eqref{eq:rho}. The same formula gives
$\rho_{vx}\ge\min\{\rho_{uv},\rho_{ux}\}=\rho_{ux}$ since
$\rho_{ux}\le z_u=\rho_{uv}$. For the last equality use
$z(uvx)=w(L)-D_L$ and $z(uv)=z_u+z_v$.

First, $z(R\cup\{x\})\le z(R)+s$. For $R=ai$ this is the definition
of $s$. For $R=aij$ compare deleting $a$ and deleting $x$ in $G-\{i,j\}$.
If both solutions after exchange have a free slot at each of $a,x$,
we can insert the path $a,i,j,x$ in one and $a,j,i,x$ in the other. The sum
of the weights is then at least $2W+D_K+D_L$, which is impossible.
Consequently the exchange deletes both tips in one solution and
neither in the other, proving the inequality.

Next compare deleting $b$ and deleting $x$ in $G-R$. If the exchange
leaves one slot at each of $b,x$ in both solutions, we can insert the
path from $b$ through $R$ to $x$ in each. The path has at least three
edges and its internal vertices were deleted. It follows that
\[
 2\biggl(w_{ab}+\sum_{y\in R-\{a\}}z_y+\ell\biggr)
 \le z(R\cup\{b\})+z(R\cup\{x\})\le 2z(R)+z_b-r+s .
\]
Since $w_{ab}=z_a+z_b-r-\rho_{ab}$, this gives
$z_b-r+2\ell-s\le 2\rho_{ab}$. But
$2\ell-s=z_u+D_L+\ell-c>z_a$ and $z_b-r+z_a=2\rho_{ab}+q_{ab}$.
Thus the exchange deletes both $b,x$ in one solution and neither
in the other, proving~\eqref{eq:pageoutside}.

In $G-b$ we fix all occupancy variables at $b$ to zero.
This restriction is still a valuation, since the all-zero word remains
available. For $R=ai$, inequality~\eqref{eq:pageoutside} shows that in $G-b$
the gain from allowing $L$ is at least
\[
 w(L)-z(R\cup\{b,x\})+z_b
 \ge w(L)-z(R)-s+r=D_L+r .
\]
Here we insert $L$ after deleting its vertices. The same holds for $K$. Applying
Lemma~\ref{lem:shared} in $G-b$ gives the bound since the doubled
gain there is $2w_{ai}-z(aib)+z_b=q_{ai}+r$. Here we use that
the proof of Lemma~\ref{lem:shared} requires a positive gain only for
the two pages under consideration.
For $R=aij$, insert the four-cycle $a,i,x,j,a$ after deleting
$R\cup\{b,x\}$ and compare to the optimum in $G-b$. We obtain
\[
 0\ge w(K)+w(L)-2w_{ij}-z(R\cup\{b,x\})+z_b
   \ge D_K+r+D_L-q_{ij}.\qedhere
\]
\end{proof}

We next account for the rebate in the path bound. When the path
contains $a$ and avoids $b$, inserting it leaves $b$ deleted.
We exploit the resulting loss even if the subtree branches.

\begin{lemma}\label{lem:rebate}
Suppose $r>0$. Let $U$ be any subtree of $T$ containing $ab$. If $P_{ij}$
contains $a$ but avoids $b$, then every safe solution for $i,j$ in
$U$ satisfies $E_U(X;i,j)\le-r$.
\end{lemma}
\begin{proof}
We first prove the statement for distinct terminals by induction on
$|U|$. If $U$ consists of $P_{ij}$ and $ab$, add the path and compare
to the optimum in $G-b$. We get
\[
 w(X)\le W-z_b-w(P_{ij})=B_U+L_{ij}-r
\]
since $Z(U)=Z(P_{ij})+z_b-r$. Otherwise choose a leaf $k$ outside the path,
different from $b$, and use the exchange of Lemma~\ref{lem:subtree}.
If all slots go to one solution, induction applies on $U-k$.
In the other case, if $k$ is on the $b$-side of $ab$, the distance in~\eqref{eq:leafex}
includes $ab$ in addition to $kp$. Since $E'+E''\le q_{kp}$, we
obtain the desired bound.

Suppose $k$ is on the $a$-side. At least one of $P_{ki},P_{kj}$
contains $a$ and has at least two edges. If $a$ is an internal vertex
of $P_{ij}$, choose a terminal in a different branch at $a$ from $k$.
If $a=i$, choose $i$ when $k$ is in the branch towards $j$, and $j$
otherwise. The chosen path is safe since its endpoints are not joined
in the solution. Add $kp$ and apply induction on $U-k$ to the
remaining path, which still contains $a$ and has distinct endpoints.
By~\eqref{eq:leafshift} the corresponding excess is at most $-r$.
The other is at most $q_{kp}$, so~\eqref{eq:leafex} suffices.

For $i=j=a$ use the same induction, starting with $U=ab$, where
$W-z_b=B_U+z_a-r$. The only new
case is a leaf $k$ on the $a$-side and two solutions for $a,k$.
If either is safe, the distinct-terminal bound suffices. Otherwise
$p=a$ and two distinct pages $K,L$ on $ak$ are completed by adding
$ak$. Neither tip can be $b$, which is deleted in both solutions.
Lemma~\ref{lem:adjustedpair} now gives
\[
 E'+E''\le D_K+D_L\le Q_{ak}-2r=q_{ak}-r,
\]
as required by~\eqref{eq:leafex}.
\end{proof}

\subsection{Choosing the tree edges}

Two pages on the same edge have combined charge at most its
budget. On a private edge, however, even the single charge $D'_K$
can exceed $Q_e$. This requires $r>0$, $K=aij$, $e=ij$ and
$ai\in E(T)$. Indeed, an increase of the charge requires $a\in K$
and $b\notin K$, and on an edge incident with $a$ the budget
increases by the same amount. In this case
$ij$ is pendant at $j$. Delete $j$ from the tree and treat $K$ as
a leaf page on $ai$. We call this operation \emph{trimming}. We trim
precisely when $q_{ij}<D_K+r$, keeping equality. All these operations
are independent, since each removed edge occurs in only one page.
In particular, every shared edge of $S$ remains in the tree.
Each trimmed page keeps both its charge and its shared edge.
We continue to denote the remaining tree by $T$. Equivalently, we
could have attached just those private eligible sides on which the
adjusted charge fits the budget.

We summarize the properties needed in the next section. The numbers
$A_x,B_x$ in the statement measure how much the spokes at $x$ are
worth after deducting half the price of their respective endpoints
in $T$. Their difference is the cost of moving one spoke to the
other endpoint.

\begin{lemma}\label{lem:prices}
We have $B_T=W-\sum_{i\in T}t_i$. For every tree edge $e$ and page
$K$ on $e$, $0<D'_K\le Q_e$, with strict inequality on shared edges,
and $D'_K+D'_L\le Q_e$ for any two distinct pages on $e$.
If $X$ is a solution for $i,j$ in $T$ using neither a tree edge
nor a chord of a centered page, then
\begin{equation}\label{eq:treeprice}
 w(X)\le B_T+\frac{1}{2}\biggl(t_i+t_j-\sum_{e\in E(P_{ij})}Q_e\biggr)
                    +\Delta ,
\end{equation}
where $\Delta=D'_K$ if $ij$ is a tree edge and both spokes of a leaf
page $K$ on $ij$ are present, and $\Delta=0$ otherwise.
For a leaf page $uvx$, set $A_x=w_{ux}-t_u/2$ and $B_x=w_{vx}-t_v/2$.
Then $|A_x-B_x|\le Q_{uv}/2$ unless $r>0$ and $uv=ab$.
In this case take $u=a$ and $v=b$. We have
$B_x-A_x\le Q_{ab}/2$ and $A_x-B_x\le Q_{ab}/2+r$.
\end{lemma}
\begin{proof}
The first assertions follow from~\eqref{eq:costassign},
Lemma~\ref{lem:adjustedpair} and trimming.
For $i\ne j$ substitute $Q_{uv}=2w_{uv}-t_u-t_v$. The edge sum
counts the price of each internal vertex twice and that of each
endpoint once. Including $t_i+t_j$, the path term
in~\eqref{eq:treeprice} is
\[
 \sum_{v\in P_{ij}} t_v-w(P_{ij})
 =L_{ij}-r[a\in P_{ij},\ b\notin P_{ij}].
\]
If $P_{ij}$ has at least two edges, inserting it is safe. Indeed,
its edges are absent and its internal vertices are deleted. The
only possible obstruction would be an edge joining the ends of a
two-edge path to form a prescribed triangle. Such an edge would be
the chord of a centered page, which $X$ does not use. On a path of
one edge we may complete a leaf page, since the two spokes of a
centered page cannot both be present.

For a safe solution use Lemmas~\ref{lem:subtree} and~\ref{lem:rebate}.
If adding $ij$ completes a leaf page $K$, the increase from $D_K$
to $D'_K$ exactly offsets the subtraction from $L_{ij}$.
For a repeated terminal we use Lemma~\ref{lem:rebate} at $a$ when
$r>0$ and Lemma~\ref{lem:subtree} at each other vertex, except at a
private pendant vertex $j$ with neighbor $i$. There the optimum
after deleting $T-j$ is
$B_T+z_j-r_{ij}=B_T+t_j$, as required.

It remains to compare the spokes. For any untrimmed leaf page
on $uv$, both spokes are private and ineligible. Hence
$w_{ux}-w_{vx}=\rho_{ux}-\rho_{vx}$. By~\eqref{eq:rho},
\[
  \rho_{ux}-\rho_{vx}\le z_u-\rho_{uv}.
\]
Indeed, if the left hand side is positive, $\rho_{vx}=\rho_{uv}$.
Since $uv$ is shared, $w_{uv}=z_u+z_v-r_{uv}-\rho_{uv}$.
Subtracting half prices gives
\[
 A_x-B_x-Q_{uv}/2
 = w_{ux}-w_{vx}+t_v-w_{uv}\le t_v-z_v+r_{uv}.
\]
If $uv$ has zero rebate this is nonpositive. Otherwise
$u=a,v=b$ and the right hand side is $r$, while the reverse bound
is $t_a-z_a+r=0$.

Finally, on a trimmed page $aij$ the path and price formulas give
$w_{aj}=z_a+D_K$, $w_{ai}=z_i$ and $w_{ij}=z_i+q_{ij}$.
With $u=a,v=i,x=j$ this yields
\[
 B_j-A_j=Q_{ai}/2+q_{ij}-D_K-r.
\]
Since $0\le q_{ij}-D_K<r<Q_{ai}$, the assertion follows.
\end{proof}
\section{Replacing a tree}\label{sec:book}

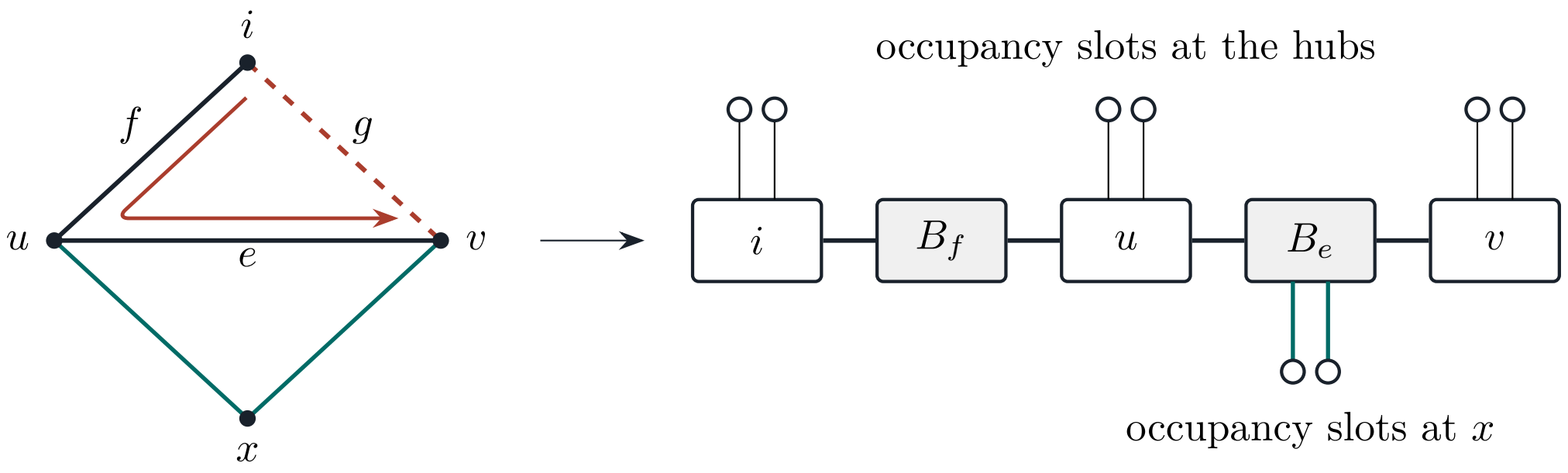
\begin{figure}[htbp]
\centering
\begin{tikzpicture}[font=\small]
\begin{scope}[xshift=0cm]
 \coordinate (u) at (0,0); \coordinate (v) at (3.3,0);
 \coordinate (i) at (1.65,1.52); \coordinate (x) at (1.65,-1.52);
 \draw[treeedge] (i)--node[lab,above left] {$f$}(u)--node[lab,below]{$e$}(v);
 \draw[chord] (i)--node[lab,above right]{$g$}(v);
 \draw[spoke] (u)--(x)--(v);
 \foreach \p/\pos in {u/left,v/right,i/above,x/below}
   \node[pt,label=\pos:{$\p$}] at (\p) {};
 \draw[wine,arr,line width=.9pt,rounded corners=3pt]
   (1.64,1.22)--(.53,.19)--(2.94,.19);
\end{scope}
\draw[ink,arr] (4.15,0)--(5.04,0);
\begin{scope}[xshift=6cm]
 \foreach \p/\x in {i/0,u/3.15,v/6.3}{
   \node[boxgate] (\p) at (\x,0) {$\p$};
   \foreach \dx in {-.15,.15}{
      \draw[thin] (\x+\dx,.35)--(\x+\dx,1.12);
      \node[op] at (\x+\dx,1.12) {};}}
 \node at (3.15,1.64) {occupancy slots at the hubs};
 \node[boxgate,fill=black!6] (f) at (1.575,0) {$B_f$};
 \node[boxgate,fill=black!6] (e) at (4.725,0) {$B_e$};
 \foreach \a/\b in {i/f,f/u,u/e,e/v} \draw[treeedge] (\a)--(\b);
 \draw[spoke] (4.575,-.35)--(4.575,-1.12)
                   (4.875,-.35)--(4.875,-1.12);
 \foreach \x in {4.575,4.875} \node[op] at (\x,-1.12) {};
 \node at (4.725,-1.62) {occupancy slots at $x$};
\end{scope}
\end{tikzpicture}
\caption{A centered page $uiv$ and a leaf page $uvx$. The tree
edges are $e$ and $f$. We route the chord $g$ along $i,u,v$.
In the edge system on the right, $B_e$ and $B_f$ are the two books.
Only the leaf page contributes occupancy slots to a book.}
\label{fig:book}
\end{figure}

Consider a chord $iv$ with partners $iu$ and $uv$, as in
Figure~\ref{fig:book}. If we replace $iv$ by the path $i,u,v$,
then the degrees at $i$ and $v$ do not change. At $u$ the degree
increases by two. Thus, if we keep track of the parities alone, we
can account for $iv$ using only its two partners. But what happens
to the degree bound at $u$? We will allow different edges of the tree
to use more than two units in total at $u$. The main point of this
section is to show that this does not increase the optimum.
We first bound the value of every assignment after the replacement
by $W$. We then show how to represent each original solution without
losing weight. For an optimum both bounds must be tight, a fact we
will use in Section~\ref{sec:compare}.

\subsection{The construction}

Recall the tree $T$ obtained after trimming. Remove all edges of the
chosen pages. These are precisely the tree edges, the chords and
the spokes of the leaf pages. Each chord occurs in just one centered
page, and each leaf spoke occurs in just one leaf page. No remaining
prescribed triangle loses an edge.

For each $i\in V(T)$ introduce a gate, called the \emph{hub} at $i$,
with two occupancy slots and one terminal for every incident tree
edge. Allow every even subset of these bits. If $m_i$ slots are
occupied, the gate contributes $m_i$ to the degree at $i$ and has
value $t_i m_i/2$. We write $s_i=2-m_i$ for the number of free slots.

For each tree edge $e=uv$ introduce a gate, called the \emph{book}
of $e$, and join it to the corresponding terminal of each of its two
hubs. In addition it has two occupancy slots at the tip $x$ of each
leaf page $uvx$. Write $m_x$ for the number of these slots occupied.
Different occurrences of a vertex have separate slots. They all
count towards the same degree bound in the graph.
Only the occupancy slots use capacity. The bit on the wire between
a book and a hub records the parity of the load at that end of
the book. The evenness condition at the hub thus equates the parity
of the sum of these loads with that of $m_i$.

For a fixed word at the terminals of the book, maximize over a bit
$p_e$ for $e$ and two bits $x_u,x_v$ for the spokes $ux,vx$ of each
leaf page. These are internal choices. In particular, $p_e$ may
differ from the indicator of the original edge $e$, since we route
chords through the book. We require
\begin{align*}
 x_u+x_v&=m_x &&\text{for each leaf tip }x,\\
 p_e+\sum_x x_u&\leq 2,\qquad
 p_e+\sum_x x_v\leq 2 .
\end{align*}
The parities of the two expressions on the left of the degree bounds
have to equal the two hub bits. With the notation of
Lemma~\ref{lem:prices}, we have $A_x=w_{ux}-t_u/2$ and
$B_x=w_{vx}-t_v/2$. Set $\eta_x=0$ except on the central edge
$uv=ab$, where we take
\[
           \eta_x=\max\{0,A_x-B_x-Q_e/2\}.
\]
Thus $|A_x-(B_x+\eta_x)|\leq Q_e/2$ in all cases. The expression to
maximize is
\begin{equation}\label{eq:book}
  \frac{Q_e}{2}p_e
  +\sum_x\bigl(A_x x_u+(B_x+\eta_x)x_v\bigr)
  -\sum_{x:\,m_x=2}\bigl(\eta_x+p_eD'_{uvx}\bigr).
\end{equation}
If there is no feasible choice, the terminal word is forbidden.
Note that $\eta_x$ gives a bonus only if $bx$ is selected and $ax$ is
not. Its purpose is to allow us to move a single spoke from one hub
to the other at a loss of at most $Q_e/2$.

\begin{lemma}
The value of a book as a function of its terminals is a valuation.
The system of books and hubs induces a valuation on the occupancy
slots and gives value zero to the all-zero word.
\end{lemma}
\begin{proof}
First record the actual degrees at $u$ and $v$, using two slots
each, just as at a leaf tip. This gives us an ordinary graph with
edge weights $Q_e/2,A_x,B_x+\eta_x$, a penalty $D'_{uvx}$ for
selecting all of $uvx$, and a penalty $\eta_x$ for saturating $x$.

Take maximizing edge sets for two slot words and specify a differing
bit. If the other slot at the same vertex differs in the opposite
direction, exchange these two bits without changing any edges.
Otherwise the specified difference agrees with the difference of the
degrees. Apply Lemma~\ref{lem:switch} to the two edge sets,
prescribing the triangles that are full in neither. Choose a part
whose degree difference at the specified vertex is nonzero.
The sum of the absolute degree differences of this part is positive
and even, hence exactly two. At each vertex the change is towards
the other degree, by Lemma~\ref{lem:switch}. Thus we can realize the
switch by exchanging the specified bit and one other differing bit.
Indeed, in the required direction there are at least as many differing
bits as the absolute difference of the degrees.

The combined edge weight stays the same. A triangle full in just one
input cannot be full in both outputs, since the total multiplicity of
each edge is preserved. The combined saturation penalty at a tip
cannot increase either, since the new degrees lie between the old
ones and have the same sum. This proves~\eqref{eq:exchange} before
projection. Replace the two slots at each of $u,v$ by their parity,
using Lemma~\ref{lem:parity}.

The hubs admit all even words with additive weights. Take the product
of the valuations and identify each pair of bits joined by a wire,
by projecting to their parity and fixing that parity to zero.
Finally, with all occupancy slots empty no spoke is selected.
The edges with $p_e=1$ have even degree at every hub, so they form
the empty subgraph of $T$. This gives value zero.
\end{proof}

\subsection{Bounding the value after the replacement}

Fix any assignment after the replacement and maximizing choices
in its books. At each hub $i$ count one argument per free slot
and one per selected leaf spoke there. Let $n_i$ be this count.
For instance, two books can each use two spokes at $i$ even if
the hub has both slots free. We may then have $n_i=6$. What we
know about $n_i$ is its parity. Since $m_i\equiv s_i\pmod 2$,
the parity conditions at the hub and its books give
\begin{equation}\label{eq:congruence}
                 n_i\equiv\sum_{e\ni i} p_e\pmod 2 .
\end{equation}
Let $C$ be the weight of the exterior, including previously constructed
systems, plus the original weights of the selected leaf spokes and
their lone-spoke bonuses. A leaf page is \emph{complete} if both
spokes are chosen. The total value is
\begin{equation}\label{eq:upper}
 C+\sum_{i\in T}t_i-\frac12\sum_{i\in T} t_i n_i
     +\sum_{e\in E(T)} p_e\left(\frac{Q_e}{2}
                         -\sum_{K\text{ complete on }e}D'_K\right).
\end{equation}
Indeed, the hub contributes $t_i-t_i s_i/2$. After the bonuses
and the deductions of $\eta_x$ for complete pages, the spoke terms
at $i$ contribute $t_i/2$ less per spoke than in $C$. Together
these deductions account for all $n_i$ arguments.

We would like to apply the two-slot inequality~\eqref{eq:treeprice}.
To this end, for every spoke introduce an argument edge at its tip,
of the original weight, without using any capacity at its hub. Include
the bonus on $bx$ as a fixed additional weight precisely when this
bonus occurs in the given assignment. At each hub use the two
\emph{free} slot indicators as arguments, i.e., complement its two
reservation bits. Thus a selected argument at a hub makes one unit
of capacity available, whereas a selected spoke argument uses one
unit at its tip. Keep the exterior, including previously constructed
systems, and omit all edges of the chosen pages.

The selected arguments form a set $A$ of even cardinality by
\eqref{eq:congruence}, since summing over the hubs counts each
$p_e$ twice. We have a solution of value $C$ for $A$.
The empty set has optimum $B_T$, since it deletes all hubs and
every omitted edge meets $T$. Complementing two reservation bits
per hub preserves parity. Hence the label $d$ is absent for both
$A$ and the empty set.

If $A$ is nonempty, apply Lemma~\ref{lem:exchange} to its solution
and an optimum for the empty set. This gives a solution for a pair
of arguments and another for the remaining arguments, with total
value at least $C+B_T$. Indeed, both labels exchanged must belong
to $A$, and they move together to the empty set. Repeating with a
fresh optimum for the empty set gives a pairing $\mathcal P$ of $A$
and values $C_{xy}$
of solutions for the individual pairs such that
\begin{equation}\label{eq:pairs}
          C-B_T\leq\sum_{xy\in\mathcal P}(C_{xy}-B_T).
\end{equation}
In particular, each selected spoke occurs in exactly one pair.

Assign each free slot to its hub and each spoke to the hub it meets.
Consider one pair assigned to $i,j$. A free slot already makes one
unit available to the exterior. For a spoke, release one reservation
at its hub and use that unit to restore the spoke as an actual edge.
There are only two arguments, so this is feasible even if $i=j$.
The degree at each tip stays
unchanged. A restored spoke is private to its leaf page and its tree
edge is absent. Thus we can apply~\eqref{eq:treeprice}. A correction
$D'_K$ can occur only if the two arguments are exactly the two spokes
of $K$.

We still have to justify including the bonus. If $\eta_x>0$ and the
argument $bx$ earns the bonus, restore $ax$ instead and move the
corresponding unit from $b$ to $a$. The edge $ax$ is absent in every
pair since it was absent in the assignment. The new spoke cannot cause a correction, since the other spoke
of this page is absent. Its original weight increases by
\[
             w_{ax}-w_{bx}=\eta_x+t_a-\rho_{ab}.
\]
For a fixed other terminal, moving the endpoint from $b$ to $a$
changes the right hand side of~\eqref{eq:treeprice} without the
correction by either $t_a-\rho_{ab}$ or $\rho_{ab}-t_b$, depending on
the side of $ab$ containing that terminal. Both are at most
$t_a-\rho_{ab}$ since $Q_{ab}=t_a+t_b-2\rho_{ab}>0$. If both arguments
earn bonuses, apply the calculation twice. Hence the bound for the
original endpoints includes the bonuses.

Let $\ell_e$ count the paths $P_{ij}$ of the original pairs using
$e$, before the temporary moves for the bonuses. On either side of
$T-e$, a pair contributes one argument if its path uses $e$ and
zero or two otherwise. Summing~\eqref{eq:congruence} on that side
therefore gives $\ell_e\equiv p_e\pmod 2$. Denote by $\mathcal U_e$
the set of leaf pages incurring corrections on $e$. Applying the
two-slot bound to each pair in~\eqref{eq:pairs} gives
\[
 C-B_T\le \frac12\sum_{i\in T}t_i n_i
       -\frac12\sum_{e\in E(T)}Q_e\ell_e
       +\sum_{e\in E(T)}\sum_{K\in\mathcal U_e}D'_K.
\]
The first sum cancels the entire term involving $n_i$
in~\eqref{eq:upper}. Since $W=B_T+\sum_{i\in T}t_i$, the excess
over $W$ is at most
\begin{equation}\label{eq:brackets}
  \sum_e\left(\frac{Q_e}{2}(p_e-\ell_e)+
    \sum_{K\in\mathcal U_e}D'_K-
    p_e\sum_{K\text{ complete on }e} D'_K\right).
\end{equation}
Each summand is nonpositive. If $p_e=1$, then $\ell_e\geq 1$ and
each correction occurs among the deductions. If $p_e=0$, then
$\ell_e$ is even and at least $|\mathcal U_e|$, since each correction
comes from a pair whose path consists of $e$ alone. Group the
distinct pages of $\mathcal U_e$ into pairs and at most one singleton.
By Lemma~\ref{lem:prices} their charges sum to at most
$Q_e\lceil |\mathcal U_e|/2\rceil\leq Q_e\ell_e/2$.

\subsection{Representing the original solutions}

We next show that every solution before the replacement can be
represented with the same loads at all vertices and without losing
weight. In fact, this will work whenever the solution avoids the
chosen pages, irrespective of the other prohibitions.

At hub $i$ let $m_i$ count the removed edges selected at $i$.
At the leaf tips keep the original spoke counts. Let $h_e$ indicate
whether $e$ is selected, and let $C_e$ count the selected chords
having $e$ as a partner. Route these chords along their partners.
In each book start with the original spokes and put
$p_e=(h_e+C_e)\bmod 2$. The hub parities agree since routing each
chord adds two to the degree at its center.

Each selected chord $g$ has a missing partner, since its page is
forbidden. Write $D'_g$ for the charge of its page.
We will assign this charge to one missing partner
with at most one selected leaf spoke on each side. Why can we do
this? Suppose that a missing partner $e=uv$ has two selected leaf
spokes at $u$. Then $g=vi$ for some $i$, and the other partner
$f=ui$ is also absent. On $f$ there is no selected leaf spoke at
$u$, since both spokes on $e$ are private, and at most one at $i$,
since $g$ is selected. We can therefore make all assignments
independently.

The only way to violate a book capacity is to have $h_e=0$, $C_e$
odd and two selected leaf spokes on one side, say at $u$. In this
case all chords counted by $C_e$ meet $v$. Thus $C_e=1$ and there
is at most one leaf spoke at $v$. Of the two spokes at $u$ at least
one therefore has its mate absent. Move this spoke to its mate at
$v$ and set $p_e=0$. The load at $u$ drops from three to one and
the load at $v$ stays unchanged. This preserves both hub parities
and all tip counts. No charge was
assigned to this book.

It remains to check the weight. From each selected tree edge and
chord deduct half the price of each endpoint, since these amounts
are already paid at the hubs. By~\eqref{eq:adjust} the remaining
weight of $e$ is $Q_e/2$. For a chord $g$ with partners $e,f$ it is
$D'_g-(Q_e+Q_f)/2$, since $D'_g$ is the weight of the centered page
less the sum of its three vertex prices.

Let $F_e^0$ be the sum of the original selected leaf spoke weights
less the half prices of their respective hubs, without bonuses.
Write $V_e$ for the value of the book at the specified terminals.
We claim that
\begin{equation}\label{eq:forward}
        \frac{Q_e}{2}(C_e-h_e)+V_e-F_e^0
                 \ \geq\ \sum_{g\text{ assigned to }e}D'_g .
\end{equation}
If we moved a spoke, the loss from the move is at most $Q_e/2$
by the choice of $\eta$, and $C_e=1$ pays for it. Otherwise,
substituting the original spokes into~\eqref{eq:book} and dropping
the nonnegative bonuses shows that the left hand side is at least
\[
 \frac{Q_e}{2}(C_e-h_e+p_e)
           -p_e\sum_{K\text{ complete on }e} D'_K .
\]
If $h_e=1$, no leaf is complete and no chord is assigned to $e$.
Thus $C_e-1+p_e\ge0$ suffices. If $h_e=0$, the first term is
$Q_e\lceil C_e/2\rceil$. Pair up the chords, leaving
one unpaired if $C_e$ is odd. In that case at most one leaf is
complete, since a selected chord uses one of the hubs. Pair this
leaf, if any, with the remaining chord. By Lemma~\ref{lem:prices} each pair or
singleton costs at most $Q_e$, proving~\eqref{eq:forward}.

In terms of the original edge weights our calculation reads
\begin{equation}\label{eq:edgeweights}
 w_{uv}=\frac{t_u+t_v+Q_{uv}}{2},\qquad
 w_{ij}=\frac{t_i+t_j-Q_e-Q_f}{2}+D'_g
\end{equation}
for a tree edge $uv$ and a chord $g=ij$ with partners $e,f$,
respectively. Thus summing the left hand sides of~\eqref{eq:forward}
and subtracting one charge per selected chord gives precisely
the change in value. All loads are preserved and this change is
nonnegative, as required. Together with~\eqref{eq:brackets} this
proves both induction properties of Section~\ref{sec:facet}.

\subsection{The case of equality}

We will compare the representation of $M$ with other choices in
each book separately. For this we need to know which configurations
can occur when the total weight is $W$.
For a missing tree edge $e=uv$, call a tip $x$ of a page $uvx$
\emph{complete} if both $ux$ and $vx$ are selected. This includes
centered pages, in which case one of the two edges is the chord
and the other its second partner.

\begin{lemma}\label{lem:reference}
For an optimum before the replacement, all inequalities
\eqref{eq:forward} are tight. Each selected chord has exactly one
selected partner. At a present tree edge at most one chord is
selected. At an absent shared edge either no chord and no leaf
spoke is selected, or there are two complete tips forming a
four-cycle. At any absent tree edge $e$ with a selected chord the
charges of the complete tips sum to $Q_e$. In particular, at an
absent private edge a selected chord has charge $Q_e$.
\end{lemma}
\begin{proof}
The change in value is zero, so~\eqref{eq:forward} is tight at every
book. Moreover any improvement on the choices used to prove the
bound would contradict optimality.

Every centered page has one strong partner and another eligible
partner. Hence the chord has negative $q$-value by
Lemma~\ref{lem:page}(ii), and by part~(i) it cannot be selected
alone. Both partners cannot be present with the chord. Thus a
selected chord has exactly one missing partner and gives a complete
tip there. If $h_e=1$ and $C_e\ge2$, the contribution
$Q_e(C_e-1+p_e)/2$ is strictly positive although no chord is
assigned to $e$, a contradiction.

At an absent shared edge a complete tip forces a second complete
tip by Lemma~\ref{lem:page}(iii). The resulting four-cycle uses all
the capacity of the two hubs. Suppose there is no complete tip.
Then $C_e=0$. On an untrimmed leaf page neither spoke is eligible,
so a single spoke is impossible by Lemma~\ref{lem:page}(i).
On a trimmed page $aij$ on $e=ai$ the only possible singleton
is $ij$, since $aj$ was the chord before trimming. Thus all selected
leaf spokes, if any, are at $i$. Move one such $ij$ to $aj$ and use
$p_e=1$ in the book. Before adding the bit, the new loads are one
at $a$ and at most one at $i$. The parities are preserved and the
value increases by
\[
       Q_e/2+A_j-B_j=D_{aij}+r-q_{ij}>0
\]
by the trimming criterion. This contradicts equality.

Finally consider a missing partner $e$ of a selected chord. If $e$
is private, then $C_e=p_e=1$ and there are no leaves. Equality
in~\eqref{eq:forward} gives $D'_g=Q_e$. If $e$ is shared, its two
complete tips consist of either two centered pages or a centered
page and a leaf. In the first case $C_e=2$ and $p_e=0$. In the
second case $C_e=p_e=1$ and the charge of the complete leaf is
deducted in~\eqref{eq:book}. In both cases equality
in~\eqref{eq:forward} gives the claimed sum.
\end{proof}

\paragraph{The resulting edge system.}
Each replacement removes at least one prescribed triangle and
leaves the others intact. Repeat until the remaining prescribed
triangles are edge-disjoint. For each of them use the six occupancy
slots of Lemma~\ref{lem:triangle-gate}. Give each original vertex
a gate imposing total degree two on its remaining ordinary edges,
occupancy slots and slack edges. Include the second copy with all
its ordinary edges, without any triangle tests. Assign weight zero
to that copy and to the slack edges, and assign each remaining
first-copy edge its weight at one end only. Every assignment now
projects to a feasible solution of the last residual problem. The
original $M$ has a representation at every step with its degrees
unchanged. Hence it extends using its original mirror and slack
edges to an optimal assignment $R$ of value $W$.
\section{Comparing two matchings}\label{sec:compare}

Recall why we replaced a chord by a path of length two. This allowed
us to account for the chord at its two partners, paying its charge
at just one of them. Now suppose that we change the matching. At
one partner we may change the chord together with the first edge
of the path, and at the other partner we may change it by itself.
How can we decide in advance which book should pay for the chord?

We need a bound that works for every grouping in
Lemma~\ref{lem:cycles}. In a given book each group changes the
\emph{same} reference word, and we add the resulting gains.
Changing all groups in succession could give a different sum,
since the value of the book need not be affine. We will give a lower
bound on the change in value that is \emph{additive in the individual
edge changes}. Thus, we can group the changes differently
at the two books. For instance, if a change can cost us the charge of
a leaf, we will deduct that charge on one particular spoke of the
leaf. We will choose this spoke before we know the groups.

Fix the entire sequence of tree replacements and the optimal
assignment $R$ obtained from $M$ in Section~\ref{sec:book}. For ease
of notation we write $N$ for the reported matching $N_S$ on the stars
we have read. We consider records of positive mass with $|S|<k$.
By Lemma~\ref{lem:explore}, $N_S$ itself belongs to $\mathcal M$.
Whenever we use the presence or absence of an edge in
$N$, we have read at least one of its endpoints. No extension of these
answers to the whole graph is needed.

In this section \emph{red} and \emph{blue} refer to the exclusive
edges $M\setminus N$ and $N\setminus M$, respectively. We call the
edges in $M\cap N$ \emph{common}. An old edge is any edge of $M$.
Recall that a triangle is \emph{visible} if all three edges belong
to $M\cup N$. By test~\textup{(iii)} of Section~\ref{sec:tests},
an edge belongs to at most two visible triangles. We call the
prescribed triangles left after all tree replacements \emph{retained}.
All the books, pages and charges refer to the fixed replacements,
irrespective of visibility.

\subsection{How much do we have to pay at a book?}

Consider the book on a tree edge $e=uv$. Draw $e$ and all the pages
on $e$, as on the left in Figure~\ref{fig:book}. This auxiliary graph
records the original edges that determine the terminal word. Thus,
for a centered page with chord $g=vi$ and
other partner $f=ui$, we draw both $g$ and $f$. In the book on $e$,
the edge $f$ has weight zero. One reason for including it is that,
whenever we keep $f$, we have room at $u$ for at most one leaf spoke.

Consider any edge set $X$ in this graph of degree at most two at
$u$ and $v$. Typically $X$ results from making just some of the
changes from $M$ to $N$. It can therefore contain a triangle even
though neither matching does. As before, let
$h_e=[e\in X]$, let $C_e$ count the chords of the book in $X$,
and let $p_e=(h_e+C_e)\bmod 2$. Here and below a \emph{leaf} of a
book means a leaf page. Write $d_e(X)$ for the sum of the adjusted
charges $D'_L$ over leaves $L$ with both spokes in $X$.
Define
\begin{equation}\label{eq:book-credit}
 G_e(X)=\frac{Q_e}{2}(C_e-h_e+p_e)-p_e d_e(X)
\end{equation}
with one exception. If $p_e=1$ and two leaf spokes are selected at
the same hub, we put $G_e(X)=0$. We call this an \emph{overload}.
Then $h_e=0$ and $C_e=1$. Indeed, all selected chords use the other
hub and their number is odd.

Let $F_e^0(X)$ be the sum of the selected leaf spoke weights after
deducting half the price of their respective hubs, without bonuses.
Let $V_e(X)$ denote the value of the book at the following terminal
word. At a leaf tip use its two spoke bits, up to either permutation.
At each hub use the parity of the number of its selected leaf spokes
plus $h_e+C_e$. We have
\begin{equation}\label{eq:compare-book}
 V_e(X)\ \ge\ F_e^0(X)-\frac{Q_e}{2}(C_e-h_e)+G_e(X).
\end{equation}
To see the choice of $G_e$, first suppose there is no overload.
Use the spokes of $X$ and the bit $p_e$ in~\eqref{eq:book}.
The bonus on a lone spoke is nonnegative, and the deduction is
precisely $p_e d_e(X)$. Thus the value is at least
$F_e^0(X)+p_e(Q_e/2-d_e(X))$. We have separated off the affine
term $-Q_e(C_e-h_e)/2$ in~\eqref{eq:compare-book} to account for
the tree edge and the chords as in~\eqref{eq:edgeweights}.
Only $G_e$ remains to pay for the charges of the chords.

In an overload the hub carrying the chord
has at most one leaf spoke. Hence one of the two spokes at the
other hub has no mate in $X$. Move it to the hub carrying the chord
and use bit zero. This preserves the tip loads and the hub parities.
The loss in spoke value is at most $Q_e/2$ by the choice of the
bonus. Since $C_e-h_e=1$, this gives~\eqref{eq:compare-book}
with $G_e(X)=0$.

Write $D'_g$ for the adjusted charge of the centered page with
chord $g$. Assign each old chord to its unique partner outside $M$.
By Lemma~\ref{lem:reference} we have equality in~\eqref{eq:compare-book}
at $M$ and
\begin{equation}\label{eq:old-credit}
 R_e:=\sum_{g\text{ assigned to }e\text{ in }M}D'_g=G_e(M).
\end{equation}
The construction of $R$ in Section~\ref{sec:book} gives precisely
these hub parities and leaf counts at $M$. A better choice within
one book at the same terminal word would increase the value of $R$
above $W$. To check~\eqref{eq:old-credit}, suppose first that
$e\in M$. Then there is at most one old chord and no complete
leaf. If $e\notin M$ and there is no old chord, both sides again
vanish. Otherwise the book has either just one page of charge $Q_e$
or two complete tips forming a four-cycle in $M$. In the latter
case the two charges sum to $Q_e$ and we deduct the charge of the
complete leaf, if any. In particular, when $e\notin M$ and there is
an old chord, $R_e=Q_e-d_e(M)$.

We will assign each chord of $N$ to one partner outside $N$.
Write $I_e$ for the sum of the charges so assigned to $e$. We will
also allow a book to transfer a charge to another book. Let $H_e$
be the sum received minus the sum sent. Thus receiving a charge
means having to pay for it.

Here is the bound we seek. Decompose the changes in the auxiliary
graph into directed trails, as described below. Call a collection
of whole trails \emph{admissible} if at most one trail starts and
at most one ends at each terminal. Thus a start and an end at the
same terminal are allowed, but two starts or two ends are not.
Trails without terminals impose no restriction.
For such a collection write $B$ for its set of edges and put
$X=M\triangle B$, restricting the matchings to the auxiliary graph.
We will construct an affine function $L_e$ of the edge indicators
such that
\begin{equation}\label{eq:transfer}
 \begin{aligned}
 L_e(M)&=R_e, & L_e(N)&\ge I_e+H_e,\\
 L_e(M\triangle B)&\le G_e(M\triangle B)
      &&\text{for every admissible collection.}
 \end{aligned}
\end{equation}
Why do we seek an affine lower bound that is tight at $M$?
Each group is evaluated relative to $M$, so even a small loss
at $M$ could be counted once per group. With~\eqref{eq:transfer},
for \emph{any} partition $\mathcal B_e$ into admissible collections
we have
\[
 \sum_{B\in\mathcal B_e}\bigl(G_e(M\triangle B)-G_e(M)\bigr)
 \ \ge\ \sum_{B\in\mathcal B_e}\bigl(L_e(M\triangle B)-L_e(M)\bigr)
 \ =\ L_e(N)-L_e(M).
\]
The last equality holds because each change occurs in just one
collection. The partition in Lemma~\ref{lem:cycles} has precisely
the property we need. The choice of $L_e$ will be independent of
that partition.

\subsection{Drawing the trails}

There are two kinds of pairings in the proof. A \emph{turn} is made
at a vertex of the doubled graph. All books use the same turns.
A \emph{join} specifies which changes follow each other on a trail
in a particular book. Usually we just copy the turns. On a few
occasions we will change the joins in one book. This affects neither
the turns at the physical vertices nor the joins in any other book.

We prescribe some turns in the visible components, as described
below. Orient the changes and complete the turns according to
Section~\ref{sec:turns}. For the time being join two ends in a book
whenever they are paired by a turn and both edges belong to its
auxiliary graph. We obtain directed trails, possibly closed. At a
terminal of the book take the negative of the sign of the physical
incidence. Thus one may draw the trails in the book by reversing
the original directions. Assign their unpaired ends as follows.
\begin{itemize}
\item At a hub use the terminal of that hub.
\item At a leaf tip use the slot assigned to the crossing turn at
the physical vertex. Different occurrences of the tip have separate
pairs of slots.
\item At the tip $i$ of a centered page with $e=uv$, $f=ui$ and
$g=vi$, count an unpaired end of $f$ or of $g$ at the terminal of
$u$.
\end{itemize}
To see the last rule, identify $i$ with $u$ in this book. Now $g$
has one end at each hub, whereas $f$ has two opposite ends at $u$.
Thus changing $g$ alone toggles both hub bits, just as changing
$e$ would. Changing $f$ alone toggles neither bit.

Changing whole trails preserves the degree bound at both hubs.
An internal turn exchanges one red and one blue incidence. Each
insertion paired outside the auxiliary graph has its own old unit
of capacity outside. At a leaf tip the slot rule gives exactly the
required new load. At a centered tip we need no degree bound.
At a hub the parity changes according to the number of exposed ends
there. Indeed, each join cancels opposite signs at the same location,
and the two ends of an auxiliary partner cancel as well. This gives
exactly the hub bits defining $V_e(X)$.

In the modifications below we keep all leaf-tip joins. We change
only joins of opposite signs at the same location, or omit auxiliary
partners after exposing both ends. These operations preserve the
terminal sums of the entire collection, since exposing a joined
pair adds two opposite signs and an auxiliary partner has both
ends at the same terminal. They also preserve the parity
calculation for each resulting group of trails. Whenever an auxiliary
partner is omitted, we omit it from the auxiliary graph for both
matchings. In those cases none of the functions in~\eqref{eq:transfer}
will use its indicator. We will check the two hub capacities whenever
we change the joins there.

\subsection{Which changes should go together?}

We first decide where to charge the chords of $N$. The choice on a
visible page will also tell us which turns to prescribe.
Call a book \emph{empty in $M$} if $M$ contains neither its tree edge
nor any of its chords or leaf spokes. We ignore auxiliary partners
in this definition.

\paragraph{Invisible pages.}
A chord in $N$ on an invisible page has a partner absent from
$M\cup N$. Assign it to such a partner. A common chord thus keeps
its old assignment. If both partners are absent, we choose one whose
book is empty in $M$. To see that we can do so, let the partners be
$e=uv$ and $f=ui$, with chord $g=vi$. Then $g$ is blue since an old
chord has an old partner. A private partner has only this one page
and its book is empty in $M$. Otherwise, if both books were nonempty,
Lemma~\ref{lem:reference} would give two four-cycles of $M$ through
$u$. They must coincide since the degree in $M$ is at most two.
But the vertex opposite $u$ would be $v$ on one cycle and $i$ on the
other.

\begin{figure}[htbp]
\centering
\begin{tikzpicture}[font=\small]
\foreach \shift/\k in {0/0,7.3/1}{
 \begin{scope}[xshift=\shift cm]
 \coordinate (u) at (0,0);
 \coordinate (v) at (2.12,0);
 \coordinate (i) at (1.06,1.66);
 \coordinate (x) at (-1.38,.86);
 \coordinate (y) at (-1.38,-.86);
 \draw[old] (u)--node[below]{$e$}(v);
 \ifnum\k=0
   \draw[new] (i)--node[right]{$g$}(v);
   \draw[old] (u)--node[above left]{$f$}(i);
   \draw[new] (x)--(u)--(y);
   \node at (.3,-1.34) {Charge $g$ to $f$.};
 \else
   \draw[treeedge] (i)--node[right]{$g$}(v);
   \draw[new] (u)--node[above left]{$f$}(i);
   \draw[old] (x)--(u);
   \draw[new] (u)--(y);
   \draw[ink,very thick] (.42,0) arc[start angle=0,end angle=57.44,radius=.42];
   \node at (.3,-1.34) {Charge $g$ to $e$ and pair $e$ with $f$.};
 \fi
 \foreach \p/\pos in {u/below,v/right,i/above,x/left,y/left}
    \node[pt,label=\pos:$\p$] at (\p) {};
 \end{scope}}
\end{tikzpicture}
\caption{A mark at $e$ when $g\in N$. The spokes $ux$ and $uy$
belong to leaves of the book on $e$. Red solid edges are removed
and blue dashed edges are inserted. On the left $g$ must be blue.
On the right $g$ can also be common.}
\label{fig:mark-turn}
\end{figure}
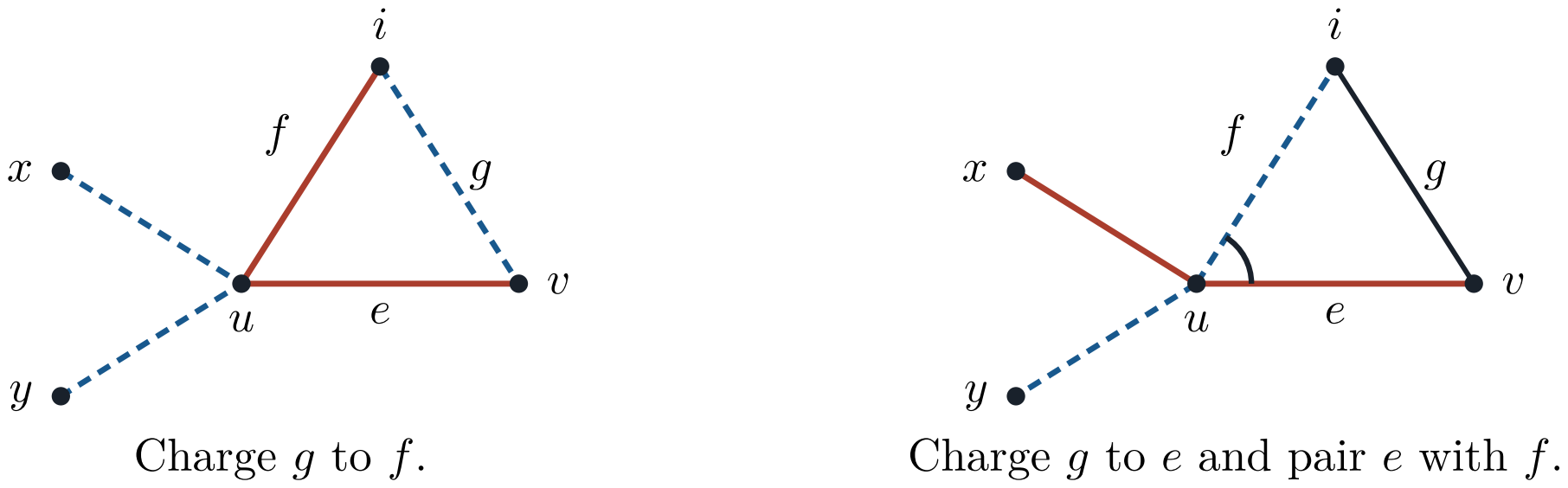

\paragraph{Visible pages.}
Consider the same three edges, now on a visible page.
Suppose we assign $g$ to $e$. If a group leaves us with two leaf
spokes at $u$ and the chord $g$ but without $e$, the book on $e$
has an overload. We will mark the pairs for which this is a risk.
Mark $(e,g)$ if two distinct leaf spokes of the book on $e$ at $u$
belong to $M\cup N$. We count even the spokes of invisible leaves.
Define the mark at $f$ symmetrically. A mark at $e$ accounts for
all four incidences at $u$ in the two matchings, namely $e,f$ and
the two spokes. In particular $e,f$ are exclusive and at most one
of the partners is marked. By privacy of the spokes, every other
visible prescribed page on either partner must be a leaf on $e$.
See Figure~\ref{fig:mark-turn}.

Assign a visible chord of $N$ to a partner outside $N$. Such a
partner exists since $N$ avoids the triangle. When both partners
are available, choose an unmarked one. Break ties in a fixed order.

For every tree edge $e$ present in at least one matching, let
$\mathcal D_e$ consist of the following chords.
\begin{itemize}
\item If $e$ is red, take the chords assigned to $e$ in $N$.
\item If $e$ is blue, take all the old chords on $e$.
\item If $e$ is common, take none.
\end{itemize}
All these chords lie on visible pages. For a red edge this follows
from the assignment on invisible pages. For a blue edge it follows
since an old chord has its other partner in $M$. Thus $\mathcal D_e$
lists precisely the chords charged to $e$ in the matching omitting
$e$ when it is exclusive.

\begin{lemma}\label{lem:visible-choices}
In each component of visible triangles we can prescribe disjoint
turns with the following properties.
\begin{enumerate}[label=\textup{(\roman*)}]
\item Each visible retained triangle contains a turn. If
$\mathcal D_e=\varnothing$, so does every visible leaf on $e$.
\item If $\mathcal D_e$ contains an exclusive chord, $e$ is paired
with one such chord.
\item If $g\in\mathcal D_e$ and $(e,g)$ is marked, $e$ is paired
with the other partner of $g$.
\end{enumerate}
The choices use only the component and the stars at its vertices.
\end{lemma}

\begin{proof}
A visible retained triangle contains edges of both exclusive colors
since neither matching contains the triangle. Pair any two of
opposite colors. Its edges are private.

For~\textup{(ii)} use one exclusive chord in $\mathcal D_e$, at its
common endpoint with $e$. The two edges have opposite colors.
A blue chord can be chosen only by the partner to which it is assigned.
A red chord has only one partner outside $M$, so only this partner
can choose it.

For~\textup{(iii)} write again $e=uv$, $f=ui$, $g=vi$. If $e$ is
red, then $f\in N$, as otherwise we would have assigned $g$ to $f$.
If $e$ is blue, then $f\in M$ by the old chord property. Since the
mark makes both partners exclusive, they have opposite colors.
Pair them at $u$. This uses the other end of $e$ from the possible
turn with $g$, and similarly for $f$. Neither partner is on a second
visible centered page. Moreover, $f$ has no visible leaf and
$\mathcal D_e\ne\varnothing$. Thus neither partner needs a turn with
a leaf spoke.

Finally suppose $\mathcal D_e=\varnothing$. Pair opposite exclusive
spokes of each visible leaf at its tip whenever possible. On each
remaining leaf we must pair $e$ with a spoke of the opposite color.
Indeed, a common $e$ would already have forced two opposite exclusive
spokes. There are at most two visible pages through $e$. If two
leaves need a turn with $e$, choose different ends. This could fail
only if both leaves forced the same end. Then both spokes at the
other end would be common, giving degree at least three in the
matching containing $e$. All these choices are compatible since
leaf spokes are private.

All the visible pages through an edge belong to the same component,
and every mark can be read at the common endpoint of the partners.
Thus the choices can be made in fixed order independently in each
component.
\end{proof}

Orient the changes and complete these turns by
Lemma~\ref{lem:reorient}. In particular the turns have now been fixed
even for the books at which we will modify the joins.

\subsection{The ordinary case}

Here is the estimate that accounts for most books. Suppose
$e\in M\cup N$ and keep the joins copied from the turns. Assume for
now that the book receives no transfer. Transfers will only be
sent by books whose tree edge is absent from both matchings.

Let $\mathcal L_e$ denote the visible leaves on $e$. Only these
leaves can be complete in $X=M\triangle B$. In particular,
$d_e(X)\le Q_e$ by the bound of two visible pages and
Lemma~\ref{lem:prices}. Formula~\eqref{eq:book-credit} gives
\[
  G_e(X)\ge -d_e(X) \quad\text{if }e\in X,\qquad
  G_e(X)\ge 0 \quad\text{if }e\notin X.
\]
Suppose $e\notin X$ and some chord is present. Unless there is an
overload, we have the stronger estimate
\begin{equation}\label{eq:restrict-visible}
                 G_e(X)\ge Q_e-d_e(X).
\end{equation}
In fact $C_e+p_e\ge2$ in this case.

If $\mathcal D_e=\varnothing$, take $L_e=0$. We have $R_e=I_e=0$.
Whenever $e\in X$, the turn on each visible leaf keeps the triangle
incomplete, so $d_e(X)=0$. This proves~\eqref{eq:transfer}.

Suppose now that $\mathcal D_e\ne\varnothing$. Whenever $e\notin X$,
some $g\in\mathcal D_e$ belongs to $X$. Indeed, a common chord
remains present, and if all these chords change then one changes
together with $e$ by Lemma~\ref{lem:visible-choices}\textup{(ii)}.
Write $g=vi$ and $f=ui$ as before. An overload could occur only
at $u$. This would imply that $(e,g)$ is marked and that $f$ is
absent from $X$. But by part~\textup{(iii)} of the lemma the two
partners change together, so exactly one of them is present in $X$.
This proves~\eqref{eq:restrict-visible} whenever $e\notin X$.

For each $L\in\mathcal L_e$ choose a spoke $s_L$ missing in the
matching containing $e$. We deduct the charge as soon as the chosen
spoke is present, even if the second spoke is missing. This gives
the same affine function for both colors of $e$,
\begin{equation}\label{eq:visible-block}
 L_e(X)=Q_e(1-h_e)-\sum_{L\in\mathcal L_e}D'_L[s_L\in X].
\end{equation}
Every complete leaf contains its chosen spoke. Thus
$L_e(X)\le G_e(X)$. It remains to evaluate this expression at the
two matchings.

\paragraph{The tree edge is red.}
Every chosen spoke is blue. Hence $L_e(M)=0=R_e$, and
\[
          L_e(N)= Q_e-\sum_{L\in\mathcal L_e} D'_L \ \ge\ I_e .
\]
Indeed, the leaves and the pages charged to $e$ in $N$ are distinct
visible pages on $e$, so their total charge is at most $Q_e$.
This explains why we needed a turn with only one chord, even if
two were assigned to the book.

\paragraph{The tree edge is blue.}
Now $L_e(N)=0=I_e$. Every visible leaf on $e$ is complete in $M$.
To see this, recall that $e$ has an old chord. If $e$ is private
there is no leaf. Otherwise the two complete tips of its old
four-cycle already account for both possible visible pages on $e$.
Consequently $L_e(M)=Q_e-d_e(M)=R_e$. This proves~\eqref{eq:transfer}
in the ordinary case.

\subsection{The tree edge is missing in both matchings}

Let $e=uv\notin M\cup N$. Every page on $e$ is invisible.
Nevertheless, we may have to pay for several chords. As long as
$X$ causes no overload, we have
\begin{equation}\label{eq:absent-charges}
 G_e(X)=Q_e\left\lceil C_e/2\right\rceil
       -[C_e\text{ odd}]\,d_e(X)
       \ \ge\ \sum_{\substack{g\in X\\g\text{ chord on }e}}D'_g .
\end{equation}
Indeed, pair the chords arbitrarily. Each pair costs at most $Q_e$.
If one chord remains, there can be at most one complete leaf, since
the chord uses a unit at one hub. The charge of the remaining chord
plus that of the complete leaf, if any, is again at most $Q_e$.

Thus only an overload can cause a loss, and then we lose the charge
of just one chord. We will identify an edge change that must be made
whenever this loss occurs. We will deduct the charge on this change
and transfer it to the other book of the chord. The transfer will
be made even if no group in the eventual partition causes the loss.
In this way both books can decide on the transfer before either
one knows its partition.

\paragraph{An empty book.}
If the book is empty in $M$, omit all auxiliary partners and join no
ends at the hubs or centered tips. Keep the usual rule at leaf tips.
Every subset of the remaining changes respects both hub capacities
since all changes are insertions. An overload at $u$ would require
two spokes at $u$ and one chord $vi$. The end of this chord at $i$
is counted at $u$. This would give three unpaired ends at the same
terminal in one admissible collection, which is impossible. No
transfer is needed.

\paragraph{A nonempty book.}
If $e$ is private, its only page is centered and no overload is
possible. Otherwise, by Lemma~\ref{lem:reference}, its two hubs lie
on a four-cycle of $M$ consisting of two complete tips. Keep all
internal turns at the hubs and leaf tips. At a centered tip $i$,
join the changes of $f=ui$ and $g=vi$ if both change and their
signs at $i$ are opposite. Make no other join there. We may join
two changes of the same color here, since $i$ has no degree
constraint in this book.

An overload in this book with chord $g=vi$ requires two leaf
spokes at $u$, so $f=ui$ must be absent. Joining two removals
or two insertions of $f,g$ at $i$ prevents this combination.
When we cannot make such a join, we may need to pay for $g$ in
the book on $f$. We use the following two rules. Each transfer
goes from the book on $e$ to that on $f$ and has amount $D'_g$.
We name the transfer after the color of $f$.
\begin{description}[leftmargin=1.5em,labelwidth=1em]
\item[Red transfer.] Suppose $g$ is old, $f$ is red and there are
two distinct leaf spokes of the book on $e$ at $u$ in the union.
Transfer the charge if $g$ is common or if the signs of $f,g$ at
$i$ agree.
\item[Blue transfer.] Suppose $g$ and $f$ are both blue.
Transfer the charge if their signs at $i$ agree.
\end{description}
Use the same rules with $u$ and $v$ interchanged. A book sending a
charge has its tree edge outside both matchings, whereas a book
receiving one has its tree edge in exactly one matching. In particular
there is no chain of transfers to consider.

\begin{claim}\label{cl:send-charge}
If an overload occurs with $g\in X$ and $g$ is old or assigned to
$e$ in $N$, one of the following holds.
\begin{enumerate}[label=\textup{(\roman*)}]
\item We made a red transfer for $g$ and $f\notin X$.
\item We made a blue transfer for $g$ and $g\in X\setminus M$.
\end{enumerate}
\end{claim}

\begin{proof}
Only the four-cycle case remains. An overload must occur at $u$,
since the chord occupies one unit at $v$. Thus two leaf spokes
at $u$ are present and $f\notin X$.

If $g$ is old, so is $f$. Hence $f$ is red and is removed in the
collection under consideration. If $g$ is red, opposite signs at
$i$ would have joined the two removals, contrary to $g\in X$.
Consequently we made the red transfer.

Suppose that $g$ is blue and assigned to $e$. Then $f\notin M$.
Indeed, otherwise $f$ would be an edge of the old four-cycle at
$u$ and its mate $g$ would also be old. Moreover, $f\in N$,
since otherwise we would have assigned $g$ to a book empty in $M$.
Thus $f$ is blue. Opposite signs at $i$ would have joined the two
insertions, contrary to $f\notin X$. We therefore made the blue
transfer.
\end{proof}

Let $\mathcal C_e$ consist of all old chords on $e$ and all chords
assigned to $e$ in $N$, counting each chord once. Let $\mathcal R_e$
and $\mathcal A_e$ consist of the chords for which we made a red
and a blue transfer from $e$, respectively. For such a chord write
$f(g)$ for its other partner. For a red transfer deduct the charge
when $f(g)$ is removed. For a blue transfer deduct it when $g$ is
inserted. Thus we set
\[
 L_e(X)=\sum_{g\in\mathcal C_e} D'_g[g\in X]
       -\sum_{g\in\mathcal R_e} D'_g[f(g)\notin X]
       -\sum_{g\in\mathcal A_e} D'_g[g\in X].
\]
Without an overload,~\eqref{eq:absent-charges} gives
$L_e(X)\le G_e(X)$. In an overload, there is at most one positive
term, and Claim~\ref{cl:send-charge} supplies its deduction.
All old chords on $e$ are assigned to $e$ in $M$ and no deduction
applies at $M$. A common chord keeps its assignment. In $N$ each
outgoing transfer is deducted exactly once. Thus $L_e(M)=R_e$ and
$L_e(N)=I_e+H_e$, proving~\eqref{eq:transfer} for every book with
$e\notin M\cup N$.

\subsection{Paying for a transferred charge}

We have seen why we have to transfer charges. Why should the
receiving book be able to pay? We will use the same observation
twice. Two changes exposing ends of the same sign at one terminal
cannot occur together in an admissible collection. We can therefore
make the book earn $Q_f$ just when we need it.

\begin{claim}\label{cl:receive-charge}
If the book on $f$ receives a red transfer, we can use
\eqref{eq:visible-block} at $f$ after changing the joins in this
book alone.
\end{claim}
\begin{proof}
Keep the notation $e=uv$, $f=ui$, $g=vi$ for the sending edge, the
receiving edge and the chord. Since $f\in M$, it has at most one
old chord. Thus $g$ is its only old chord, $R_f=0$ and there is
only one transfer to $f$.

Leave the end of $f$ at $u$ unpaired in this book. If it was joined,
delete this join, also exposing the other end of the join. The two
exposed ends have opposite signs at the same terminal. This deletion
is safe for the degree bound. Indeed, the union at $u$ contains $f$
and two distinct leaf spokes of the book on $e$. Neither spoke occurs
in the auxiliary graph of $f$, by privacy. Among the at most four
incidences at $u$ in both matchings together, at most two belong to
this auxiliary graph. At $i$ the original joins still enforce the
degree bound.

Suppose $f\notin X$. We claim that $g\in X$. This holds immediately
if $g$ is common. Otherwise the end of $g$ at $v$ is unpaired in
the book on $f$, since the other edge of the page there is $e$ and
it is absent. This end is counted at $u$. Its sign agrees with that
of $f$ at $u$ since the signs at $i$ agree. Thus the collection
removing $f$ cannot remove $g$. See Figure~\ref{fig:transfer}.

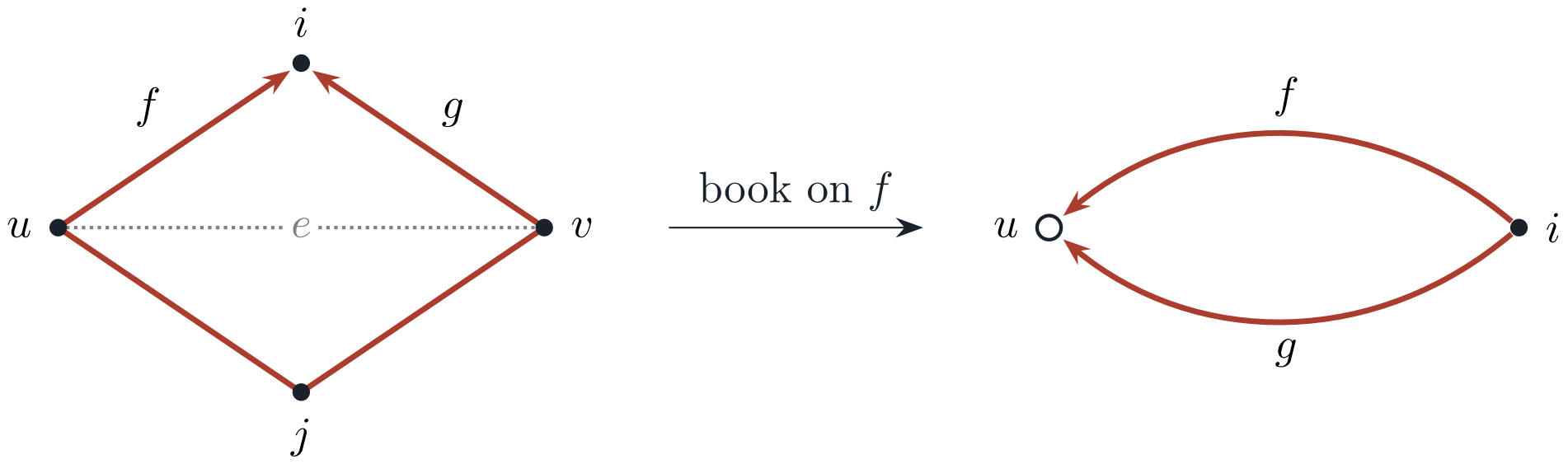
\begin{figure}[htbp]
\centering
\begin{tikzpicture}[font=\small]
 \coordinate (u) at (0,0); \coordinate (v) at (3.9,0);
 \coordinate (i) at (1.95,1.32); \coordinate (j) at (1.95,-1.32);
 \draw[gray,densely dotted,thick] (u)--node[lab]{$e$}(v);
 \draw[old] (u)--(j)--(v);
 \draw[old,arr,shorten >=3pt] (u)--node[above left]{$f$}(i);
 \draw[old,arr,shorten >=3pt] (v)--node[above right]{$g$}(i);
 \foreach \p/\dir in {u/left,v/right,i/above,j/below}
     \node[pt,label=\dir:$\p$] at (\p) {};
 \draw[arr,ink] (4.9,0)--node[above]{book on $f$}(6.94,0);
 \node[op,label=left:$u$] (a) at (7.95,0) {};
 \node[pt,label=right:$i$] (b) at (11.72,0) {};
 \draw[old,arr,shorten >=1pt] (b) to[bend right=40] node[above]{$f$}(a);
 \draw[old,arr,shorten >=1pt] (b) to[bend left=40] node[below]{$g$}(a);
\end{tikzpicture}
\caption{Two red edges of the old four-cycle with the same sign
at $i$. The left side shows physical directions. In the book on
$f$ we reverse them and identify $v$ with $u$. The two incoming
ends at $u$ cannot be used together. We omit the continuations at $i$.}
\label{fig:transfer}
\end{figure}

Keeping $g$ excludes an overload at $i$. At $u$ there is room in
the union for at most one leaf spoke of the book on $f$ besides $f$
and the two private spokes of the sending book. Thus there is no
overload when $f\notin X$. This proves~\eqref{eq:restrict-visible}
at $f$ and hence the lower bound by~\eqref{eq:visible-block}.

It remains to show that this bound includes the extra charge.
There is at most one visible prescribed page on $f$, since each
requires a further distinct incidence at $u$. The page of $g$
itself is invisible. Every chord assigned to $f$ in $N$ lies on
a visible page. Hence by Lemma~\ref{lem:prices},
\[
         I_f+D'_g+\sum_{L\in\mathcal L_f}D'_L\le Q_f .
\]
This gives $L_f(N)\ge I_f+H_f$, as required.
\end{proof}

\begin{claim}\label{cl:receive-blue}
A book receiving a blue transfer is empty in $M$. Every book empty
in $M$ with a blue tree edge satisfies~\eqref{eq:transfer}, including
all its incoming transfers.
\end{claim}
\begin{proof}
Suppose $e=uv$ sends a blue transfer to $f=ui$ on chord $g=vi$.
The book on $e$ has an old four-cycle with $u$ opposite $v$.
If $f$ is private, then its only page has blue chord $g$.
Otherwise, if the book on $f$ were nonempty in $M$, it too would
have an old four-cycle, now with $u$ opposite $i$. As in the
assignment of invisible chords, this is impossible.

Consider any such empty book on a blue edge $f$. Omit auxiliary
partners and make no joins at its hubs or centered tips. Again,
every subset of the changes is a subset of $N$ on the remaining
edges, so both hub capacities hold. Since $f\in N$, no leaf can
be complete and each hub has at most one leaf spoke in the union.
Thus there is no overload, and $G_f(X)\ge0$ for every $X$.

Set
\[
           L_f(X)=\sum_{g\text{ transferred to }f}D'_g[g\in X].
\]
Whenever $g$ in this sum is present in $X$ for an admissible
collection, $f$ is absent from $X$. In fact both edges are blue,
and their two ends at $i$ are unpaired and have the same sign.
Then $C_f\ge1$ and $G_f(X)=Q_f\lceil C_f/2\rceil\ge Q_f$.
There are at most two incoming transfers since each transferred
chord uses a unit of $N$ at one of the two hubs besides $f$.
The chords are on distinct pages, so their total charge is at most
$Q_f$. This proves $L_f(X)\le G_f(X)$, including the case of two
transfers. Finally $R_f=I_f=0$, $L_f(M)=0$ and $L_f(N)=H_f$.
Here $N$ contains both $f$ and each transferred chord. This is
consistent with the preceding argument, since the collection of
\emph{all} trails need not be admissible.
\end{proof}

These cases exhaust the books. An edge missing in both matchings
has either an empty or a nonempty book in $M$. Of the remaining
books, first take those receiving a red transfer, then those empty
in $M$ with a blue tree edge. All others use the ordinary proof.
Only the joins inside a book have been modified. In particular,
if two books use a turn in different ways, the orientation and the
slot choices at the physical vertex are still the same.

\subsection{Adding up the prices}

For each laminar family at a book use the partition of
Lemma~\ref{lem:cycles}. Each group gives the terminal word obtained
by changing the bits with an odd number of ends in the group. By
the trail construction this is a word counted in~\eqref{eq:compare-book}.
The internal choice attaining its value may depend on the group.
A closed trail is allowed to give the reference word again.
Writing $\Delta$ for the change from $M$ to $N$, we obtain
from~\eqref{eq:compare-book} and~\eqref{eq:transfer}
\begin{equation}\label{eq:book-total}
 \sum_{B\in\mathcal B_e}
  \bigl(V_e(M\triangle B)-V_e(M)\bigr)
 \ \ge\ \Delta F_e^0-\frac{Q_e}{2}\Delta(C_e-h_e)+I_e-R_e+H_e .
\end{equation}
Indeed, every change occurs once in the partition, and the bound
$F_e^0-Q_e(C_e-h_e)/2+L_e$ is affine and tight at $M$.
This is the desired bound independent of the laminar family.

We check the signs at the affine parity gates. Take the opposite
signs across all wires, including those for the two occupancy slots
at a hub. In the book on $e$, a chord $g=vi$ contributes its
reversed physical signs at $v$ and $i$ to the terminals of $v$ and
$u$, respectively. In the book on $f$ it contributes the same signs
to the terminals of $u$ and $i$, respectively. Thus at the
intermediate hub $u$ its two contributions cancel, and at its true
endpoints they give the original physical signs on the hub side
of the wires. Every other removed incidence at a hub already gives
its physical sign there. A turn inside the physical group cancels
two opposite terms. Each remaining term cancels against the sign
on its slot wire, by Section~\ref{sec:turns}. Thus the
sum at the parity gate splits into pairs of opposite terms. At a
hub incident with arbitrarily many books this distinction matters.
We can check each pair separately, without reading all these books.

Finally we sum the right hand sides of~\eqref{eq:book-total}
over the books. Every transfer occurs with opposite signs in the
two books, so $\sum_e H_e=0$.
A chord receives its charge once per matching containing it, even
if it changes partners between the two matchings. Thus, for the
set $\mathcal C$ of centered chords,
\[
  \sum_e(I_e-R_e+H_e)
       =\sum_{g\in\mathcal C}D'_g\bigl([g\in N]-[g\in M]\bigr).
\]
In the terms $-Q_e\Delta(C_e-h_e)/2$ each chord occurs at
\emph{both} partners, whereas its charge occurs only once.
The affine parity gates return $t_i/2$ per occupied unit at each
hub $i$. The coefficient of a tree edge $uv$ is therefore
$(t_u+t_v+Q_{uv})/2$, and the coefficient of a chord $ij$ with
partners $e,f$ is $(t_i+t_j-Q_e-Q_f)/2+D'_{ij}$. A leaf spoke
recovers its deducted half hub price. By~\eqref{eq:edgeweights}
these are precisely the original edge weights. We next show why
each of these identities holds also in local expectation.

\section{Proof of Theorem~\ref{thm:main}}\label{sec:final}

We have no bound in terms of $k$ on the size of a tree of shared edges.
How then can we use the comparison of Section~\ref{sec:compare}
if the LP tells us about only $k$ vertices at a time?
The point is that we can determine the contribution of a single
book, including all its transfers, without following a path in the tree.
When we add the contributions, it suffices to compare the two books
of each chord. They must agree on which book pays for the chord and
whether to transfer its charge.

Fix the normalized solution $x$ and the weight function $w$ chosen in
Section~\ref{sec:facet}, so that $M$ is optimal and $w\cdot(x-M)>0$.
Make all replacements of Sections~\ref{sec:prices}--\ref{sec:book}
and fix the resulting optimal assignment $R$ of value $W$. We do this
before asking for any stars. In particular, we know all tree edges,
pages, prices and choices at $M$. Use fixed orders to break ties
in all procedures below. We prove the bounds on the number of
questions along branches of positive mass. On a branch of mass zero
we may stop at the stated bound and return an arbitrary answer.

\paragraph{The turns at a vertex.}
Ask for the star of $v$. Together with $M$ this tells us which
vertices are neighbors of $v$ in $M\cup N$ in the first copy.
Ask for their stars as well. There are at most four such neighbors.
We now know all visible triangles containing $v$, since the answers
also tell us which pairs of neighbors are adjacent in $M\cup N$.
For each such triangle, complete its component by
Lemma~\ref{lem:explore} if we have not already done so. As all three
vertices of the triangle have already been queried, at most $10$
more questions suffice. Two distinct components at $v$ use disjoint
pairs of incident edges, so at most two completions are needed.
Thus the total is at most
\[
                        1+4+2(13-3)=25.
\]
These answers determine the choices of Lemma~\ref{lem:visible-choices}.
Indeed, all visible pages of a given edge belong to the same component,
and all selected leaf spokes at a given hub are in its star, including
those on invisible pages. Orienting the component and completing the
turns as in Section~\ref{sec:turns} gives the signs and slots at $v$.
On a common positive record two such procedures reading the same
component agree on it, since they have obtained the same completed
component with the same stars.

\paragraph{The changes at a book.}
In the auxiliary graph of the book on $uv$ every edge touches $u$
or $v$. Thus the stars at $u$ and $v$ identify all edges of
this graph in $M\cup N$. At each hub
we run the vertex procedure there and at all its neighbors in the
union. We reuse answers within this observation.

How many further questions do we need at a neighbor $i$ of $u$?
We have read both stars and completed every component containing
a triangle on $ui$. Ask for the stars at the other neighbors of $i$,
of which there are at most three. Every remaining triangle at $i$
uses two of these neighbors. Any two such pairs intersect, so all
these triangles belong to a single component. Three of its vertices
have already been queried. Thus we need at most $3+10=13$ further
questions at $i$. Counting both hubs, the bound per book is
\[
                     d=2(25+4\cdot13)=154 .
\]
All untouched leaf tips have both slots unoccupied in
both matchings. The turns, slots and changes on all other edges of
the book are now known.

Consider in particular a chord $vi$ with partners $uv$ and $ui$.
If it occurs in either matching, we have read all three vertex
procedures. For a visible page we know the assignment from the
completed component. On an invisible page a common chord keeps
its assignment. For a new chord we know which partners are absent
and, if both are absent, we use the fixed data at $M$. For a red
transfer we know the leaf counts at $u$ and the signs at $i$.
Leaving the prescribed end unpaired in the auxiliary graph requires
no new information. For a blue transfer we know the colors on the
page, the signs at $i$ and the old four-cycle whenever it is needed.
In particular, the decision to transfer a charge is the same at
the two books. It does not depend on the other transfers received
by either book.

The same bound $d$ suffices for an ordinary vertex, a remaining
triangle or one terminal of a hub. Indeed, for the triangle we need
only the three vertex procedures. For a terminal of a hub we read
either the corresponding book or, for an occupancy slot, the physical
vertex. We can make any two of these observations, including book
observations, after conditioning on a record of at most $d$ questions.
Indeed,
\[
                         3d=462\le k .
\]
Where do we get the spare question in Lemma~\ref{lem:explore}?
We retain the conditioning record when computing probabilities.
To check that two outcomes agree, we need only the questions on
the two paths giving these outcomes. Each procedure chooses its
questions using only its own earlier answers, even if an answer
is already available from the other procedure or the conditioning
record. The restriction to the two paths still has positive mass
by~\eqref{eq:marginal} and has size at most $2d<k$. This leaves
room for the extra feasibility query in Lemma~\ref{lem:explore}.

\paragraph{Balance at a hub.}
A hub may have too many terminals to read all their signals together.
Recall from Section~\ref{sec:certificate} that it suffices to prove
for every positive record $\sigma$ of at most $d$ questions and
every hub $v$ that
\[
                      \sum_i \E[\beta_{vi}\mid\sigma]=0 .
\]
Each summand uses only the observation at \emph{one terminal} $i$.
Fix such a record $\sigma$.
Expand each book signal at the hub into its contributions from
individual edges as at the end of Section~\ref{sec:compare}.
For a chord passing through the hub, read the two books after
the conditioning record. Its two contributions sum to zero on every
positive joint outcome. Thus their conditional means sum to zero.
For an incidence at a true endpoint, read the book together with
the vertex procedure there. The conditional mean is the same as
that of the corresponding physical incidence, with the sign convention
of Section~\ref{sec:compare}. At the vertex, internal turns cancel
and the surviving incidences cancel against the two slot signals.
Adding these conditional identities gives zero. This proves precisely
the balance required for an affine parity gate in
Section~\ref{sec:certificate}.

\paragraph{The objective.}
We can now apply Lemma~\ref{lem:cert}. Use the vectors
of Section~\ref{sec:certificate}. To check one coordinate of the
vectors at the ends of a wire, first run the procedure defining
the sign $t_{u,A}$ of that coordinate. Conditional on its answers we
can still read both ends together. Their opposite signals therefore
give opposite vectors. At each hub the conditional balance just
proved gives vector balance, and at every other gate the signals
already balance on each outcome.

At an ordinary vertex and at a remaining triangle use the changes
of Section~\ref{sec:turns}. At a book use the expected masses of
the groups of Lemma~\ref{lem:cycles}, taking for $c_v$ the expectation
of the right hand side of~\eqref{eq:book-total}. Indeed, by
Lemma~\ref{lem:cycles}\textup{(i)} and~\eqref{eq:norm} the expected
number of groups changing the parity on a set $S$ of the family
is $q_{v,S}$.
The groups may depend on the laminar family, but the lower bound
$c_v$ is the same for every family. At a hub use the path masses of
Section~\ref{sec:certificate}. The two slot terms then give the
expected change in the price of the occupied slots.

In the sum of these bounds each transfer cancels with its receipt
and each chord is charged once in each matching containing it.
These are identities between two observations, just as in the
balance argument. For instance, for a chord $g$ we may read its two
books together. Whenever $g$ is reported, exactly one of them
includes $D'_g$ in its sum of assigned charges $I_e$. Thus the
expected contribution of $g$ to $\sum_e I_e$ is $D'_g x_g$.
The coefficient calculation following
\eqref{eq:book-total} and the definition of the marginals $x_e$ give
\[
                     0\ \ge\ \sum_v c_v
                      \ \ge\ \sum_{e\in E} w_e(x_e-M_e)
                      \ =\ w\cdot(x-M)>0 ,
\]
a contradiction. By~\eqref{eq:ourcone} and~\eqref{eq:goal} this gives
$C_k(M)\subseteq\cone(P-M)$. Lemma~\ref{lem:forward} gives equality.
For rational $y$, both a lift of $y$ and a conic representation of
$y$ by the $N-M$ satisfy systems with rational data. Each system
has a rational solution whenever it has a real one~\cite{Schrijver}.
\hfill$\square$

\paragraph{A description of the polytope.}
It follows that
\[
                 P=\bigcap_{M\in\mathcal M}\bigl(M+C_k(M)\bigr).
\]
Indeed, $P$ lies in every translated cone. For $x\notin P$ choose
$w$ with $w\cdot x>\max_{p\in P}w\cdot p$ and a maximizer $M\in\mathcal M$.
Then $w\cdot(x-M)>0$ but $w\cdot y\le0$ on $C_k(M)$.
The intersection may have exponentially many terms. Our algorithm
only constructs the system at the current matching.

\clearpage
\phantomsection
\pdfbookmark[1]{References}{bibl}

\clearpage
\appendix
\section{Why the local tests preserve the required directions}
\label{sec:structure}

Color the edges of $M$ red and those of $N$ blue. A common edge
has both colors. Can we exchange red and blue on a nonempty proper
subset of $M\triangle N$, preserving the degree in each color at
every vertex and avoiding monochromatic triangles? If this is
impossible, we call the pair $M,N\in\mathcal M$ \emph{rigid}.

Every indecomposable pair $M,N$ is rigid. Indeed, exchanging the
colors on $A\subseteq M\triangle N$ gives $M\triangle A$ and
$N\triangle A$. Their incidence vectors still sum to $M+N$.
If both are feasible, indecomposability implies that $A$ is empty
or all of $M\triangle N$. For rigidity we need this implication
only for exchanges that preserve the degrees in both colors.

An indecomposable pair of doubled solutions also projects to a rigid
pair in the first copy. We can make any such exchange there while
leaving the slack edges and the second copy unchanged. A nonempty
proper exchange would thus decompose the doubled pair. In what follows
we look for such exchanges inside one component of visible triangles.
It suffices to check triangles in that component, since any visible
triangle containing one of its edges belongs to it.

\subsection{Triangles sharing an edge and the square of a path}

\begin{lemma}\label{lem:components}
Let $M,N\in\mathcal M$ be a rigid pair. In $M\cup N$ each edge belongs
to at most two triangles and there is no subgraph isomorphic to the
square of a path on fourteen vertices. Each component of visible
triangles has zero or two vertices of odd degree, counting common
edges twice.
\end{lemma}

We first prove the two assertions about subgraphs. Every
vertex with four distinct neighbors in $M\cup N$ has two red and
two blue edges, all of them exclusive.

\paragraph{Triangles sharing an edge.}
Suppose that $uv$ belongs to three visible triangles. Then $u$ and $v$
have the same three neighbors apart from each other. Interchanging $u$
and $v$ in both matchings preserves the two degrees at every vertex
and cannot create a monochromatic triangle. Suppose without loss of
generality that $uv$ is red. The other red edges at $u$ and $v$ have
different endpoints, since otherwise $M$ would contain a triangle.
Hence the interchange changes a color and keeps $uv$ red, contradicting
rigidity.

\paragraph{The square of a path.}
We claim that $M\cup N$ cannot contain distinct vertices
$p_0,\ldots,p_{13}$ such that $p_ip_j$ is an edge whenever
$1\le |i-j|\le 2$. Additional edges are allowed. Each of the vertices
$p_2,\ldots,p_{11}$ already has four neighbors in this subgraph.
Any triangle through an edge joining two of these ten vertices
consists of three consecutive vertices. Indeed, the third vertex
must lie within distance two on the path from both endpoints.

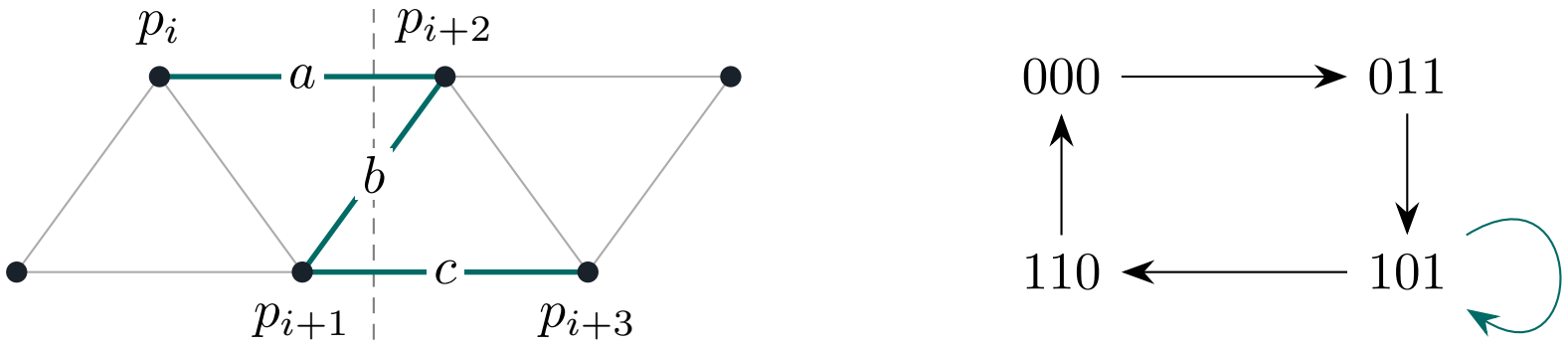
\begin{figure}[htbp]
\centering
\begin{tikzpicture}[font=\small,x=1cm,y=1cm]
\begin{scope}
\coordinate (l) at (-.95,0);
\coordinate (a) at (0,1.3);
\coordinate (b) at (.95,0);
\coordinate (c) at (1.90,1.3);
\coordinate (d) at (2.85,0);
\coordinate (r) at (3.80,1.3);
\draw[gray!65] (l)--(a)--(b)--(l) (c)--(r)--(d)--(c);
\draw[gray,densely dashed] (1.425,-.45)--(1.425,1.75);
\draw[spoke] (a)--node[lab]{$a$}(c)
 (b)--node[lab]{$b$}(c)
 (b)--node[lab]{$c$}(d);
\node[pt,label=above:$p_i$] at (a) {};
\node[pt,label=below:$p_{i+1}$] at (b) {};
\node[pt,label=above:$p_{i+2}$] at (c) {};
\node[pt,label=below:$p_{i+3}$] at (d) {};
\node[pt] at (l) {};
\node[pt] at (r) {};
\end{scope}
\begin{scope}[xshift=6cm]
\node (A) at (0,1.3) {$000$};
\node (B) at (2.3,1.3) {$011$};
\node (C) at (2.3,0) {$101$};
\node (D) at (0,0) {$110$};
\draw[arr] (A)--(B);
\draw[arr] (B)--(C);
\draw[arr] (C)--(D);
\draw[arr] (D)--(A);
\draw[arr,pine] (C) to[out=32,in=-32,looseness=5] (C);
\end{scope}
\end{tikzpicture}
\caption{The state at a cut in the square of a path and the transitions
between states of even parity. Exchanging the colors gives the other
four states and their transitions.}
\label{fig:state}
\end{figure}

We will recolor edges between these ten vertices while
keeping the colors at both ends of the path fixed. Write $r_{ij}=1$
if $p_ip_j$ is red and $r_{ij}=0$ if it is blue, for edges incident
to one of these ten vertices. We scan the path from left to right.
Just before $p_{i+2}$ we record the colors of the
three edges crossing the cut in the square of the path, as illustrated
in Figure~\ref{fig:state}. The resulting state is
\[
  s_i=(r_{i,i+2},r_{i+1,i+2},r_{i+1,i+3})\qquad(0\le i\le10).
\]
A transition from $s_i=(a,b,c)$ to $s_{i+1}=(c,d,f)$ is allowed if
\[
                  a+b+d+f=2
       \qquad\text{and}\qquad 1\le b+c+d\le 2 .
\]
The first condition ensures the two colored degrees at $p_{i+2}$.
The second prevents a monochromatic triangle on $p_{i+1},p_{i+2},p_{i+3}$.

The sums of the bits in two consecutive states have the same
parity, since their sum is $a+b+d+f+2c=2+2c$.
For even parity, the two conditions above give the
directed four-cycle and the loop of Figure~\ref{fig:state}.
For odd parity, complement all bits.
Thus for any two states of the same parity we have at least two
walks of length ten between them. To see this, go from the first
state to the state with the loop and from there to the last state,
using at most three steps each way. At the intermediate state we have
at least four steps to spare. We can spend all of them on the loop,
or go around the cycle once and spend the remaining steps on the loop.

It follows that we can replace the walk $s_0,\ldots,s_{10}$ by a
different walk with the same endpoints. The walks agree on every
edge crossing either end cut. The overlap of consecutive states
fixes a unique color for each edge that occurs twice. Thus the
replacement changes only edges between $p_2,\ldots,p_{11}$ and
preserves the colored degrees. The transition at each of these
vertices checks the triangle with that vertex in the middle. At least
one color changes, whereas the color of $p_0p_2$ stays fixed.
This proves the claim.

\subsection{Why are there at most two odd vertices?}

\begin{proof}[Completion of the proof of Lemma~\ref{lem:components}]
Let $s$ and $e$ be the numbers of vertices and edges of $C$, counting
each edge once. Starting with a triangle, grow $C$ by adding one
triangle at a time along a shared edge. Each new vertex contributes
two edges, so $e\ge3+2(s-3)=2s-3$.
For a vertex $v$ of $C$ let $d_v$ be its degree in
this simple graph, and let $a_v$ be its degree when we count common
edges twice. Write $o_v=a_v\bmod 2$. The quantity
\[
           b_v=4-d_v-o_v=(a_v-d_v)+(4-a_v-o_v)
\]
is nonnegative and is at least the number of common edges at $v$.
Indeed, $a_v-d_v$ counts those edges, and $a_v\le4$ implies
$a_v+o_v\le4$. The number of odd vertices is even. Suppose that at least four
vertices are odd. Since $e\ge2s-3$, we get
\begin{equation}\label{eq:odd-budget}
    0\le\sum_v b_v=4s-2e-\sum_v o_v\le 2 .
\end{equation}
In particular $e$ is either $2s-3$ or $2s-2$.

\paragraph{The case $e=2s-3$.}
Start with any triangle and add triangles sharing an edge with a
previous one until we obtain $C$. Each new vertex contributes two
edges. Equality implies that we never add an edge between vertices
already present. In particular, the last vertex $v$ added has degree
two. There is such a vertex since $s\ge4$.
Now $b_v\ge1$. If $b_v=1$, then $a_v=3$ and one of its two edges
is common. The other endpoint of this edge also contributes at least
one. Thus in either case the triangle introducing $v$ contains
vertices contributing at least two in total.
Start the same construction at this triangle. The last vertex
now lies outside it and contributes at least one more, contradicting
\eqref{eq:odd-budget}.

\paragraph{The case $e=2s-2$.}
Equality forces $b_v=0$ at every vertex. There is no common edge
and every vertex has degree at least three. Let $q$ denote the number
of triangles of $C$. Each triangle after the first contributes at
most two edges, so $2s-2\le 2q+1$ and $q\ge s-1$. Some vertex $v$
belongs to at least $d_v$ triangles, since
\[
                3q\ge3s-3>3s-4=\sum_x (d_x-1).
\]
The neighbors of $v$ thus span at least $d_v$ edges. Each neighbor
has degree at most two in this neighborhood, as $v$ and this neighbor
belong together to at most two triangles. Hence the neighbors form
a cycle of length three or four. Together with $v$ they form a wheel.

In fact $C$ equals the wheel. On its $s'=d_v+1$ vertices the wheel
already has $2s'-2$ edges. Every additional vertex requires at least
two new edges as we grow $C$ from the wheel. Since $e=2s-2$, this
accounts for every edge. No edge can be added between old vertices,
so the last new vertex would have degree two, a contradiction.

We finish by recoloring the wheel. Since a rim vertex has degree
three, preserving its two colored degrees rules out a reversal of
all colors. Figure~\ref{fig:wheel} illustrates both cases with four
spokes.

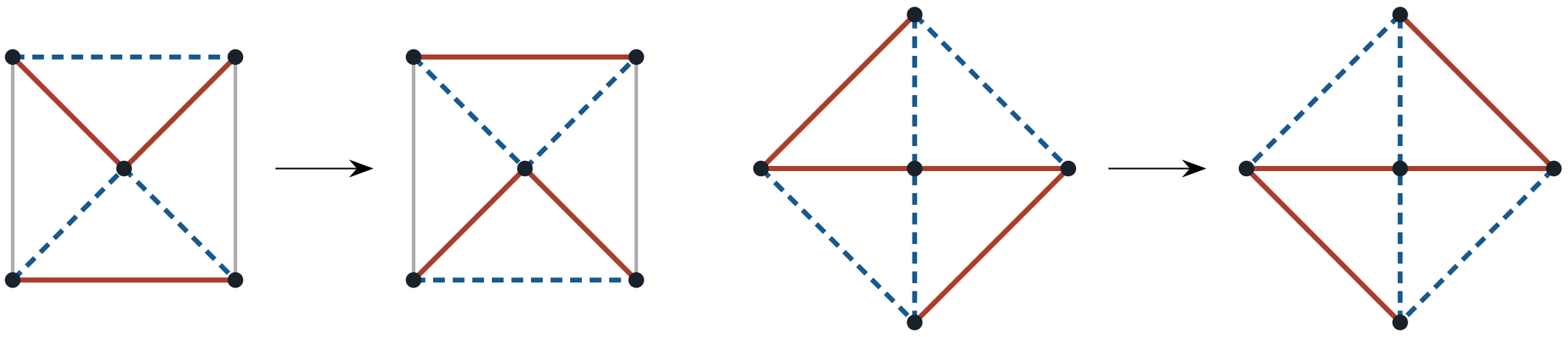
\begin{figure}[htbp]
\centering
\begin{tikzpicture}[x=1cm,y=1cm]
\foreach \x/\s in {0/1,3.6/-1}{
\begin{scope}[xshift=\x cm,yscale=\s]
\draw[gray!65,line width=.9pt] (-1,-1)--(-1,1) (1,-1)--(1,1);
\draw[old] (-1,1)--(0,0)--(1,1) (-1,-1)--(1,-1);
\draw[new] (-1,-1)--(0,0)--(1,-1) (-1,1)--(1,1);
\foreach \v in {(-1,1),(1,1),(1,-1),(-1,-1),(0,0)}
   \node[pt] at \v {};
\end{scope}}
\draw[arr] (1.36,0)--(2.24,0);
\foreach \x/\s in {7.1/1,11.46/-1}{
\begin{scope}[xshift=\x cm,xscale=\s]
\draw[old] (-1.38,0)--(1.38,0)
   (-1.38,0)--(0,1.38) (0,-1.38)--(1.38,0);
\draw[new] (0,-1.38)--(0,1.38)
   (-1.38,0)--(0,-1.38) (0,1.38)--(1.38,0);
\foreach \v in {(-1.38,0),(0,1.38),(1.38,0),(0,-1.38),(0,0)}
   \node[pt] at \v {};
\end{scope}}
\draw[arr] (8.84,0)--(9.72,0);
\end{tikzpicture}
\caption{Recoloring the wheel by reflection. Red edges are solid and
blue edges dashed. Each gray edge keeps its original color. With
adjacent red spokes we interchange top and bottom. With opposite red
spokes we interchange the two tips of the red spokes.}
\label{fig:wheel}
\end{figure}

\begin{itemize}
\item On a rim of length three the wheel is $K_4$. Each red degree
is one or two. If all red degrees are equal, one color forms a perfect
matching. Interchange vertices from different edges of this matching.
Otherwise the red degrees are $1,1,2,2$, by parity. The
red graph is a path on four vertices. Interchange its two endpoints.
In both cases the interchange changes a color and preserves all
colored degrees in the wheel.
\item On a rim of length four, exactly two spokes are red.
If they are adjacent in cyclic order, the rim edge between their
tips is blue and the opposite rim edge is red. The endpoints of
each of the two remaining rim edges have the same red degree, namely
one plus the indicator that this edge is red. Reflect the wheel in
the line through the midpoints of these two edges. The reflection
preserves all red degrees and changes every spoke color.
\item If the two red spokes are opposite, each of their tips is
incident to at most one red rim edge. Each tip of a blue spoke is
incident to at least one red rim edge. Since each rim edge joins
a tip of each kind, all four bounds hold with equality. The rim
colors alternate. Reflecting in the line through the two blue spokes
changes every rim color and preserves all colored degrees.
\end{itemize}

Each permutation preserves the absence of monochromatic triangles
inside $C$. We keep all exterior edges fixed. As every visible
triangle meeting $C$ in an edge is contained in $C$, this contradicts
rigidity and proves the lemma.
\end{proof}

\subsection{The number of vertices in a component}

\begin{lemma}\label{lem:thirteen}
For a rigid pair $M,N$ each component of visible triangles has at
most thirteen vertices.
\end{lemma}

\begin{proof}
Let $J$ be the graph on the triangles of a component, with adjacency
by a shared edge. By Lemma~\ref{lem:components} the degree in $J$
is at most three.

Suppose first that a triangle $abc$ has degree three in $J$.
There is one further triangle on each of its edges. If two of the
three tips coincide, we obtain a $K_4$. Each edge of this $K_4$
is already in two triangles, so this is the whole component.
Otherwise the three tips are distinct and $a,b,c$ each have four
neighbors. A first triangle introducing a seventh vertex $w$ must
therefore use an edge between two tips $x,y$. Now $x,y$ have four
neighbors each, two in $abc$, each other and $w$. Neither $xw$ nor
$yw$ lies in another triangle, since $w$ has no neighbor in $abc$.
A further triangle introducing a new vertex would have to attach
along an edge between two of the original six vertices. Only one
of them can still have a new neighbor. Thus there are at most
seven vertices.

Otherwise $J$ is a path or a cycle. In a cycle omit one triangle.
Its two edges shared with its neighbors are distinct and together
contain all three of its vertices. We obtain in either case an
induced path $T_0,\ldots,T_{q-1}$ in $J$ covering every vertex
of the component. Each triangle after the first adds at most one
vertex. Thus if the path covers at least fourteen vertices, we have
$q+2\ge14$, or $q\ge12$. Suppose this is the case.

Write $T_i=\{v_i,v_{i+1},v_{i+2}\}$. To see that we can do this,
take $v_{i+2}$ to be the vertex common to $T_i,T_{i+1},T_{i+2}$
for $0\le i\le q-3$. If two consecutive such vertices coincided,
four consecutive triangles would contain the same vertex. Deleting
it leaves four edges, with consecutive edges meeting and
nonconsecutive edges disjoint. They form a path on five distinct
neighbors, a contradiction. Hence the common vertices determine
the shared edges except for the first and the last.
At each end use the other endpoint of the shared edge and then
the remaining vertex of the end triangle.

If $v_a=v_b$ for $a<b$, then $b-a\ge5$. Indeed, a repetition at
distance at most two is impossible within a triangle, one at distance
three repeats a triangle and one at distance four repeats an edge
of nonconsecutive triangles. The triangles containing position $a$
have indices from $a-2$ to $a$, restricted to the index range.
Those containing position $b$ have indices from $b-2$ to $b$, with
the same restriction. No triangle in one list shares an edge with a
triangle in the other. Thus the two lists give disjoint sets of
neighbors of $v_a$. Each set has size at least two, and at least
three if the list has two or more triangles. The degree bound of four
forces both lists to be singletons. Hence $a=0$ and $b=q+1$.

It follows that the first fourteen positions are distinct. Indeed,
the only possible repetition involves the last position, and in
that case we have at least fifteen positions for the fourteen or
more distinct vertices. The first fourteen positions give the square
of a path on fourteen vertices, which was excluded in the proof of
Lemma~\ref{lem:components}.
\end{proof}

\subsection{Choosing the signs simultaneously}

For an indecomposable pair $M,N$ we represent $N-M$ in the LP by
extending $N$ to the doubled graph and choosing signs. A choice
for one set of queries might conflict with a choice for another.
We show that a single choice works for all query sets.

\begin{lemma}\label{lem:extension}
Fix the doubled solution $\widehat M$ of Section~\ref{sec:split}.
Let $M,N\in\mathcal M$ form an indecomposable pair. Any extension
$\widehat N$ of $N$ minimizing $|\widehat M\triangle\widehat N|$
forms an indecomposable pair with $\widehat M$.
For every doubled solution $\widehat N$ forming an indecomposable
pair with $\widehat M$, we can assign signs so that the record
on every queried set passes all the tests of Section~\ref{sec:tests}.
\end{lemma}
\begin{proof}
For the first assertion take a minimizing extension $\widehat N$.
Suppose $\widehat M+\widehat N=U+V$ for two doubled solutions.
Project onto the first copy. By indecomposability, after possibly
interchanging $U,V$, their projections are $M,N$, respectively.
Each edge on which $\widehat M$ and $\widehat N$ differ changes
its membership relative to $\widehat M$ in exactly one of $U,V$.
All other edges keep their membership. Hence
\[
 |\widehat M\triangle U|+|\widehat M\triangle V|
             =|\widehat M\triangle\widehat N|.
\]
Minimality gives $|\widehat M\triangle V|\ge
|\widehat M\triangle\widehat N|$. Thus $U=\widehat M$ and
$V=\widehat N$.

Now fix any such indecomposable doubled pair. The stars of $\widehat N$
pass test~(i). Its first matching $N$ forms a rigid pair with $M$,
as observed at the beginning of the appendix.
Lemmas~\ref{lem:components} and~\ref{lem:thirteen} give~(iii) for
$M\cup N$. Passing to $M\cup N_S$ only deletes edges. It cannot
create triangles or join distinct components.

It remains to assign signs that balance at each vertex as required
in~(ii) and give the prescribed nets in~(iv).
In the first copy group the edges of each component
of visible triangles into one set. Each remaining edge of
$\widehat M\cup\widehat N$ forms a set by itself. Within each set
keep only edges of $\widehat M\triangle\widehat N$.
Removing the common edges does not affect the degree parities.
Consequently, by Lemma~\ref{lem:components}, each set has either
zero or two vertices of odd degree.

For each set with two odd vertices draw an auxiliary edge joining
these vertices. All degrees in the resulting multigraph are even,
since the degree of every vertex in $\widehat M\triangle\widehat N$
is even. Indeed, each solution has degree two there and a common
edge removes two incidences from the count. Decompose the auxiliary
multigraph into circuits and orient each circuit arbitrarily.

Each auxiliary edge can be replaced by a path in the corresponding
set of changes, directed from its tail to its head. Indeed, the
two odd vertices belong to the same connected component of that
set, since each connected component has an even number of odd vertices.
What remains in each set has even degrees. Decompose these edges into
cycles and orient each cycle arbitrarily.
Give each entering incidence sign $+1$ and each leaving
incidence sign $-1$. Unchanged incidences receive sign zero.
At every vertex the signs sum to zero, proving~(ii). Within each
component $C$ the net $z_C(v)$ is zero at every even vertex $v$.
If there are odd vertices, the two nets there are $+1$ and $-1$.

Finally, a component all of whose vertices have been queried cannot
acquire any further triangle. A first such triangle would share an
edge with the component, and both its other edges would already
have been reported at the endpoints of that edge. Thus~(iv) holds
with the same signs on every restriction.
\end{proof}

\subsection{Reading a component from local probabilities}

In the preceding proof we chose the signs once and restricted them
to all queried sets. For the reverse inclusion we are given only
local probabilities. The answers need not come from a single matching
on the entire graph. How can we tell when we have seen a whole
component? Once we have queried both endpoints of an edge, we know
all visible triangles containing it. We use this observation to
explore a component even if its vertex set is unknown at the outset.

\begin{lemma}\label{lem:explore}
Suppose the answers on $S$ have positive mass and $|S|<k$.
Then $N_S\in\mathcal M$, and every component of visible triangles in
$M\cup N_S$ has at most $13$ vertices. Suppose $A$ is such a
triangle and $h$ vertices of its component have already been queried.
If $|S|+13-h\le k$, we can complete the component by at most $13-h$
further queries. Its edges, colors and incident labels on these
edges agree in all positive extensions of the resulting record.
\end{lemma}
\begin{proof}
For any unqueried vertex $v$, the marginal equation guarantees a
positive extension by its star. This star has to contain every edge
of $N_S$ incident to $v$. Thus the degree of $v$ in $N_S$ is at most
two. The same holds for queried vertices by agreement, and the
triangle test excludes every triangle in $N_S$. We use the spare
query separately for each $v$ in this argument. In particular, we
never need to extend the record to all the unqueried vertices at once.

The bound of thirteen follows directly from test~(iii), even
for a record of size $k$. As long as the current component of $A$
has an unqueried vertex, query one such vertex. Along any positive
branch the component may grow, but it never loses a vertex. The
number of queried vertices in it therefore increases by at least
one at every step. This proves termination within the stated budget.
Once all vertices have been queried, no triangle sharing one of
the component edges can first appear later, by agreement at its
two endpoints. All stars of the component are then fixed.
\end{proof}
\section{A laminar dual for an edge system}\label{sec:dual}

Fix a feasible edge system as in Theorem~\ref{thm:dual}.
What would constitute a proof that a
given assignment is optimal? Suppose first that we can change prices
at the two ends of each wire by opposite amounts so that every gate
prefers its own word. Summing the local inequalities immediately gives
the required bound. The simplest obstacle is a cycle. Suppose that
each gate on the cycle has two preferred choices for the two cycle
bits, one the complement of the other, and that the two preferred
words agree on every other bit at that gate. Once we make a choice
at one gate, we have to go around the
cycle propagating this choice. We may return with precisely the wrong
bit.

To see which inequality we are missing, suppose that our preferred
words disagree on exactly one wire of the cycle. To obtain agreement
we must change one end of this wire and either both ends or neither
end of each other cycle wire. Thus we change an odd number of the
cycle bits, counted at their ends. In particular,
at some gate exactly one of the two bits changes. We introduce a test
for this event at each visit to the cycle. The sum of the tests is
at least one. Charging for this inequality allows us to continue the
search for compatible preferred words.

The search combines blossom contraction and price changes, as in
Edmonds' algorithms for matching~\cite{EdmondsPaths,EdmondsWeighted}.
For even delta-matroids, Kazda, Kolmogorov and Rol\'{\i}nek~\cite{KKR}
contract a blossom by introducing a single new bit per visited gate
and requiring exactly one of these bits to be set. In their contraction
a gate changes either none or one of its bits on the blossom. Here we
keep one bit per \emph{visit} to a real gate and record the parity
of the changes in the corresponding pair. In particular we may change
both bits of the pair at once. A later cycle may itself use a parity
bit created at an earlier visit. Thus the sets of terminals tested
at a given gate grow by taking unions of disjoint sets. This is how
the laminar family of Theorem~\ref{thm:dual} arises.

The search starts with a preferred word at each gate. In each phase
we try to remove two disagreements. When the search stops, all wires
agree and every parity inequality for which we still charge holds
with equality. This will give the rows of Theorem~\ref{thm:dual}.
We defer one issue to
Appendix~\ref{sec:restore}. When we undo the contractions, how can we
choose the two bits of a test without losing the choices made at other
visits to the same gate? We shall need the answer both during the
search and at its termination. The search is used only in the proof.
The algorithm for $2$-matchings does not have to perform it.

\subsection{Tight words and contractions}

Let $N$ be the total number of terminals. At one end of each original
wire $e$ add $\delta_e$ to the score of every word using that end.
Choose the $\delta_e$ arbitrarily small and, together with $1$,
linearly independent over $\mathbb Q$. This is possible since the
rational span of any finite set of reals is countable. All allowed
words had rational scores before this perturbation. We remove the
perturbation at the end of the proof.

We call the original gates \emph{real gates}. For the time being
we choose their allowed words independently. We call such choices
a \emph{collection} of words. A collection is an assignment precisely
when the two bits on every wire agree. We have a
\emph{disagreement} on a wire if its two bits differ. We call the
individual bit positions at the gates \emph{arguments}.

We allow opposite price adjustments at the two ends of a wire.
A \emph{tight} word is a word of maximum value at its gate, including
these adjustments. At each gate, fix a tight word, called the current
word. A \emph{turn} is a pair of arguments such that changing both bits
in the current word gives another tight word. For two tight words,
exchange gives two tight words again, since neither score can
increase and their sum cannot decrease. In particular, we can partition
the difference of the current word and any other tight word into
turns. To see this, keep the current word fixed and move the other
one towards it, using exchange at a differing position. In each step
the two positions removed from the difference form a turn in the
current word. We have proved that each turn is available separately. Whether
we can make several turns together will require a further argument.

Form a graph on the arguments of a gate with an edge for each turn.
The components are independent of the current word. In fact, any two
tight words differ in an even number of positions in each component,
by comparing each of them with the current word. Thus a turn from
any other tight word has both ends in the same component. Interchanging
the roles of the current words gives equality of the partitions.
Moreover we may
combine restrictions of different tight words to different components
arbitrarily. To copy the restriction of one word, use exchange towards
it at differing positions in that component. The partner has to be in
the same component, and every step reduces the difference by two.

The \emph{search graph} has one vertex per such component, including
singletons, and one edge per wire joining its two components. Parallel
edges are allowed. In addition to the real gates, we shall have gates
called \emph{centers}. A center $B$ has value zero on the words with
exactly one bit set and no other feasible words. Its wires, called
\emph{marks}, run to real gates. On each of them we have a price
adjustment $-\lambda_B$ at the center and $+\lambda_B$ at the real
gate, where $\lambda_B\geq 0$ is the charge of $B$. Each center gives
one vertex of the search graph. We refer to the remaining original
wires as ordinary wires.

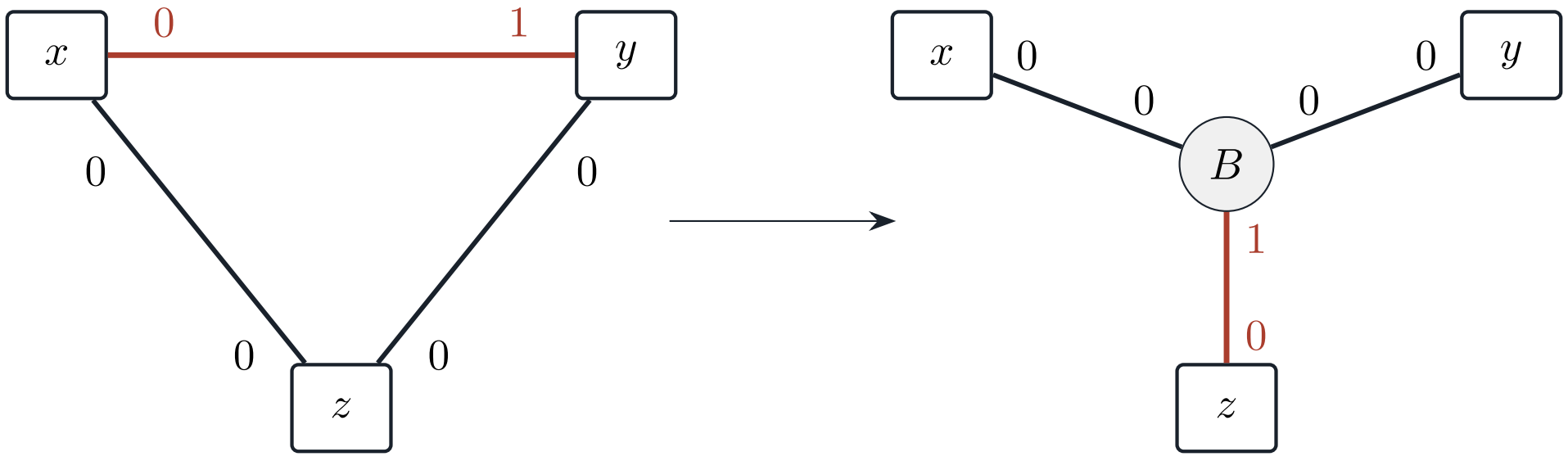
\begin{figure}[htbp]
\centering
\begin{tikzpicture}[font=\small]
\foreach \offset/\part in {0/1,7.15/2}{
 \begin{scope}[xshift=\offset cm]
   \node[boxgate,minimum width=8mm] (a) at (0,0) {$x$};
   \node[boxgate,minimum width=8mm] (b) at (4.6,0) {$y$};
   \node[boxgate,minimum width=8mm] (c) at (2.3,-2.85) {$z$};
   \ifnum\part=1
     \draw[old] (a)--node[pos=.12,above,wine]{$0$}
                        node[pos=.88,above,wine]{$1$}(b);
     \draw[treeedge] (a)--node[pos=.15,below left]{$0$}
                             node[pos=.85,below left]{$0$}(c)
                        --node[pos=.15,below right]{$0$}
                          node[pos=.85,below right]{$0$}(b);
   \else
     \node[circle,draw=ink,fill=black!6,minimum size=7.6mm,inner sep=0pt]
          (B) at (2.3,-.88) {$B$};
     \draw[treeedge] (a)--node[pos=.18,above]{$0$}
                              node[pos=.8,above]{$0$}(B)
                         --node[pos=.2,above]{$0$}
                           node[pos=.82,above]{$0$}(b);
     \draw[old] (B)--node[pos=.18,right,wine]{$1$}
                        node[pos=.82,right,wine]{$0$}(c);
   \fi
 \end{scope}}
\draw[arr,ink] (4.95,-1.34)--(6.78,-1.34);
\end{tikzpicture}
\caption{Contracting a cycle with one disagreement. We indicate the
current bits at the two ends of each wire. At each real gate the pair
of cycle bits becomes a single bit, initially zero. Selecting the mark
of $z$ at the new center $B$ gives the disagreement on the right.}
\label{fig:contract}
\end{figure}

\paragraph{Contracting a cycle.}
Suppose that a simple cycle of the search graph has precisely one
disagreement, and that at each of its vertices the two cycle arguments
form a turn. This includes cycles of length two. We \emph{contract}
the cycle as follows.
\begin{enumerate}
\item At a visit to a real gate replace the two cycle arguments by one
fresh mark. Its bit is the parity of the number of changes on these
two arguments with respect to the current word. We call the pair a
\emph{site} and the current bits its reference. Several visits to the
same gate use different components. For example, with reference
$(0,1)$ the pairs $(0,1)$ and $(1,0)$ both give mark zero, whereas
$(0,0)$ and $(1,1)$ give mark one. We call the two choices for a
given mark its two \emph{orientations}.
\item Absorb each center on the cycle. Its selected mark is on the
cycle, since otherwise the two cycle arguments would not form a turn.
Give the new center all surviving marks of the absorbed centers,
called inherited marks, and all fresh marks. Its initial charge is
zero.
\item Freeze the adjustments on the hidden ordinary wires and the
charges of the absorbed centers. At each real gate add to its stored
table the adjustments being frozen, including those on inherited
marks. For prescribed new bits take the maximum over the corresponding
old words. All other active adjustments remain outside the stored
table.
\end{enumerate}
We call the passage from an old word to the new word its
\emph{projection}. In the other direction, a \emph{lift} chooses
the hidden bits. When computing a stored entry we use a lift
attaining the maximum. By Lemma~\ref{lem:parity} the real tables
are still valuations.
The current real words project to tight words and all bits at the
real ends of the new center are zero, provided its inherited marks
were consistent before contraction. This last condition will hold
whenever we contract. Selecting any one mark at the new center then
creates precisely one disagreement there. Figure~\ref{fig:contract}
shows the case of three real gates.

A center is \emph{live} until we undo its contraction. Live centers
that have not been absorbed are \emph{active}. The centers absorbed in
a contraction become children of the new center. Expanding an active
center of charge zero reverses the three operations, reactivating its
children with their frozen charges. In particular the real tables can
always be obtained from the original tables by the remaining
substitutions. Disjoint substitutions at one gate commute since both
orders maximize over the same hidden bits with the same adjustments.
An operation consuming a mark must itself be undone before we can
undo the creation of that mark.

\subsection{The upper bound}

Let $M_v$ be the adjusted maximum at a real gate $v$. The adjusted score of
each singleton at a center $B$ is $-\lambda_B$. We keep this
term also for an absorbed center, since the opposite adjustments
are now in the real tables. Our upper bound
is
\begin{equation}\label{eq:dualbound}
 U=\sum_{v\text{ real}} M_v-\sum_{B\text{ live}}\lambda_B .
\end{equation}
For a live center $B$ use as tests the fresh and inherited marks at
its creation. Each test is a parity of original bits at one gate, up to
a constant. Denote by $n_B$ the sum of these tests. Their supports are
disjoint at each gate. Over all live centers the supports at any one
gate are laminar, since a new support is the union of two currently
disjoint supports, and a surviving support stays unchanged. An
expansion removes a row before any of the supports it uses can be
split.

For \emph{every} binary assignment to the original wires with equal
bits at both ends, $n_B$ is odd. To prove this, use induction over the
contractions. At each ordinary cycle wire the number of changes at its ends
relative to the reference is even for an agreement and odd for a
disagreement. On each cycle mark use the value of its test at both
ends. The same assertion holds there. Thus the total number of
incidence changes on the cycle is odd. At a real
site the parity of the changes is the fresh mark. At an absorbed
center its two reference bits on the cycle sum to one. Since its old
test sum is odd, the changes there have parity equal to the sum of
the inherited marks from that center modulo two. Adding proves the
assertion. In particular it holds without any local feasibility
assumption. Taking the all-zero assignment and then changing one wire
at a time shows that the constants have odd sum and every wire is
tested at both ends or neither.

For any local distributions with agreeing means, the ordinary
adjustments cancel in expectation, including all frozen ones. In
passing to the adjusted real scores, each live center contributes
$\lambda_B$ times the sum of its tests. Taking a maximum over the
hidden bits can only increase the value. Thus, writing $F$ for the
sum of the original local scores including the perturbation, we get
\[
 \mathbb E F+\sum_{B\text{ live}}\lambda_B(\mathbb E n_B-1)\le U .
\]
Here each expectation uses only the marginal at its own gate. Hence
the rows~\eqref{eq:row} suffice to bound $\mathbb E F$ by $U$, since
$\lambda_B\ge 0$ and each row requires $\mathbb E n_B\ge1$.
Equality for a genuine assignment follows if all these sums
are one and the fully lifted real words attain the adjusted maxima.
Contraction and expansion at charge zero preserve $U$.

There are at most $N$ live centers. To see this, perform just the
contractions still in force, in their original order. Each visit to
a real gate replaces two arguments by one. Every contracted cycle
has at least one such visit, since no wire joins two centers. This
also bounds the number of rows by $N$.

\subsection{Why only one cycle matters}

The graph of turns may be quite dense. We claim that after identifying
the components at each gate, the wires form a graph with at most one
cycle in each connected component. We first explain what survives of
the perturbation when we hide wires.

To specify a \emph{variation}, at each gate with stored table $F$
we choose an integer coefficient $c_X$ for each allowed word $X$,
with $\sum_X c_X=0$ at that gate. The change at argument $i$ is
$\sum_X c_X X_i$ and the contribution to the value of the variation
is $\sum_X c_X F(X)$, summing over allowed words. We permit negative
coefficients so that we can add and subtract differences of words.
A variation is \emph{balanced} if the changes at the two ends of
every wire agree. In this case the
active adjustments cancel. In the initial system there is no balanced
variation of value zero with an odd change on some wire, by our
choice of perturbation. Indeed, the value is a rational number
plus $\sum_e d_e\delta_e$, where $d_e$ is the common change on wire
$e$. If the value is zero, every $d_e$ vanishes. We shall need only
the weaker assertion excluding an odd change, which we call
\emph{genericity}.

We shall need the property even when contractions are undone in an
order different from the reverse of their creation. Consider a
sequence compressing a given collection of live centers, with children
preceding their parents. At a cycle vertex $p$ write $s_{p,e}=1-2m_{p,e}$,
where $m_{p,e}$ is the reference bit of the cycle edge $e$ there.
At an absorbed center the reference is its singleton at contraction.
An \emph{isolated correction} is a difference of two words at the
real gate just before the step, with changes $s_{p,e}$ on the two
cycle arguments and zero elsewhere, up to simultaneous negation,
and of value zero including the adjustments frozen in that step.
We call the contraction \emph{certified} if every real site has such
a correction. There is no requirement that the differences for two
sites at one gate use the same pair of words. For
an absorbed center the difference of the two cycle singleton choices
always gives a correction. At creation the turns on the cycle certify
the actual step.

\begin{lemma}\label{lem:backwards}
Through a certified step we can lift a balanced variation to a balanced
variation of the same value. If some change is odd, this holds also
after lifting.
\end{lemma}
\begin{proof}
Lift each real word through the maximum defining its stored entry,
retaining its coefficient. Drop the new center. At each absorbed
center prescribe the changes of its surviving marks and choose two
integer changes on its cycle marks making the total zero. These
numbers are themselves coefficients of singleton words. We now have
balance away from the restored cycle. With the adjustments of this
step included on both sides, the value is unchanged, since the
adjustment at each absorbed center is constant on singleton words.

Let $d_{p,e}$ denote the preliminary changes. Add $z_p$ times the
correction at each cycle vertex $p$, with its signs chosen as above.
For $e=pq$ the equations for balance are
\begin{equation}\label{eq:oddcorrection}
 s_{p,e}z_p-s_{q,e}z_q=d_{q,e}-d_{p,e}.
\end{equation}
Going around the cycle expresses the first unknown as its negative
plus an integer, since there was one disagreement. We obtain an
equation $2z_1=c$, where $c$ is a signed sum of the
right-hand sides of~\eqref{eq:oddcorrection}. Thus the solution is
unique and is integral precisely when their sum is even. At a real
site the sum of the two changes modulo two
is the change of its fresh mark, since the coefficients sum to zero.
At an absorbed center it is the sum of the changes on its survivors
modulo two. Together these count the changes at the real ends of the
new center. Their sum is zero by balance and the singleton constraint.
The solution is therefore integral. After correction all adjustments
cancel. Odd changes on retained wires persist, and an odd change on a
fresh mark gives an odd sum on its two restored arguments even after
the correction, since a correction changes the sum by an even
integer.
\end{proof}

Consequently genericity holds after any sequence of certified
contractions. We shall maintain such a sequence describing the current
system. Only an expansion can require reordering the sequence.
Lemma~\ref{lem:cuts} in Appendix~\ref{sec:restore} justifies the
reordering. Here is the consequence for the search graph.

\begin{lemma}\label{lem:pseudoforest}
Under genericity each connected component of the search graph has
at most one cycle. If a cycle has a turn at every visit, its number
of disagreements is odd.
\end{lemma}
\begin{proof}
At a vertex with $r$ arguments take a spanning tree of the graph of
turns and the $r-1$ differences of tight words given by its edges.
Their columns have two nonzero entries, each $1$ or $-1$. Changing
row and column signs turns this matrix into the oriented incidence
matrix of the tree. In particular the span has codimension one, and
any integral vector in the span is an integral combination of the
columns, as one sees by removing leaves. This includes $r=1$.

If a connected component has more wires than vertices, impose the one
span equation per vertex on a common change vector on its wires.
Take a nonzero rational solution and scale it to a primitive integral
one, that is, one whose coordinates have greatest common divisor
one. Some coordinate is odd. The column representations give a
balanced variation of tight words, hence of value zero, a contradiction.
For a cycle with turns at every visit and an even number of
disagreements we can give the turn
differences signs so that the changes agree successively along its
edges. The last edge agrees by parity. This again contradicts
genericity.
\end{proof}

At a contraction with zero initial charge, the affected component
becomes a forest. Indeed the new tight real words are precisely the
projections of the old ones. The product over the old components
persists, since each projection is internal to one component. Moreover the parity
on the surviving arguments of each old component, including its
new mark if present, is fixed. A turn cannot cross between two
such components. Thus components may split but cannot merge. Before
any such splits we have replaced the unique cycle by a star from
the new center to the real
visits, transferring the remaining branches of absorbed centers to
the new center. This gives a tree.

\subsection{Which changes can we undo?}

Suppose that we contract a cycle, make some price changes and then
wish to expand it. At a visit where the mark is zero we will want to
choose either the reference pair or its complement. At the time of
contraction we can do so in the current word. Afterwards we have to
do so in a possibly different maximizing word. The following local
argument shows why we keep track of zero witnesses as prices change.

The substitutions at one real gate form a binary forest whose leaves
are the original arguments. Each site $P$ has two children and output
$b_P$. In the fully lifted score the term on this output is $a_Pb_P$,
where $a_P$ is the sum of the charges paid on that mark until it was
consumed or until now. We call $a_P$ its fee. An unconsumed output is
an active mark. A zero witness for an active mark is a tight real
word with bit zero there. We maintain such witnesses separately for
all active marks.

Expose the path from an active mark to a site $P$, keeping the
children of $P$ and all arguments entering the path from the side.
Maximize over the remaining subtrees for their given outputs.
Before adding the fees on the path this gives a valuation, by
Lemma~\ref{lem:parity}. A tight lift is any maximizer including the
fees. We shall use the following property, called path flexibility.

\begin{lemma}\label{lem:pathflex}
Suppose that, starting with no sites, we carry out the contractions,
price changes and expansions described below. Assume that throughout
each price change the current words stay tight and each active mark
has a zero witness. Whenever the fees are positive, the following
holds in every path exposure. If $b_P=0$ in a tight lift, reversing
both children of $P$ and keeping all other exposed arguments fixed
gives another tight lift.
\end{lemma}
\begin{proof}
First suppose there is a tight reference with all outputs on the
path zero and either orientation available at $P$. Compare the given
lift with the reference of opposite orientation. Apply exchange at a
child of $P$ before adding the path fees. If the partner lies outside $P$,
we flip just one child of $P$ in each word. Both outputs at $P$ go from zero to one, a total
gain of $2a_P>0$. No ancestor loses in the sum of the two words,
since its reference bit is zero and either both bits or neither
change. This contradicts maximality. Thus exchange reverses the pair,
preserving the fees and hence tightness in both words.

Conversely, given flexibility, we can obtain the references needed
for this argument without prescribing their exterior bits. Start
with a zero witness at the top. Successively choose the child on the
path to be zero, and finally choose either orientation at $P$.
Any choice made in a projected table can be lifted by an attaining
entry. On each segment of linear motion subdivide at the finitely
many crossings of the fully lifted scores. References from the left
remain tight at a crossing, so the exchange argument applies to
every new maximizer there. On the following open interval the tight
lifts were tight at the crossing. Reversing the pair fixes every
exterior bit, so the two lifts have the same slope during the price
change. Thus flexibility persists.

It remains to check the start of each such motion. At insertion of
a zero-charge center the fully lifted scores do not change. A new
ancestor only groups two formerly exposed bits, and a disjoint
substitution projects exterior bits without changing
the available lifts. For an old positive site the reference argument
still applies with the former path outputs zero, since an added top
fee is initially zero. At each new site the cycle turn gives both
orientations with the projected current word fixed. Unless immediately
undone, the insertion is followed by a positive step on which that
word stays tight. The orientations have the same projected bits,
so both still attain the maximum. This supplies the references at
the new sites on the first open interval. For an old site the
previously available reversal fixes all current exterior bits, so
the two orientations have equal slopes. It therefore remains available
on this interval. If we undo the insertion immediately, the scores
before insertion are restored.

At a removal of zero charges, the references for each remaining
positive site lift through the newly exposed arguments, possibly
with different exterior values for the two orientations. The same
exchange proof works with the opposite orientation reference,
since the remaining reference path is zero. At a disappearing site
we use only the choices valid up to the event from the positive
side. This proves the asserted persistence.
\end{proof}

We record the precise expansion property we will need. In a sequence
of contractions, undoing the last few contractions means first undoing
the last one, then its predecessor, and so forth.

\begin{lemma}\label{lem:expiry}
Suppose a price change ends when one or more active charges reach
zero. Take tight words from the last open interval of the change,
agreeing on the marks of the centers whose charges vanish. These
words lift at the endpoint to tight words agreeing on all restored
wires and retaining all bits outside the expansion. Every active mark
of the resulting system still has a zero witness.
\end{lemma}

The proof is in Appendix~\ref{sec:restore}. The key is to put the
centers that are about to disappear last in a certified order.
Immediately before their charges vanish we can then use exactly
the same expansion argument as at termination. We need the assertion
for several collections of tight words. Each collection can be
lifted separately.

\subsection{Searching from one disagreement}

Initially there are no centers, the adjustments are zero, and we take
any tight word at each gate. The number of disagreements is even.
Indeed the parity of the sum of all bits is the same as in a feasible
assignment, and each disagreement contributes one modulo two.

At the start of a phase all disagreements
are on ordinary wires and all live charges are positive. If there is a
disagreement, choose one as the \emph{root} $r$ and call the others
\emph{targets}. We fix both bits of each target until we remove the
root disagreement and one target disagreement by an augmentation.
During the phase a contraction may move the root to the selected mark
of a center whose marks have real bits all zero. All other centers
then have agreement on their marks. Our aim is to remove two
disagreements. If we fail to find a way of doing so, we will either
contract a cycle or decrease the bound~\eqref{eq:dualbound}.

Start with the two occurrences of $r$ as inputs. From an input
$e$ at one vertex of the search graph follow every turn $ef$.
Stop this branch if $f$ is a target or the root, recording a hit or
a return, respectively. Otherwise mark the local occurrence of $f$
as an output and the opposite occurrence as an input. Repeat until
there is no new input. The reason for passing to the opposite
occurrence is that changing $f$ at just one end would move the
disagreement there. A hit removes a disagreement at the far end
of the walk, provided we can make all the turns together.

By Lemma~\ref{lem:pseudoforest} the component of $r$ has at most one
cycle. We give priority to contraction in the following two cases.
\begin{enumerate}
\item The root lies on the cycle, all other cycle wires agree, and
the two cycle arguments form a turn at each cycle vertex.
\item The root is off the cycle. A path of turns starting at $r$
first reaches the cycle at $h$ along a last wire $e$, possibly $r$.
All wires after $r$ agree. The two cycle arguments $i,j$ at $h$ both
form turns with $e$. All cycle wires agree, and all other visits
to the cycle allow the turn along the cycle.
\end{enumerate}
In the second case first change the words along this path, including
the turn $ei$ at $h$. This moves the disagreement to $i$.
If $X$ was the word at $h$,
flipping $i,j$ in $X^{ei}$ gives $X^{ej}$, which is tight by
assumption. Thus $ij$ is now a turn. In both cases
contract the cycle and choose the new root as described above.
No target is affected. All inherited marks agree before the
contraction, since the only disagreement other than the targets is
on the cycle. Hence their real bits are zero.

\begin{lemma}
If neither contraction applies, there is no return to the root and no
agreeing wire is reached in both directions. A hit allows augmentation.
\end{lemma}
\begin{proof}
A walk following turns cannot immediately reverse a wire. In a tree
it therefore follows a simple path. Once it leaves the unique cycle
it cannot reenter it. If the root lies on the cycle, opposite
traversals of an edge on the remaining arc, or a return, require all
the turns of the first case. Exits at different cycle vertices lead
to disjoint branches and exits along the same edge have the same
direction.

If the root is off the cycle, there is only one possible first entry
$h$. Opposite traversals of a cycle edge require both departures from
$h$ and all intermediate turns, giving the second case. Reversing any
part of the path to $h$ also requires both turns there and a full
traversal. A full traversal cannot continue for another lap since
$ij$ would then be a turn on a cycle with no disagreement, contradicting
Lemma~\ref{lem:pseudoforest}.

Take a shortest walk to a hit. It repeats no edge. Its only possible
repeated vertex is $h$, if it traverses the cycle and leaves along
a different edge $t$. Write its turns there as $ei,jt$. Then $ej$
is unavailable by the second case, and $ij$ by the same cycle
argument. Write $X$ for the current word. Use exchange at $e$ between
$X\triangle\{e,i\}$ and $X\triangle\{j,t\}$. A partner $j$ would
require $ij$, and a partner $t$ would require $ej$. Thus $i$ is the
partner and changing all four bits is tight. The changes along the
walk can therefore be made together, using independence of the
components at a gate. They change the root and target at one end each
and every intermediate wire at both ends.
\end{proof}

\paragraph{What if we augment right after a contraction?}
After a contraction the affected component is a tree, possibly split
into several trees, so we cannot contract again immediately. If we
augment before changing prices, undo the contraction at once. In
fact the augmenting path starts on one spoke of the new star, possibly
passing through the center to another spoke. It leaves exactly one
spoke selected and agreed upon and continues in its attached branch.
It cannot visit another old cycle vertex, or another part of a split
cycle vertex, since the branches were disjoint before splitting.
For a selected fresh spoke use any tight lift of its new local state.
For a selected survivor use that singleton at its old center. This
changes exactly one cycle incidence at the corresponding visit. At
all other visits both old orientations are still available by the
original turns and the component product. Starting at the fixed pair
we can propagate agreement around the cycle. At each subsequent visit one bit is
prescribed, which determines the orientation of its pair. The last
wire then agrees as well, since the total number of incidence
changes is odd and there was just one disagreement. The old prices and tight families are
restored, so this immediate undo needs no positive fee assumption.

\subsection{Changing prices}

If neither contraction nor augmentation applies, we change prices.
For an argument with current bit $a$ and adjustment derivative $p'$,
call $(1-2a)p'$ its \emph{rate}. This is the derivative of the score
difference for changing that bit. Indeed, if the adjustment
is $p$, the gain in this term is $(1-a)p-ap=(1-2a)p$. Thus the rate
at which another word gains on the current word is the sum of the
rates on the arguments on which they differ.
Give ordinary inputs rate $1$, ordinary outputs rate $-1$ and all
other ordinary arguments rate zero. This uses opposite price changes
at the ends of each wire, including a root with two inputs and
opposite bits.

A center reached on its selected mark is called outer and a center
reached only on unselected marks is called inner. A center cannot be
reached in both ways, since every selected and unselected pair forms
a turn. Set $\lambda'_B=1$ for outer centers and $\lambda'_B=-1$ for
inner centers. A center carrying the root is outer. At an outer center
all unselected marks are outputs on the center side. At an inner
center the selected mark is an output there. Consequently every input
has rate $1$ and every output has rate $-1$. Some unreached real
occurrences of unselected marks of inner centers can have rate $-1$
as well.

\paragraph{Keeping a zero witness.}
It is tempting to stop here and leave all other prices unchanged.
However, consider an unreached selection at a real gate. If all its
tight partners have rate $-1$, we would lose every tight turn
switching this selection off. This would deprive its mark of a zero
witness.

Call all remaining centers \emph{dormant}, initially with derivative zero.
As long as a dormant center of derivative zero has all turn partners
of its selected real mark at rate $-1$, set its derivative to $-1$.
This gives the selected real argument rate $1$ and the other real
arguments rate $-1$. Only zero rates are changed. Each selected
consistent mark has at least one real turn by exchange with its zero
witness.

Every tight real turn now has nonpositive total rate. Indeed an
input can turn only to an output, and a positive dormant selection
has only negative partners. Center turns have rate zero. By the
partition into turns, no tight word gains relative to the current
word. Moreover each consistent selected mark keeps a real turn of
total rate zero. For an outer center its real selection was reached
as an output from an input. For an inner center its real selection
is an input. A decreasing dormant center has only negative partners
at its real selection. For a remaining dormant center there must be a
neutral partner, since the rule has stopped and no partner can have
positive rate. Thus zero witnesses persist, using the current word
itself for each zero bit.

\paragraph{How far can we move?}
Move to the first instant when a decreasing charge vanishes or a
previously nontight word becomes tight. A center starting at charge
zero can only be the new root center and its charge increases. The
step has positive length and must be finite. Indeed $U$ decreases
at rate one, since the current words stay tight, adjustments cancel
on agreements, targets have rate zero, and at the root the endpoint
with bit one has adjustment derivative $-1$. An infinite step
contradicts feasibility by~\eqref{eq:dualbound}. Expand all centers
reaching zero before the next search, using Lemma~\ref{lem:expiry}.
A center carrying the root has increasing charge. Hence the words
agree on the marks of every center to be expanded.

For clarity, the induction here uses genericity at the start of the
step. The prescribed rates preserve the current words and zero witnesses
up to the endpoint, hence also the path references of
Lemma~\ref{lem:pathflex} from the preceding open interval. These are
the hypotheses for updating the certified order in
Lemma~\ref{lem:cuts}. The simultaneous expansion uses genericity just
before the event. Inserting a zero center gives its own corrections
by the actual turns, and removal discards the corresponding last
steps in the order. The first positive motion after insertion preserves
the projected words. Thus neither the choice of rates nor the
flexibility argument presupposes genericity for a future system.

\subsection{Termination}

Two things might prevent a phase from ending. We might contract and
expand cycles indefinitely, or take an infinite sequence of price
steps of decreasing lengths. We rule out the two possibilities
separately.

\paragraph{Which centers can disappear?}
Fix a phase. For each still active center $C$ created in this phase
we maintain a separate collection $W_C$ of tight words. It has the
same target disagreements, with the same bits, as the current
collection. At $C$ all real marks are zero. Everywhere else the
wires outside the targets agree. The singleton at $C$ may be chosen
arbitrarily. Thus there is exactly one further disagreement, on the
chosen mark of $C$. At creation take the current words.

Consider a price step of length $t>0$. Evaluate the right-hand side
of~\eqref{eq:dualbound} using the real words of $W_C$ in place of
the maximizing words. At the start we obtain $U$. The targets have
zero rate, the ordinary adjustments cancel elsewhere, and each
active center other than $C$ has just one real mark set to one.
Consequently the expression has derivative $-\lambda'_C$. It cannot
exceed the bound obtained from maximizing words, which decreases at
unit speed. Hence
\[
           U-t\lambda'_C\le U-t,\qquad \lambda'_C\le 1 .
\]
We conclude that $\lambda'_C=1$ and equality holds at each real gate
throughout the step. In particular all words of $W_C$ stay tight.
No such $C$ can disappear. By Lemma~\ref{lem:expiry}, we can lift
each $W_C$ separately whenever other centers disappear.

Consider a contraction retaining $C$. Let $X'$ be the collection after
the possible preliminary change on the path to the cycle. Let $t$ be
the mark selected at $C$ in $X'$, and use this selection also in $W_C$.
Subdivide every wire at its midpoint and
keep a half-edge precisely when its occurrence differs between $X'$
and $W_C$. At every search vertex the degree is even by the component
parity. The only odd midpoints are on the single disagreeing cycle
wire in $X'$ and on $t$ in $W_C$. The latter lies off the cycle.
The two midpoints belong to the same connected component. On every
bridge, parity on one side determines whether the half-edge occurs.
Consequently off the cycle in this component the difference is exactly
the path from the midpoint of $t$ to its first cycle vertex $h$.
Other components may simply use $X'$. Hence only $h$ has an odd
number of changed cycle incidences. At a real visit this gives a
single fresh mark with bit one. At an absorbed center it gives
a single surviving mark with bit one, since exactly one off-cycle
incidence has changed there. All other new marks have bit zero.
Project $W_C$ and select the unique one at the new center. This
preserves the witness for $C$. This argument also covers a preliminary
change that moved the selection of $C$.

A center created in this phase can only be absorbed by a later
center, which is itself new. The outermost of these centers cannot
disappear by the argument above. Hence every contraction in the
phase, except a possible immediate undo at augmentation, adds a
center that stays live for the rest of the phase. Each expansion
removes at least one center already present at the beginning of the
phase. The bound of $N$ on the number of live centers therefore
proves finiteness of the structural changes.

\paragraph{How many price steps can there be?}
Between structural changes the current words stay fixed and the
reached set can only grow, since all turns used in reaching it have
rate zero. Suppose a new tight word appears without changing this
set or triggering augmentation or contraction. At the event its
difference from the current word partitions into turns, at least
one of positive total rate. A positive argument on this turn cannot
be a reached input since its partner would have to be an output.
Thus the turn involves a decreasing dormant selection and a neutral
argument or a second decreasing dormant selection.

With reachability fixed, the set of decreasing dormant centers now
strictly shrinks. Indeed every previously neutral dormant center has
a persistent neutral partner for its selected mark. That partner is
an ordinary neutral argument or belongs to a previously neutral
dormant center. Hence no first one of these centers can be added in
recomputing the rule. In the new turn of positive rate a neutral
partner therefore stays neutral, or the two formerly positive
selections prevent either from being added first. At least one choice
is lost. More explicitly, let $u$ count the arguments that have not
been reached as inputs, including the center ends of marks. Let $b$
count the decreasing dormant centers. There are at most $N$ arguments at real
gates, since each substitution replaces two arguments by one.
Each argument at a center is paired with a real argument. Thus
there are at most $2N$ arguments in all and at most $N$ centers. If two price steps follow each other without
an intervening contraction, expansion or augmentation, the first step
strictly decreases
\[
                         (N+1)u+b.
\]
Thus at most $(2N+1)(N+1)$ consecutive price steps are possible.
Indeed one more input reduces the first term by $N+1$, more
than any possible increase of $b$. With the inputs unchanged,
$b$ itself decreases. No lower bound on the step lengths is needed.

Each phase consequently ends in an augmentation. It removes two
disagreements, leaving only ordinary disagreements and positive
live charges. We eventually obtain agreement on all active wires.
By Lemma~\ref{lem:restore} the tight collection then lifts through all
live contractions to an original assignment attaining
\eqref{eq:dualbound} for the perturbed scores.

\paragraph{Removing the perturbation.}
Repeat the argument for a sequence of perturbations tending to zero.
There are only finitely many assignments. Also, each test constructed
above has nonempty support, and at most $N$ rows occur at a time.
Thus there are only finitely many possible families of rows. Pass to
a subsequence giving the same assignment $A$ and the same rows
throughout. Fix any local distributions with agreeing
wire means satisfying these rows in expectation. For every member of
the subsequence their expected perturbed score is at most the
perturbed score of $A$. Taking the limit preserves this inequality.
The rows are fixed before the distributions are chosen. Since $A$
itself is feasible, this proves Theorem~\ref{thm:dual}.\hfill$\square$

\section{Ordering the contractions and expanding a solution}\label{sec:restore}

Suppose that two cycles visit a common gate. We may have had a
choice of orientations for the first visit when we contracted the
first cycle and for the second visit when we contracted the second
cycle. Why should we still be able to make these choices in the
opposite order? This question arises even during the search, when
the charge of a center vanishes before that of a more recent center.

We distinguish three orders. The search contracts cycles in the
order in which it finds them. We shall represent the same system
by contracting cycles in order of decreasing \emph{height}. This
allows us to undo all centers of charge zero at the end of one price
step. At a single gate we shall temporarily change prices so as to
expose the children of one or more sites. This third order may have
little to do with either of the first two. The last part of the proof
shows how to make the local choices in the order required by the
global expansion.

Why does Lemma~\ref{lem:pathflex} alone not suffice? At positive
fees it lets us reverse the children of a zero mark in a tight lift,
keeping the other active bits fixed. But once we prescribe the
children of a second mark, we are fixing bits that were hidden in
that lemma. We must show that we can still make the first choice.

\subsection{The order of the contractions}

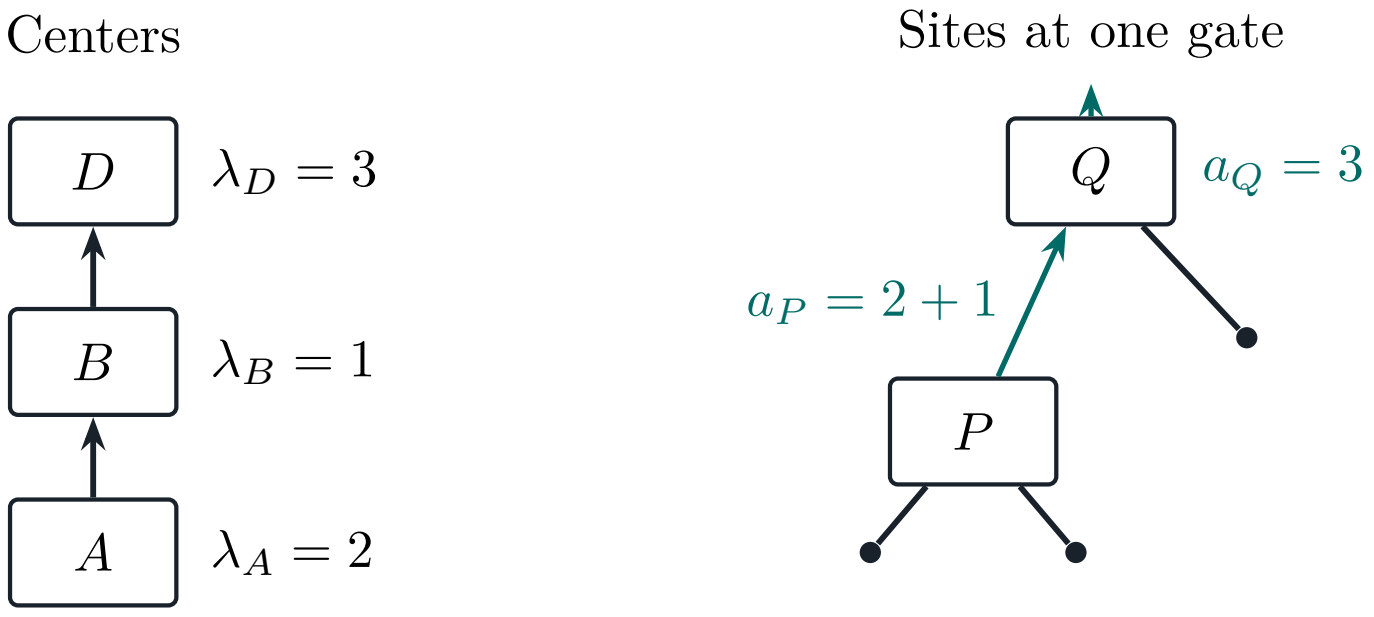
\begin{figure}[htbp]
\centering
\begin{tikzpicture}[font=\small,x=1cm,y=1cm]
 \node at (0,3.43) {Centers};
 \node at (6.6,3.43) {Sites at one gate};
 \foreach \x/\y/\a/\b in {0/0/A/2,0/1.26/B/1,0/2.52/D/3}{
   \node[boxgate] (\a) at (\x,\y) {$\a$};
   \node[anchor=west] at (.64,\y) {$\lambda_{\a}=\b$};}
 \draw[treeedge,arr] (A)--(B);
 \draw[treeedge,arr] (B)--(D);
 \node[boxgate] (P) at (5.82,.8) {$P$};
 \node[boxgate] (Q) at (6.6,2.52) {$Q$};
 \draw[spoke,arr] (P)--(Q) node[pos=.49,left=2pt,pine] {$a_P=2+1$};
 \foreach \x/\y/\a in {5.14/0/P,6.50/0/P,7.63/1.42/Q}{
   \node[pt] (v) at (\x,\y) {};
   \draw[treeedge] (v)--(\a);}
 \draw[spoke,arr] (Q)--(6.6,3.10);
 \node[anchor=west,pine] at (7.2,2.52) {$a_Q=3$};
\end{tikzpicture}
\caption{Center $B$ absorbs $A$ and passes on the mark of site $P$
unchanged. When $D$ absorbs $B$, it uses that mark as one child of
$Q$. The height of $P$ is $h_A=2+1+3=a_P+a_Q$.}
\label{fig:heights}
\end{figure}

Recall that a center that is absorbed by another center becomes its
child. We define the \emph{height} of a live center $B$ as
\[
 h_B=\lambda_B+\sum_{A\text{ a proper ancestor of } B}\lambda_A.
\]
We give a site $P$ created by $B$ the height $h_P=h_B$. There are two
forests to distinguish. In the forest of centers, the parent of $B$ is
the center absorbing $B$. In the local binary forest at a real gate,
the parent of $P$ is the site consuming its output. The mark may have
survived several absorptions before being consumed. Its total fee $a_P$
is the sum of the charges of the centers to which it belonged. Hence
\begin{equation}\label{eq:localheight}
 \sum_{Q\text{ on the path from }P\text{ to its local root}} a_Q
     = h_P.
\end{equation}
Indeed, after the mark is consumed, the remaining charges are counted
at its parent and the ancestors of its parent.
Figure~\ref{fig:heights} illustrates why the two forests need not
have the same paths.

Order the live centers by nonincreasing height. If $A$ absorbs $B$,
then $h_B-h_A=\lambda_B>0$, since we only absorb centers of positive
charge. Thus descendants precede ancestors, and centers of the same
height are incomparable.

Starting with the original instance, perform the contractions
in this order, with the same references and frozen adjustments as in the
search. Here we only form the stored tables. In particular we need no
tightness assumption on the references in the new order. We call the
system obtained after a prefix of this order a \emph{cut}. Charges and
adjustments on still active arguments at a cut are excluded from the
stored values. Two incomparable centers use disjoint wires and absorb
disjoint sets of centers. Even at a gate visited by both, taking the two
maxima in either order gives the maximum of the same adjusted score
over the same assignments. Thus the cut depends only on the set of
centers in the prefix.

\begin{lemma}\label{lem:cuts}
The contractions still in force, taken in nonincreasing order of
height, are certified. At positive ties we can choose any order.
In particular, at every cut there is no balanced integer variation
of value zero with an odd change on a wire.
\end{lemma}

\begin{proof}
Recall that a certificate at a real site is a difference of two words
just before the contraction. It has adjusted value zero, using the
adjustments frozen by this contraction, and its changes are precisely
the two reference flip signs, up to simultaneous negation. A difference
at an absorbed center is given by the two singleton choices on the cycle.
By Lemma~\ref{lem:backwards}, certification implies genericity
at each cut. Indeed, any counterexample at a cut would lift through
the prefix to a counterexample in the original system. To keep the
order certified as prices change, it suffices to reorder a block of
centers when their heights coincide. What could prevent us from doing so?
An exchange intended to certify one site might instead affect a
second site of the same height. We first rule out the resulting
interchange of two marks. We then show why a failed exchange would
give precisely such an interchange.

\paragraph{Equal heights.}
Suppose that all centers of height larger than $H$ and all centers of
height $H>0$ have been certified in one such order. Consider the cut
immediately after the block of height $H$. At this cut every fresh
mark of the block is still present, since a center consuming it would
have strictly smaller height. Let $P$ and $Q$ be two
distinct fresh marks created in this block at the same real gate.
We claim that there are no two words of equal stored value at that
gate differing only by interchanging $(0,1)$ and $(1,0)$ on $P,Q$.
If both marks belong to the same center, we can balance this difference
by the difference of the two singleton choices at the center, violating
genericity at the cut.

Suppose now that the marks belong to distinct centers. We would
like to balance the difference at the real gate by restoring the
two cycles. For either cycle separately the parity condition in
\eqref{eq:oddcorrection} is wrong. Doubling will both remove the
obstruction and yield an odd change on a restored wire.

Take twice the difference at the real gate and zero at all other
gates, including the centers. This variation has value zero and just
two disagreements, each
of absolute value two. Here a disagreement means that the
\emph{changes} at the two ends of a wire differ. We undo the whole
block in reverse order, using
the argument of Lemma~\ref{lem:backwards}. We give the details since
the variation is initially unbalanced.

At each step lift the real words by maximizing in the corresponding
fibers. At an absorbed center prescribe the changes of the surviving
marks and choose changes on the two consumed marks so that the sum is
zero. These changes are the coefficients of the singleton words of that
center. Drop the center of the step being undone. At each visit add
a multiple of the certified correction. The equations are
\eqref{eq:oddcorrection}. Modulo two the sum of their right-hand
sides is the sum of the changes at the real ends of all marks of
the center being undone, as in Lemma~\ref{lem:backwards}. This sum
is even. Indeed the center changes have sum zero and any remaining
discrepancy has absolute value two. Consequently the cycle
equations have an integral solution.

Neither exceptional mark is a surviving mark of another step in this
block. Thus each disagreement persists until the step that created its
mark is undone, at which point it disappears. The value stays zero.
The adjustments on restored wires cancel after balancing and the
adjustments at an absorbed center have a common coefficient on all
its marks. No adjustment on a still exceptional mark has been included.

Until the first exceptional step we may perform the operations on half
the variation and double the result. In fact the exceptional marks
have no part in the cycle equations of these steps. Also choose the
preliminary lift of the first exceptional step by doubling. Now precisely
one of the two exceptional marks belongs to this step. Hence the sum
of the \emph{halved} right hand sides is odd. For the actual equations
all right-hand sides are even. Reducing~\eqref{eq:oddcorrection}
modulo two gives $z_p\equiv z_q$ along each edge $pq$, so all
correction coefficients have the same parity. They must be odd,
since otherwise the halved equations would
have an integer solution. Every restored wire of this cycle consequently
has odd common change. These changes are preserved in undoing the
remaining steps of the block, since the cycles are disjoint in their
wires. The earlier argument gives integrality also at the second
exceptional step. We have obtained a balanced variation of value zero
with an odd change at the cut preceding the block, a contradiction.
This proves the claim.

\paragraph{Changing the order in a block.}
We next certify an arbitrary permutation of the block. Just before
a proposed step, consider one of its real sites $P$. The earlier
steps of the new order have already been compressed. View the current
fully adjusted local score as the stored table at this cut, with linear
terms on the exposed arguments and the bonuses $a_Q b_Q$ for sites
still to be compressed. This description follows by taking the
maximum over the hidden orientations with their outputs fixed.
Before adding the bonuses the table satisfies valuated exchange by
Lemma~\ref{lem:parity}.

Choose a maximizing lift $X$ in which $b_P$ and all its local ancestor
bits are zero, and a maximizing lift $Y$ with these bits zero and the
opposite orientation of the children of $P$. To find such lifts, start
with a zero witness at the root and apply Lemma~\ref{lem:pathflex}
successively down the path. When heights first coincide, witnesses from
the preceding open interval remain maximizing by continuity. Project both lifts to
the cut in question. Each still maximizes the score including the
remaining bonuses, since the omitted orientations were optimal within
their fibers.

Apply valuated exchange to the table before the bonuses at one child
of $P$. Suppose that the partner lies outside $P$. Let $R$ be the
first common local ancestor of the two exchanged arguments, using
a dummy root of height zero if necessary. At and above $R$ the
parities are unchanged. On the branch from $P$ up to but excluding $R$,
each output changes from zero to one in both words. By
\eqref{eq:localheight} this increases the sum of the two scores by
$2(H-h_R)>0$ in bonuses. In fact, the fees on this branch sum
to $h_P-h_R$ and $h_P=H$. On the other branch we can lose at most
the same amount. Indeed its first exposed site, if any before $R$, has
height at most $H$. An argument entering $R$ directly causes no loss.

By maximality equality has to hold. Thus the other branch starts with
a site $Q$ of height $H$ and the output of $Q$ changes from one to
zero in both words. In fact $Q$ has positive fee, and all positive
bonuses on this branch below $R$ must be lost in both words. The new
word obtained from $X$ is again maximizing. Compress the rest of the
block in both this word and $X$. The two projections differ precisely
on $P,Q$, where they interchange zero and one. They have equal stored
value. To see this, both lifts maximize in their fibers and the bonuses
left out at the end of the block change by $H-h_R$ and $-(H-h_R)$
on the two branches. All other terms left out at the cut are unchanged.
This contradicts the claim, since the cut after the whole block is
independent of its order.

Consequently the partner is the other child of $P$. No bonus changes,
and both exchanged words are maximizing. Subtracting $X$ from its
new word gives exactly the desired correction, as the linear terms on
the two children are the adjustments frozen at this step. We can do
this separately for every site, even when the cycle visits one real
gate several times.

\paragraph{Induction over the search.}
Initially the order is empty. A new contraction of charge zero appends
one step certified by the actual tight turns. Expansions at zero
remove a suffix. Both operations preserve the stored entries at the
earlier cuts. On a linear price segment, subdivide at the points where
two previously distinct heights become equal. We call such a point a
\emph{contact}. As long as the order is unchanged, every certificate continues
to work, since it uses only prices already frozen at its step. At a
positive contact use the preceding order at the contact itself and
apply the two preceding arguments. This also allows arbitrary
permutations if a tie persists and later separates. This induction
is finite. The difference of any two heights is affine on the
segment, so the two heights coincide everywhere or at most once.
Simultaneous zero
removals affect only the final suffix. Immediately before removal,
all charges in that suffix decrease to zero at unit speed. As the
disappearing centers are active, their heights are those charges.
Thus they already formed a positive tied block admitting all orders.
Keep their order from just before the endpoint. Removing the
whole suffix then leaves a certified sequence. Only the path
witnesses from the preceding interval and the actual turns at a
new contraction have been used.
This proves the lemma.
\end{proof}

\subsection{The orientation of a selected mark}

Fix any point of the search with all charges positive. It may be
the end of the search or a point just before some charges vanish.
Fix the local scores with all frozen adjustments and bonuses included
at this point. We call them the \emph{terminal scores} throughout this
appendix. To undo a suffix of the contractions in
Lemma~\ref{lem:cuts}, we proceed in reverse order.
At each center we deal with its selected fresh mark first, if it has
one, and then with the remaining fresh marks in an arbitrary fixed
order. We refer to this order of the sites as the expansion order.
A prescription at a site fixes the two child bits.

Consider the cycle about to be expanded. At the newly created center
exactly one mark is selected. If it is fresh, the two bits at that
visit differ from the reference in precisely one position. Once the
position is known, agreement fixes the next bit along the cycle.
The prescribed parity then fixes its partner, and so on around the
cycle. We first show that the position itself is forced. We
shall then show that all the induced choices are available. If the selected mark is
inherited, its old center must use that mark, so both of its cycle
bits are zero. This also fixes a pair from which to start.

\begin{lemma}\label{lem:rigidmark}
Fix a real word immediately after one contraction in the certified
order. If exactly one fresh mark of that contraction at the gate is
one, all maximizing lifts through this contraction agree on the
orientation of its children.
\end{lemma}

\begin{proof}
Subtract two such maximizing lifts in the table preceding the
contraction. The adjusted difference has value zero. At each changed
pair of output zero, the two changes have the reference flip signs up
to simultaneous negation. Cancel them with the certified correction
there. Suppose that the orientation of the selected pair changed.
Its two changes have signs $(s_1,-s_2)$ up to simultaneous negation,
where $s_1,s_2$ are the reference flip signs. Express each incidence
change in units of its reference flip sign. The two units at each
zero site can be chosen equal by a correction. The two units at the
selected site are opposite. Across an agreeing wire we need equal
units and across a disagreeing wire we need opposite units. Going
around the cycle from the selected site we can therefore balance
every wire by one signed copy of each other correction. There are
two sign reversals, at the selected site and at the disagreeing
wire. Thus we obtain a balanced
integer variation with odd changes on the cycle. All the corrections
have adjusted value zero. The internal adjustments now cancel and
the exterior changes are zero. This contradicts Lemma~\ref{lem:cuts}
at the preceding cut.
\end{proof}

Two maximizing terminal lifts that agree on their active arguments and
on all prescriptions of preceding centers project to the same word just
after the contraction currently being expanded. Indeed its outputs
are active arguments, prescribed children of earlier sites in the
expansion order, or inherited marks with unchanged values. Both lifts
maximize in this fiber, as every term still to be added to the stored
score is determined by the projected word. Thus Lemma~\ref{lem:rigidmark}
applies at a selected site whenever the prescriptions made so far
give at most one selected fresh mark at this gate in the current step.

\subsection{Exposing the children of a local root}

It remains to show that we can prescribe either orientation at a
zero site while keeping the preceding prescriptions. We first give a
local argument for one real gate. The following price changes concern
only this gate and do not enter the search.

At a given stage of this local argument the remaining sites form a
binary forest with positive fees. We
call the outputs of its roots and the ordinary arguments outside the
forest the \emph{exterior}. Assume that each root has a maximizing
lift with its output zero and that path flexibility holds. Fix a
maximizing lift $X$. These conditions hold initially for the terminal
score. The projected exterior table satisfies valuated exchange
by Lemma~\ref{lem:parity}.

Why change prices on the exterior? Every lift of the same exterior
word gains the same amount, so the same lifts maximize for that
word. Once a root fee reaches zero, we can expose the two children
without changing the score of any lift.

\begin{lemma}\label{lem:localexpose}
If the forest is nonempty, we can change only the linear prices on
the exterior, keeping $X$ maximizing and all fees nonnegative, until
some root fees vanish. At most one of the vanishing roots has output
zero in $X$. If there is such a root, a maximizing lift of the same
exterior with the opposite child orientation there also exists at the
endpoint. Deleting all roots of fee zero exposes their children and
leaves the remaining forest with zero witnesses and path flexibility.
\end{lemma}

\begin{proof}
Draw the tight turns at the projection of $X$. A root is selected if
its bit in $X$ is one. Each selected root has a tight partner by
exchange with its zero witness. For each argument let its rate be the
derivative of the price gain from flipping that bit of $X$. Thus a
root of bit zero has rate equal to its fee derivative, and a selected
root has rate equal to the negative of its fee derivative. Ordinary
prices are unrestricted.

If some root is unselected, choose one such root $u$ and give it
rate $-1$. Otherwise choose any root $u$, give it rate $+1$ and give
all its tight partners rate $-1$. In either case give rate $+1$
to every remaining selected root all of whose tight partners have
rate $-1$, and rate zero to all other arguments.

Every tight turn has nonpositive total rate. In the second case each
selected root of negative rate has the positive partner $u$. In both
cases every selected root of positive rate has a negative partner,
and a selected root of rate zero has a neutral partner, since it has
no positive partner. Thus every selected root retains a tight turn
switching it off. A difference from $X$ to any other maximizing word
is a disjoint union of turns individually tight from $X$. Consequently
$X$ stays maximizing for a positive interval. Move until a fee
vanishes or a word of smaller score first ties. All required zero
witnesses persist up to this event.

If no fee vanishes, recompute the rates with the same $u$. In the
second case the set of tight partners of $u$ can only grow, since the
turns to all its partners have rate zero. In the first case the set
of negative arguments is fixed. While the negative set stays fixed,
the set of additional positive roots can only shrink. Indeed each
neutral selected root retains a neutral partner outside the negative
set. At a new tie the newly maximizing word had positive rate relative
to $X$. Decomposing its difference into tight turns at the event
gives a turn of positive rate. Hence either $u$ acquires a new partner
in the second case, or an additional positive root acquires a partner
outside the negative set and loses its positive rate. Indeed, a turn
of positive rate must join a positive argument to a nonnegative one. There can be
only finitely many such events. The fee of $u$ decreases at unit
speed, and no other unselected root can lose its fee.

The path argument of Lemma~\ref{lem:pathflex} applies throughout this
local motion. More explicitly, on a positive interval we obtain
maximizing witnesses with all outputs on a prescribed path zero and
both orientations at its bottom by descending from a zero root
witness. At a change of maximizers both witnesses remain tight by
continuity. For a new maximizer with bottom output zero, exchange
against the witness of opposite orientation in the table with the
path bonuses removed. A partner outside the bottom pair would gain
strictly at that pair and could not lose any ancestor bonus in sum.
Thus both orientations are possible at this maximizer as well.
There are only finitely many crossings of local scores on a linear
segment.

At the first zero fee, use path flexibility for $X$ just before the
event at the vanishing unselected root, if present. Its opposite
orientation with the same exterior persists at the endpoint. Deleting
the zero fees does not change any fully lifted score. Surviving roots
retain their zero witnesses. A newly exposed root has one as well,
since its former parent had a zero witness permitting both child
orientations. On each remaining path the old witnesses still give
zero on that path and allow both bottom orientations, possibly at
different newly exposed exterior assignments. The same strict exchange
against the opposite witness proves path flexibility with the new
exterior fixed.
\end{proof}

\subsection{Preserving earlier choices}

Apply Lemma~\ref{lem:localexpose} any number of times at one gate,
starting with its terminal score. The sites removed in these local
operations need not form a prefix of the expansion order. Nevertheless
the current exterior determines every previous exterior, since it
determines the children and hence the output of every removed site.
Thus on a fixed current exterior the current and terminal scores differ
by a constant. Similarly, during any one operation, fixing the old
exterior makes every price change constant on its lifts.

\begin{lemma}\label{lem:freezero}
Let $X$ maximize both the current and the terminal score. Let $P$ be
a remaining site with output zero in $X$. Suppose that up to and
including the step of $P$ in the expansion order at most one fresh
output per step is selected at this gate in $X$. There is a lift
maximizing both scores with the same current exterior, the same
prescriptions as $X$ at all sites preceding $P$, and the opposite
child orientation at $P$.
\end{lemma}

\begin{proof}
The important point in this induction is that we may have to use it
several times, with different targets, on the same smaller forest.

We induct on the number of remaining sites. Each application of
the induction hypothesis keeps the exterior of the smaller forest
fixed. This will protect the choice at $P$ when we restore earlier
choices. With no sites the claim is vacuous. Apply Lemma~\ref{lem:localexpose} to $X$. If $P$ remains,
apply induction to the smaller forest and the same $X$. Preserving the
new exterior preserves the old one and gives maximality also for the
score before the operation.

Otherwise $P$ is the only removed root of bit zero in this operation.
Let $Y$ be the opposite lift given by Lemma~\ref{lem:localexpose}.
It has the old exterior of $X$ and maximizes both scores, since all
price changes up to the endpoint are constant on that exterior.
We restore the prescriptions preceding $P$ in their expansion order
at this gate, keeping the new exterior of $Y$ fixed. In particular
the opposite orientation at $P$ will be preserved.

When we reach a site $R$, all earlier prescriptions agree with $X$.
In particular the outputs of the entire step of $R$ agree with $X$,
since their ancestors were processed in earlier steps. If the output
of $R$ is one, its child bits already agree by
Lemma~\ref{lem:rigidmark}, applied to the two terminal maximizers.
This includes the other roots removed together with $P$. If the
output is zero and $R$ had been removed before this operation, its
children are determined by the old exterior and already agree.
In the remaining case $R$ is still present in the smaller forest.
If its children disagree with $X$, apply induction with the current
$Y$ and target $R$. The hypothesis of at most one selected fresh
output per step holds through the step of $R$, since all outputs
through this step agree with those of $X$. The new lift
keeps the new exterior and the prescriptions already restored. At a
fixed parity there are just two orientations, so reversing the
children gives the desired agreement.

At the end we have kept the old exterior and obtained the required
prescriptions. Since the score difference for this operation is
constant on that exterior, the resulting lift also maximizes the
score before the operation. This proves the lemma.
\end{proof}

\subsection{Expanding a suffix}

\begin{lemma}\label{lem:restore}
Suppose all charges are positive. Choose a suffix in the certified
order and a collection of tight words agreeing on the marks of every
active center in the suffix. We can undo this suffix, restoring
agreement on its hidden wires, retaining every other exposed bit and
keeping the lifted words maximizing for the terminal scores. If we
undo all contractions starting from a consistent collection, the
resulting assignment attains the dual bound.
\end{lemma}

\begin{proof}
Expand the centers in the specified order. At each step the center
to be expanded has exactly one selected mark, agreed on at both ends.
This holds by hypothesis for centers initially active and will follow
from the construction for the centers that we expose.
If the selected mark is fresh, prescribe
its child orientation from any maximizing terminal lift at its real
gate compatible with all the earlier prescriptions. If the selected
mark is inherited, the corresponding absorbed center must have both
consumed marks zero. At each other absorbed center we may select
either consumed mark, since its surviving marks are all zero.

Thus at one visit the pair is fixed and differs in an odd
number of positions from the reference. At all other visits the
number of changes is even and both orientations are available.
For a real site this follows from Lemma~\ref{lem:freezero}, applied
to the terminal score before any auxiliary local operations. We first
compute the desired orientations without choosing the lifts. Propagate
agreements around the cycle starting at the fixed pair.
The last agreement follows since the reference had
one disagreement and just one visit changes an odd number of bits.
Impose the resulting zero orientations in the specified order,
again using Lemma~\ref{lem:freezero} at each real gate.
Its hypothesis holds because each center already processed,
including the current one, has just one selected mark in all. The gate
retains a maximizing terminal lift compatible with all prescriptions,
including when it is visited several times.

Every restored center now has its required singleton choice.
Continuing until the suffix has been undone proves the first assertion.
For the whole sequence and a consistent initial collection, we obtain
a consistent assignment maximizing every adjusted local score and
meeting every live parity row with equality. Thus its perturbed
score equals the dual upper bound.
\end{proof}

\begin{proof}[Proof of Lemma~\ref{lem:expiry}]
Take a point sufficiently close to the endpoint, on the last open
interval of the price change. Every vanishing charge decreases at
unit speed. The corresponding centers are active, since absorbed
centers have frozen positive charges. Their heights are equal to
their charges. Every other height is bounded away from zero near
the endpoint. Thus the centers to be expanded form a suffix in
Lemma~\ref{lem:cuts}.

Apply Lemma~\ref{lem:restore} at the chosen point. The fully lifted
scores are affine along the price change. By choosing the point
after the last crossing of any two such scores, the maximizing
lifts we have obtained remain maximizing at the endpoint. There
the charges of the suffix are zero. Deleting these charges leaves
the fully lifted scores unchanged. In particular the exposed words
are tight in the expanded system, including the restored singleton
choices of the formerly absorbed centers.

Finally consider a mark in the expanded system. If it was already
exposed, lift a zero witness by maximization. For a mark exposed by
splitting a fresh pair, start with a zero witness for the pair
on the last open interval. By Lemma~\ref{lem:pathflex} either
orientation is available, so we can obtain zero on either prescribed
child. The resulting lift stays maximizing at the endpoint. These
witnesses are local and may be chosen separately for each mark.
\end{proof}
\clearpage
\section{Encoding lengths and formal verification}\label{sec:formal}

\subsection{The reduction to rational linear programming}\label{sec:lpcost}

There are two costs to bound. We have to construct the linear
programs and recover the new matching, and we have to solve the
linear programs. A bound on the number and size of the requests
alone would leave the first cost open.

We use explicit vertex, edge and weight tables. Write $w_e=p_e/q_e$ in lowest terms with $q_e>0$.
Let $\ell(a)$ be the binary length of a nonnegative integer $a$,
where $\ell(0)=1$. Set
\[
 B=\sum_{e\in E}\bigl(1+\ell(|p_e|)+\ell(q_e)\bigr),\qquad
 N=n+m+B+1,\qquad A=4\cdot3^8(m+1)^4,\qquad D=(nA+1)^k .
\]
Here $B$ refers to the original weights, also when we seek a
$2$-factor. For the following cost bounds we take $k=462$.

\paragraph{Constructing the matrix.}
An answer has two lists of at most two edges, two slack bits and
eight signs. This gives the bound $A$, using an extra symbol to pad
the lists. Order all vertex-answer pairs. A record is a sublist of
length at most $k$. Padding with an extra symbol gives at most $D$
records. For each length $j\le k$ generate the sublists by deciding
whether to take the first pair and recursing on the remaining pairs.
Stop when $j$ pairs have been chosen or the list is exhausted.
For a list of length $s$ the number of leaves for length $j$ is
at most $\sum_{i=0}^j\binom{s}{i}$, by recording the set of chosen
positions. Thus at most $2(k+1)D$ recursion nodes suffice in all,
including unsuccessful branches. Indeed, the recursion tree
for each length has two children at every internal node and at most
$D$ leaves.

We use at most $D$ auxiliary variables and $(2+2n)D+2m$ inequalities
for the lift. The two rows per record allow us to impose
nonnegativity and to discard an illegal record. Each extension by
a vertex and each equation for an original edge uses two rows.
There are at most $m+n$ elementary inequalities, two rows for
normalization, two for fixing the objective and at most $2m$ for
fixing coordinates. We leave variables unrestricted and impose all
bounds by rows. Each row of the lift uses at most $A+1$ signed
contributions, with integer partial sums of magnitude at most $A+1$.

In the indexed matrix we also allow a marginal equation at an
already queried vertex. Adding a pair already in the record gives
the record itself. Adding a conflicting answer gives a record whose mass
is constrained to be zero. At most $k-1$ existing pairs can give the same record in
such a row, so all coefficients have absolute value at most $k$.

For test~\textup{(iii)} list all visible triangles and reject an
edge with more than two tips. From each triangle we can find its
component or detect more than thirteen vertices in $38$ rounds
of adding neighbors. Indeed, along a shortest path of triangles
each triangle after the first contributes two new edges, since
nonconsecutive triangles share no edge. A path of length $38$
therefore uses $3+2\cdot38=79>\binom{13}{2}$ edges. For
test~\textup{(iv)} we sum the reported signs on the completed
components. Even with linear scans of the lists, all four tests
take polynomial time.

\paragraph{Calling the LP algorithm.}
Put $T=0$ if $m=0$ and use the bound of
Lemma~\ref{lem:iterations} otherwise. Each of the two optimization
algorithms makes at most $(m+1)T$ requests, including unsuccessful
tests. We first count an optimization as one request.
In the formalization of this reduction a bit specifies the type of request.
The two dimensions are in unary and the matrix, right hand side and
objective are given in full. For each rational we encode its sign, the absolute value of
its numerator and its positive denominator. In each integer we
write the bits starting with the least significant bit, prefix each
bit by a one and terminate the encoding with a zero. The reply to a feasibility
test is a bit. The reply to a maximization request specifies
infeasibility or gives the exact maximum. By~\eqref{eq:section}
the unbounded case cannot arise.

For this encoding the formal bounds for one entire run are
\begin{align*}
 \text{bits sent} &\ \le\
 L=144(11+\lfloor\log_2 k\rfloor)\,26244^{2k} N^{10k+6},\\
 \text{bits received} &\ \le\ 40N^4 .
\end{align*}
The large exponent in the first bound comes from writing out a dense
matrix. Its two dimensions each involve $(nA+1)^k$, where $A$ has
degree four in $m$. The small reply bound is possible because we
ask for the value alone. A finite answer is the weight of a signed
difference divided by a Hamming distance. The product $\prod_e q_e$
has at most $B+1$ bits and also clears the denominators of the
bonus used for factors. All intermediate sums can therefore be formed with this
common denominator. Dividing by the number of changed edges adds
at most $\ell(m)$ bits to the denominator. The numerator has
polynomial length as well, since we add at most $m$ terms of
polynomial length. Reduction to lowest terms takes polynomial time.

Once we know the optimal ratio, each feasibility test adds a single
coordinate equation to the ones retained so far. We record the
accepted equations in a bit vector and flip precisely the remaining
coordinates of the current matching. The exponent $4626$ in the
bound on $L$ concerns the total length of the requests. We next
account for the time to solve the systems as well.

\subsection{Rational optimization and strong separation}\label{sec:machine}

We use the same search twice. In the optimization algorithm the
rows to be tested are given explicitly. For separation there can
be exponentially many rows, but a single optimization tells us
whether a proposed vector violates any of them.

\paragraph{Finding the best ratio.}
Write $a_e/b_e$ for the weight used by the algorithm, including
the bonus for factors, with $b_e>0$. Put $H=m!\prod_e b_e$.
By~\eqref{eq:section}, whenever the section is nonempty its maximum
$\rho$ satisfies
\[
             H\rho\in\mathbb Z,\qquad
             H\rho\le H\sum_e |a_e/b_e| .
\]
Indeed, the product clears the denominators of the gain and the
number of changed edges divides $m!$. We test positive integers
$j$ up to the displayed bound by adding the inequality
$w\cdot y\ge j/H$ to the section, with $w_e=a_e/b_e$.
If the bound is zero or $j=1$ fails, the current matching is optimal, including the case
of an empty section. Otherwise binary search gives the largest
feasible $j$, and $j/H=\rho$. All bounds have polynomial binary
length. This implements Lemma~\ref{lem:recover} using feasibility
tests alone.

\paragraph{From weak to strict inequalities.}
Clear denominators in each row, obtaining $Fx\le g$ with integer
data and unrestricted variables. We will use the elementary fact
that a feasible system of rational inequalities has a rational
solution of polynomial encoding length~\cite[Chapter~10]{Schrijver}.
For example, split free variables, introduce slacks and take a
basic feasible solution. Determinant expansion bounds the numerators
and a common denominator in terms of the dimensions and the largest
absolute entry after clearing denominators.

Choose a positive integer $C$ such that if $Fx\le g$ is infeasible
there is an integer Farkas certificate
\[
     u\ge0,\quad u^\top F=0,\quad u^\top g\le-1,\quad
     \sum_i u_i<C .
\]
We can compute such a bound in advance. Apply the preceding
argument to the first three conditions and clear the common
denominator. For $r$ rows of $F$ and entries of $(F,g)$ bounded
in absolute value by $B_0$, the certificate can be chosen with
each entry at most $r!(B_0+1)^r$, by taking a basic solution with
$u^\top g=-1$. Thus $C$ has polynomial binary length.

We ask for $p,t$ satisfying
\[
                 t>0,\qquad CFp<(Cg+\mathbf1)t .
\]
A solution of $Fx\le g$ gives $p=x$, $t=1$. Conversely, in the
infeasible case multiplication by $u^\top$ would give
$0<(C u^\top g+\sum_i u_i)t<0$. This reduction works also for
unbounded systems and for systems with empty interior.

\paragraph{Separating a point.}
Let $\mathcal X$ be the family of feasible incidence vectors for
the chosen problem. If it is empty, the inequality $0\le-1$ separates
every point. Otherwise, given $x\in\mathbb Q^m$, let $D$ be the product
of its coordinate denominators. By strict separation,
$x\notin\conv\mathcal X$ if and only if there is a vector $p$ with
\[
                D(x-X)^\top p>0\qquad(X\in\mathcal X).
\]
To test $p$, maximize $p^\top X$ over $\mathcal X$. A maximizer
$X_0$ gives either a failed row or the desired inequality
$p^\top z\le p^\top X_0$. We will test only integral $p$.

If there is a separator, one exists with integer coefficients
$|p_i|\le m!$. Indeed, fix a maximizer $X_0$ for any strict
separator. Maximize $(x-X_0)^\top p$ subject to
$\|p\|_\infty\le1$ and $(X_0-X)^\top p\ge0$ for all $X\in\mathcal X$.
The optimum is positive by scaling. At an optimal vertex, Cramer's
rule followed by clearing the determinant gives the claimed bound,
since every entry of the tight system, including the right hand
side, belongs to $\{-1,0,1\}$. This argument also applies to a
lower-dimensional hull.

\paragraph{Searching for a strict solution.}
For completeness we give the rescaling argument used in the
formalization. For background on rescaling see Chubanov~\cite{Chubanov}.
In dimension $r>0$ we want $a^\top p>0$ for every integer row $a$, written
as a column. A query either succeeds or returns a row with
$a^\top p\le0$. In dimension zero it suffices to query the empty
vector. In either application we know a bound $H$ such that, if
the system is feasible, there are solutions
\[
                      z,\ z+e_1,\ldots,z+e_r
\]
of maximum norm at most $H$. For the explicit system, scaling lets us replace
$a^\top p>0$ by $a^\top p\ge1$ for all rows, since there are only
finitely many. The small solution bound gives an integral solution $p$.
For separation we have just obtained one. Multiply $p$ by an
integer exceeding the absolute values of all row entries. The
resulting $z$ has the required perturbations since $a^\top p\ge1$.
We may take $H=2^h r!+1$ for an integer $h\ge0$ polynomial in the
input length. For example, take $h$ to be the binary length of
the product of the multiplier and the bound on $\|p\|_\infty$.
For separation the multiplier $1+D(1+\|x\|_\infty)$ suffices.

Set
\[
 \nu=64r^2\bigl(r^2+(h+r^2+3)r+1\bigr),\quad
 K=8r\nu,\quad B=64r^2\nu,\quad D=BK^2 .
\]
Start with $A=I$ and $y=0$. Query $p=A^\top y$. A zero row certifies infeasibility.
If a nonzero row $a$ fails,
put $u=Aa$ and make the updates
\[
 v=\left\lfloor K u/\|u\|_\infty\right\rfloor,\qquad
 A\gets(DI-vv^\top)A,\qquad y\gets y+v ,
\]
rounding down coordinatewise.
After $\nu^2$ failures declare the system infeasible. Each update
uses polynomially many bit operations, since $\|v\|_\infty\le K$
and the largest absolute matrix entry grows by a factor at most
$D+rK^2$ per step. In particular every price vector passed to the
graph optimizer has polynomial encoding length.

Why do $\nu^2$ failures suffice? Suppose there is a strict solution.
Since $D>rK^2$, every update is nonsingular and $\|v\|_\infty=K$.
After $t\le\nu^2$ failures,
\[
           \|y\|_2^2\le 2trK^2,\qquad \|y\|_1\le 2r\nu K .
\]
Indeed, $y^\top u\le0$, so $y^\top v\le\|y\|_1$ by rounding.
The increase in squared norm is at most $4r\nu K+rK^2\le2rK^2$,
proving both bounds by induction and Cauchy--Schwarz.

Consider the inverse change of coordinates $U=D^t A^{-\top}$.
For any of the $r+1$ solutions above, write $w$ for its image under
$U$. Then $w^\top u>0$. With primes denoting the next step we have
\[
 w'=w+\frac{w^\top v}{D-\|v\|_2^2}v,\qquad
 (w')^\top y'-w^\top y
       =\frac{D+y^\top v}{D-\|v\|_2^2}\,w^\top v .
\]
The fraction in the second identity lies between $1/2$ and $2$,
since $|y^\top v|\le 2r\nu K^2$ and $\|v\|_2^2\le rK^2$.
As long as $\|w\|_\infty\le2H$, rounding gives $w^\top v\ge-2rH$.
Hence
\[
              |w^\top v|\le 2\bigl((w')^\top y'-w^\top y\bigr)+10rH .
\]
If $t$ is the first step at which $W=\|w_t\|_\infty>2H$, summing
these inequalities for the preceding updates gives
\[
 W\le H+\frac{2K}{D}\bigl(4r\nu K W+10rH\nu^2\bigr)
    \le H+\frac W8+\frac H{16},
\]
a contradiction. The images of $z+e_j$ and $z$ differ by column
$j$ of $U$. Thus every entry of $U$ is bounded by $4H$.

On the other hand, each update multiplies $\det U$ by
$D/(D-\|v\|_2^2)\ge1+1/B$. After $\nu^2$ failures we obtain
\[
  \det U\ge(1+1/B)^{\nu^2}\ge 2^{\nu^2/B}
          >r!(4H)^r\ge\det U ,
\]
where we used $r!\le2^{r^2}$ and $4H\le2^{h+r^2+3}$.
This proves termination. For explicit systems the query scans the
rows. Thus the optimizer uses no separation algorithm for the graph
polytope, and we may use the optimizer to answer the separation queries.

\paragraph{Input and output.}
A bit selects the matching or the factor problem. The machine reads
the vertex count, the ordered list of pairs of endpoints and the
rational entries in edge order. Vertex counts and labels are in unary,
and signed numerators and positive denominators are in binary.
With $N$ as in Appendix~\ref{sec:lpcost}, the input length is between
$2N+1$ and $3N^2$. The output gives the incidence vector, preceded
in the factor case by a success bit. A single zero reports factor
infeasibility. The separation machine reads a query point in place of
the weights. Its output is empty for membership and otherwise encodes
the integer right hand side followed by the coefficients of the cut.
Both machines have polynomial time and space bounds on every input
string. The output specifications apply to valid encodings.

\subsection{How to optimize with real weights}\label{sec:real}

The number of augmentations in Lemma~\ref{lem:iterations} is
independent of the weights. The binary search for the best ratio,
however, uses their denominators. We avoid this dependence by
changing the objective before running the graph algorithm.

For rational weights the weight reduction of Frank and
Tardos~\cite{FT} can be used to preserve all comparisons between
subsets of edges. Here we only need to preserve the set of
maximizers of the given problem. The following argument uses integer
optimization to do this for real weights.

\begin{proposition}\label{prop:prices}
Let $X\subseteq\{0,1\}^m$ be nonempty and suppose we can maximize
integer objectives over $X$. Given $w\in\mathbb R^m$, we can find
$b\in\mathbb Z^m$ with
\[
           \operatorname*{arg\,max}_{x\in X} b^\top x
          =\operatorname*{arg\,max}_{x\in X} w^\top x .
\]
We use $O(1+m^3)$ integer optimizations with $O((m+1)^4)$ bits
per coefficient. The number of additional bit operations and the
number of exact additions, subtractions and comparisons with zero
on the real inputs are polynomial in $m$.
\end{proposition}

\begin{proof}
Rounding alone may introduce ties. For example, on $\{0,1\}^2$
rounding the second weight of $(1,-\varepsilon)$ to zero makes
$(1,1)$ as good as $(1,0)$ for any $\varepsilon>0$. We use the
rounded weights to find a face containing all optima. On this face
we can express the exact objective differences using fewer coordinates.

The case $m=0$ is immediate. For $m\ge1$ put $D=m!$,
$C=2^{(m+2)^2}$ and
\[
  T_i=C^{6i+1},\qquad B_i=C^4 T_i,\qquad
  L=C^3 T_m,\qquad R=C^6 T_m,\qquad S=mR+1 .
\]
We maintain an integer vector $b$ such that
$F=\operatorname*{arg\,max}_{x\in X}b^\top x$ contains every
maximizer of $w$. For integral $r$ with $\|r\|_\infty\le R$ we can
maximize $r$ on $F$ by maximizing $Sb+r$ on $X$. Indeed, a loss
of one unit in the first objective outweighs any gain of at most
$mR$ in the second.

We also maintain a vector $c$ supported on $J\subseteq\{1,\ldots,m\}$
such that for some $\lambda>0$,
\[
              c^\top(x-y)=\lambda w^\top(x-y)\qquad(x,y\in F).
\]
Initially $b=0$, $c=w$ and $J=\{1,\ldots,m\}$. If $c=0$ we return
$b$, since then every member of $F$ is optimal.

\paragraph{Rounding the weights.}
Let $H=\|c\|_\infty>0$. Round each coordinate of $Lc/H$ towards
zero, obtaining $p$ with $\|p\|_\infty=L$ and $\|Lc-Hp\|_\infty<H$.
Choose $x_0$ maximizing $p$ on $F$ and write $g(x)=p^\top(x_0-x)$.
For every maximizer $x$ of $w$ we have $c^\top(x-x_0)\ge0$, so
\[
             0\le Hg(x)\le (Lc-Hp)^\top(x-x_0)\le mH .
\]
Thus we can discard any point of rounded loss greater than $m$.

\paragraph{Finding the directions of small loss.}
Start with the identity matrix $N$ of order $m$. We replace rows
indexed by a set $I\subseteq J$, initially empty, by differences
$(y-x_0)^\top$ with $y\in F$. After $i=|I|$ replacements we require
$N$ to be nonsingular and $|N_k p|\le T_i$ for each replaced row $N_k$.

Write $\Delta=|\det N|$, $\epsilon=\operatorname{sign}(\det N)$
and let $v_j$ be column $j$ of the adjugate of $N$. By determinant
expansion $\Delta,\|v_j\|_\infty\le D$. Define
$Pz=\epsilon\sum_{k\in I}v_k(N_k z)$. For every $z$ supported on
$J$ the identity $\operatorname{adj}(N)N=(\det N)\mathrm{Id}$ gives
\begin{equation}\label{eq:face}
               \Delta z-Pz=\epsilon\sum_{j\in J\setminus I}z_jv_j .
\end{equation}
In particular $I$ is a proper subset of $J$. Otherwise
$\Delta p=Pp$, whereas $\|Pp\|_\infty\le mDT_i<L$.

For each $j\in J\setminus I$ maximize $p+B_i v_j$ and $p-B_i v_j$
on $F$. Both objectives have maximum norm at most $L+B_iD\le R$.
If a point $y$ beats $x_0$ in one of these tests, then
\[
        0\le g(y)<B_i|(y-x_0)^\top v_j|\le B_i mD\le T_{i+1}.
\]
Replace row $j$ of $N$ by $(y-x_0)^\top$, add $j$ to $I$ and
restart the tests. The new determinant is $(y-x_0)^\top v_j\ne0$
by expansion along row $j$, and the bound on the new row follows
from the displayed inequality.

\paragraph{Restricting the objective.}
When no test succeeds, every $x\in F$ satisfies
$g(x)\ge B_i|v_j^\top(x-x_0)|$ for all $j\in J\setminus I$.
Put
\[
 F'=\{x\in F:v_j^\top(x-x_0)=0\text{ for all }j\in J\setminus I\}.
\]
By integrality $g(x)\ge B_i>m$ on $F\setminus F'$, so every true
optimum lies in $F'$. To expose just $F'$ use $h=\Delta p-Pp$.
Equation~\eqref{eq:face} gives $h^\top(x-x_0)=0$ on $F'$. Elsewhere
in $F$ we have
\[
              h^\top(x-x_0)\le -B_i+m^2DT_i<0 .
\]
Since $\|h\|_\infty\le DL+mDT_i\le R$, replacing $b$ by $Sb+h$
makes $F'$ precisely the set of maximizers of $b$ in $X$.

For $\ell\notin I$ the row $N_\ell$ is a unit vector. Hence
$N\operatorname{adj}(N)=(\det N)\mathrm{Id}$ gives $(v_k)_\ell=0$
for $k\in I$. Thus $Pc$ is supported on $I$, and by~\eqref{eq:face},
\[
        (Pc)^\top(x-y)=\Delta c^\top(x-y)\qquad(x,y\in F').
\]
We replace $c$ by $Pc$ and $J$ by $I$. This preserves both
requirements and strictly decreases $|J|$, even if $F'=F$.
After at most $m$ passes we return the desired objective.

\paragraph{Operation count.}
In each pass we find $x_0$ once and perform at most $m$ rounds
of at most $2m$ tests. We compute the minors by exact elimination.
They have polynomial binary length since all entries of $N$ are
$0$, $1$ or $-1$. Write $c=Uw$, starting with $U=\mathrm{Id}$.
Updating $U$ to $PU$ increases the largest absolute entry by a
factor of at most $m^2D$. The updates of $b$ and all integer
queries have magnitude at most $S\|b\|_\infty+R$ per coordinate.
Consequently after $t$ passes the entries of $U$ and $b$ are
bounded by $(C^2R)^t$. This takes $O((m+1)^4)$ bits per entry,
also allowing for the next query and the partial sums in the updates.

To round coordinate $j$ we find the largest integer $a\in[0,L]$
with $aH\le L|c_j|$ by binary search. Finding $H$, choosing the signs
and performing these comparisons only require sign tests of integer
linear forms in $w$. Their coefficients have $O((m+1)^4)$ bits by
the bound on $U$. Evaluate each form by doubling and adding or
subtracting input weights according to the binary digits of its
coefficients. This proves the claimed operation bounds. For rational
$w$ the product of the input denominators is a common denominator
throughout these evaluations. The coefficient bounds therefore give
polynomial encoding length for every intermediate value.
\end{proof}

\subsection{Correspondence with the Lean proof}\label{sec:lean}

The \href{\PalomarURL}{Palomar record} for the formalization~\cite{Lean}
identifies the exact sources. The statements are collected in
\leanfile{Challenge}{Challenge.lean}. The proofs are imported by
\leanfile{StrongFace}{StrongFace.lean}. Vertices and edges are numbered.
Each edge is listed with its smaller endpoint first and no pair of
endpoints occurs twice. An edge set is a Boolean vector.

\paragraph{The cone.}
In \leanfile{Solution}{Solution.lean} the theorem
\texttt{exact\_real\_incumbent\_cone} proves Theorem~\ref{thm:main}
for every $k\ge462$, with one matrix for the rational and real cones.
The rational theorem \texttt{exact\_bounded\_incumbent\_cone}
includes explicit size bounds. With $s=n+m+1$ the lift has at most
$26244^k s^{5k}$ auxiliary variables and $4\cdot26244^k s^{5k+1}$
rows in addition to the at most $m+n$ elementary inequalities.
The four tests are given in \leanfile{TriangleFree/StarSystem}{StarSystem.lean}.
The construction allows eight sign positions per answer. We can
fill unused positions with zeros or sum over their labels without
changing the edge marginals.

The proof in Lean first establishes equality over $\mathbb Q$.
To pass to $\mathbb R$, consider a real solution of a rational
homogeneous system. Track the slacks and the edge coordinates,
reversing the sign of each negative coordinate. Replace a basis
of the rational span of all coordinates by sufficiently close
rationals and extend linearly over $\mathbb Q$. This keeps zero
slacks and coordinates zero and preserves the signs of the others.
Subtract from the real solution the largest multiple of the
rational solution that keeps the tracked quantities nonnegative.
As long as some edge coordinate is nonzero, this multiple is the
minimum ratio of a positive quantity to its rational image. At
least one additional quantity vanishes. Iteration expresses the
projection as a nonnegative real combination of projections of
rational solutions. Apply this argument to both systems in
Theorem~\ref{thm:main}. See
\leanfile{Solution/ScalarExtension}{ScalarExtension.lean}.

\paragraph{Optimization and separation.}
The theorem \leanfile{Solution}{exact\_optimization\_with\_lp\_programs}
gives the bounds of Appendix~\ref{sec:lpcost}. The two machine
theorems in the same file,
\texttt{exact\_optimization\_on\_turing\_machine} and
\texttt{strong\_separation\_on\_turing\_machine}, verify the algorithms
of Appendix~\ref{sec:machine}, including construction of the
matrices, solution of the systems and recovery of the output.
The library \leanfile{RationalLP/Machine}{RationalLP} gives a separate
machine for rational linear feasibility. Both applications of
rescaling use \leanfile{RationalLP/RankProgress}{RankProgress.lean}.
We use the multitape machine model of CSLib and the binary arithmetic
and bounds on solutions and Farkas certificates of CSLib
Frontier~\cite{CSLib}.

\paragraph{Real weights.}
In the namespace \texttt{StrongFace},
\leanfile{StrongFace/FaceMain}{binary\_reduction} proves the equality
of maximizer sets in Proposition~\ref{prop:prices}.
The theorem \leanfile{StrongFace/RealOptimization}{real\_optimization}
applies the reduction to both graph problems.
The formalization bounds the operations of the program on finite
arrays, the instructions of a two-register program for each sign
test and the time and space of the bit machine on each integer
optimization request. See
\leanfile{StrongFace/FaceStrong}{metered\_graph\_optimization} and,
for the register lengths on rational input,
\leanfile{StrongFace/FaceStrong}{clipped\_registers}.
The estimates in Appendix~\ref{sec:real} account for the bit cost of
the intermediate integer operations. The
\href{\releaseurl/blob/\proofcommit/RealObjectives.pdf}{proof note}
also gives the details of generating the program and encoding its
requests.

A related statement, \leanfile{Solution}{short\_integral\_prices},
gives a single integer weighting of magnitude at most $(m+1)!$
per edge preserving all comparisons between subsets of edges.
Indeed, in the unit box impose equality on ties and maximize
a common margin in $[0,1]$ for all strict comparisons. Scaling
the given weights shows that a positive margin is feasible.
At an optimal vertex clear the determinant as in
Appendix~\ref{sec:machine}. There are $m+1$ variables, giving
the asserted bound. Proposition~\ref{prop:prices} constructs its
objective for the specified family $X$.

\paragraph{The combinatorial arguments.}
Table~\ref{tab:lean} lists selected modules in \texttt{TriangleFree}.
The file \leanfile{Manuscript}{Manuscript.lean} gives the terminal
bound of Theorem~\ref{thm:dual} and both assertions of
Lemma~\ref{lem:extension}. Some arguments differ in their details.
For instance, in Lemma~\ref{lem:reorient} we orient closed trails
directly, whereas the formal proof balances a matrix of signed incidences.

\begin{table}[!ht]
\centering
\small
\setlength{\tabcolsep}{4pt}
\renewcommand{\arraystretch}{1.04}
\begin{tabular}{@{}p{.357\linewidth}>{\raggedright\arraybackslash}p{.62\linewidth}@{}}
\toprule
Argument & Selected modules \\
\midrule
The system and its projection &
\lean{StarSystem}, \lean{FixedBudget}, \lean{Construct}\\
Visible components &
\lean{VisibleSpine}, \lean{VisibleThirteen}, \lean{StarVisible}, \lean{EarTwo}\\
Indecomposability and signs &
\lean{Splitting}, \lean{DoubleClosest}, \lean{DoubleRigid}, \lean{SignComplete}, \lean{NetExplore}\\
Choice of objective &
\lean{Separation}, \lean{Support}, \lean{ShiftCritical}\\
The parity certificate &
\lean{RationalCertificate}, \lean{DualSigned}, \lean{ProbePartition}\\
Exchange and deletion costs &
\lean{ShiftConformal}, \lean{OccupyExchange}, \lean{ForestRoot}, \lean{BranchTheorem}\\
Replacing a tree &
\lean{BookReduction}, \lean{BookTheorem}, \lean{ForwardTheorem}, \lean{ReferenceCredit}\\
Turns and individual charges &
\lean{TurnMotion}, \lean{MarkChain}, \lean{CompareTerminal}, \lean{MarkCreditOffer}\\
Transfers and their sum &
\lean{BrightOffer}, \lean{DarkLoss}, \lean{FoldComplete}, \lean{FoldExact}\\
Number of questions &
\lean{ReadSize}, \lean{ReadRegion}, \lean{CompareRecords}\\
Conditional agreements &
\lean{JointThrough}, \lean{JointFlow}, \lean{ProbeObservations}\\
Search and expansion &
\lean{LiveAlternate}, \lean{CertResolution}, \lean{DecodeFree}, \lean{CertBatchStack}, \lean{BoundedDual}\\
Recovery and iteration count &
\lean{Recovery}, \lean{Counting}, \lean{Uniform}, \lean{Factor}\\
Encoding and total calls &
\lean{BinaryTrace}, \lean{CountedOutput}, \lean{ExactOptimization}, \lean{QueryTime}\\
\bottomrule
\end{tabular}
\caption{Where to find the main arguments in the formalization.}
\label{tab:lean}
\end{table}
\FloatBarrier

\paragraph{Reproducing the verification.}
The \href{\PalomarURL}{Palomar entry} links to the
\href{\releaseurl/tree/\proofcommit}{sources} used for the verification.
With the pinned Lean~4.37.0 toolchain, run \texttt{python3 verify.py}
from the root of the repository. The verifier builds the proofs and
checks their axiom dependencies. The only permitted axioms are
\texttt{propext}, \texttt{Classical.choice} and \texttt{Quot.sound}.
The option \texttt{-{}-lp-only} restricts the check to the library
for linear feasibility and its tests.

\begin{thebibliography}{99}
\markboth{References}{References}
\small
\setlength{\itemsep}{0pt}
\bibitem{AMP}
A.~Adamaszek, M.~Mnich, and K.~Paluch.
\href{https://doi.org/10.4230/LIPIcs.ICALP.2018.9}{New approximation algorithms for $(1,2)$-TSP}.
In \emph{ICALP 2018}, LIPIcs 107, 9:1--9:14, 2018.

\bibitem{Berczi}
K.~B\'erczi.
\href{https://egres.elte.hu/tr/egres-12-02.pdf}{The triangle-free $2$-matching polytope of subcubic graphs}.
Technical Report TR-2012-02, Egerv\'ary Research Group, Budapest, 2012.

\bibitem{BGJA}
M.~Bosch-Calvo, F.~Grandoni, and A.~Jabal Ameli.
\href{https://doi.org/10.1007/s10107-026-02419-0}{A PTAS for triangle-free 2-matching}.
\emph{Mathematical Programming}, published online, 2026.

\bibitem{BGKN}
M.~Bosch-Calvo, F.~Grandoni, Y.~Kobayashi, and T.~Noguchi.
\href{https://doi.org/10.1007/978-3-032-28691-8_2}{A PTAS for weighted triangle-free 2-matching}.
In \emph{IPCO 2026}, LNCS 16588, 17--31, 2026.

\bibitem{Bouchet}
A.~Bouchet.
\href{https://doi.org/10.1007/BF02604639}{Greedy algorithm and symmetric matroids}.
\emph{Mathematical Programming} 38, 147--159, 1987.

\bibitem{BC}
A.~Bouchet and W.~H.~Cunningham.
\href{https://doi.org/10.1137/S0895480191222926}{Delta-matroids, jump systems, and bisubmodular polyhedra}.
\emph{SIAM Journal on Discrete Mathematics} 8(1), 17--32, 1995.

\bibitem{Chubanov}
S.~Chubanov.
\href{https://doi.org/10.1007/s10107-014-0823-8}{A polynomial projection algorithm for linear feasibility problems}.
\emph{Mathematical Programming} 153, 687--713, 2015.

\bibitem{CP}
G.~Cornu\'ejols and W.~R.~Pulleyblank.
\href{https://doi.org/10.1016/0012-365X(80)90002-3}{A matching problem with side conditions}.
\emph{Discrete Mathematics} 29(2), 135--159, 1980.

\bibitem{CSLib}
CSLib and CSLib Frontier contributors.
\href{https://github.com/leanprover/cslib/tree/563b555c8d96cd552e9943adf7bf560801c12603}{\emph{CSLib}} and
\href{https://github.com/cslib-community/cslib-frontier/tree/f18cfe4f675c142f9502e3cc33191ad2d4212ee0}{\emph{CSLib Frontier}}.
Lean libraries, revisions \texttt{563b555c} and \texttt{f18cfe4f}, 2026.

\bibitem{Cunningham}
W.~H.~Cunningham.
\href{https://doi.org/10.1007/s101070100256}{Matching, matroids, and extensions}.
\emph{Mathematical Programming} 91, 515--542, 2002.

\bibitem{DKS}
J.~A.~De Loera, S.~Kafer, and L.~Sanit\`a.
\href{https://doi.org/10.1137/21M1419994}{Pivot rules for circuit-augmentation algorithms in linear optimization}.
\emph{SIAM Journal on Optimization} 32(3), 2156--2179, 2022.

\bibitem{DP}
A.~Deza and S.~Pokutta.
\href{https://arxiv.org/pdf/2612.18537v2}{Tighter bounds for maximum-ratio augmentation}.
arXiv:2612.18537v2, 2026.

\bibitem{DressWenzel}
A.~W.~M.~Dress and W.~Wenzel.
\href{https://doi.org/10.1016/0893-9659(91)90075-7}{A greedy-algorithm
characterization of valuated $\Delta$-matroids}.
\emph{Applied Mathematics Letters} 4(6), 55--58, 1991.

\bibitem{EdmondsPaths}
J.~Edmonds.
\href{https://doi.org/10.4153/CJM-1965-045-4}{Paths, trees, and flowers}.
\emph{Canadian Journal of Mathematics} 17, 449--467, 1965.

\bibitem{EdmondsWeighted}
J.~Edmonds.
\href{https://doi.org/10.6028/jres.069B.013}{Maximum matching and a
polyhedron with 0,1-vertices}.
\emph{Journal of Research of the National Bureau of Standards,
Section B} 69B, 125--130, 1965.

\bibitem{FT}
A.~Frank and \'E.~Tardos.
\href{https://doi.org/10.1007/BF02579200}{An application of simultaneous Diophantine approximation in combinatorial optimization}.
\emph{Combinatorica} 7, 49--65, 1987.

\bibitem{GLS81}
M.~Gr\"otschel, L.~Lov\'asz, and A.~Schrijver.
\href{https://doi.org/10.1007/BF02579273}{The ellipsoid method and its consequences in combinatorial optimization}.
\emph{Combinatorica} 1, 169--197, 1981.
\href{https://doi.org/10.1007/BF02579139}{Corrigendum}, 4, 291--295, 1984.

\bibitem{GLS}
M.~Gr\"otschel, L.~Lov\'asz, and A.~Schrijver.
\href{https://doi.org/10.1007/978-3-642-78240-4}{\emph{Geometric Algorithms and Combinatorial Optimization}}.
Second edition, Springer, 1993.

\bibitem{Hall}
P.~Hall.
\href{https://doi.org/10.1112/jlms/s1-10.37.26}{On representatives of subsets}.
\emph{Journal of the London Mathematical Society} 10(1), 26--30, 1935.

\bibitem{Hartvigsen}
D.~Hartvigsen.
\href{https://david-hartvigsen.net/wp-content/uploads/2020/03/Thesis1.pdf}{\emph{Extensions of Matching Theory}}.
Ph.D. thesis, Carnegie Mellon University, 1984. See p.~30 and Chapter~3.

\bibitem{HartvigsenFactors}
D.~Hartvigsen.
\href{https://doi.org/10.1002/jgt.23089}{Finding triangle-free 2-factors in general graphs}.
\emph{Journal of Graph Theory} 106(3), 581--662, 2024.

\bibitem{HL07}
D.~Hartvigsen and Y.~Li.
\href{https://doi.org/10.1007/978-3-540-72792-7_4}{Triangle-free simple $2$-matchings in subcubic graphs (extended abstract)}.
In \emph{Integer Programming and Combinatorial Optimization}, LNCS 4513, 43--52, 2007.

\bibitem{HL}
D.~Hartvigsen and Y.~Li.
\href{https://doi.org/10.1007/s10107-012-0516-0}{Polyhedron of triangle-free simple 2-matchings in subcubic graphs}.
\emph{Mathematical Programming} 138, 43--82, 2013.

\bibitem{KKR}
A.~Kazda, V.~Kolmogorov, and M.~Rol\'{\i}nek.
\href{https://doi.org/10.1137/1.9781611974782.20}{Even delta-matroids and
the complexity of planar Boolean CSPs}.
In \emph{Proceedings of the 28th Annual ACM--SIAM Symposium on Discrete
Algorithms}, 307--326, 2017.
Full version \href{https://arxiv.org/abs/1602.03124}{arXiv:1602.03124}.

\bibitem{Khachiyan}
L.~G.~Khachiyan.
\href{https://www.mathnet.ru/eng/dan42319}{A polynomial algorithm in linear programming}.
\emph{Doklady Akademii Nauk SSSR} 244(5), 1093--1096, 1979.
English translation, \emph{Soviet Mathematics Doklady} 20, 191--194, 1979.

\bibitem{Kobayashi10}
Y.~Kobayashi.
\href{https://doi.org/10.1016/j.disopt.2010.04.001}{A simple algorithm for finding a maximum triangle-free 2-matching in subcubic graphs}.
\emph{Discrete Optimization} 7(4), 197--202, 2010.

\bibitem{Kobayashi14}
Y.~Kobayashi.
\href{https://doi.org/10.1016/j.dam.2014.05.016}{Triangle-free 2-matchings
and $M$-concave functions on jump systems}.
\emph{Discrete Applied Mathematics} 175, 35--42, 2014.

\bibitem{Kobayashi}
Y.~Kobayashi.
\href{https://doi.org/10.1007/s10107-021-01661-y}{Weighted triangle-free 2-matching problem with edge-disjoint forbidden triangles}.
\emph{Mathematical Programming} 192, 675--702, 2022.

\bibitem{KMT}
Y.~Kobayashi, K.~Murota, and K.~Tanaka.
\href{https://doi.org/10.1137/060652841}{Operations on $M$-convex functions
on jump systems}.
\emph{SIAM Journal on Discrete Mathematics} 21(1), 107--129, 2007.
See also \href{https://www.keisu.t.u-tokyo.ac.jp/data/2006/METR06-13.pdf}{METR
2006-13}, Theorem~13.

\bibitem{KN}
Y.~Kobayashi and T.~Noguchi.
\href{https://doi.org/10.1137/1.9781611978315.22}{Validating a PTAS for triangle-free 2-matching via a simple decomposition theorem}.
In \emph{SOSA 2025}, 281--289, 2025.
Preprint \href{https://arxiv.org/abs/2410.17508}{arXiv:2410.17508}.

\bibitem{LPPS}
P.~Le Bodic, J.~W.~Pavelka, M.~E.~Pfetsch, and S.~Pokutta.
\href{https://doi.org/10.1016/j.disopt.2017.08.004}{Solving MIPs via scaling-based augmentation}.
\emph{Discrete Optimization} 27, 1--25, 2018.

\bibitem{MM}
M.~Mnich and T.~M\"omke.
\href{https://doi.org/10.1016/j.ejor.2017.09.036}{Improved integrality gap upper bounds for traveling salesperson problems with distances one and two}.
\emph{European Journal of Operational Research} 266(2), 436--457, 2018.

\bibitem{Lean}
T.~M\"omke.
\emph{Weighted triangle-free 2-matchings and 2-factors in Lean}.
\href{\releaseurl/tree/\proofcommit}{GitHub, version 2.0.0, commit \texttt{341f3b2}}, 2026.
\href{\PalomarURL}{Palomar, \texttt{PALOMAR-2026-12-19-000131}, version~2}.
Zenodo, \href{https://doi.org/10.5281/zenodo.25293607}{doi:10.5281/zenodo.25293607}.

\bibitem{Murota97}
K.~Murota.
\href{https://doi.org/10.15807/jorsj.40.565}{Characterizing a valuated
delta-matroid as a family of delta-matroids}.
\emph{Journal of the Operations Research Society of Japan} 40(4),
565--578, 1997.

\bibitem{Murota06}
K.~Murota.
\href{https://doi.org/10.1137/040618710}{$M$-convex functions on jump systems: A general framework for minsquare graph factor problem}.
\emph{SIAM Journal on Discrete Mathematics} 20(1), 213--226, 2006.

\bibitem{Paluch}
K.~Paluch.
\href{https://arxiv.org/abs/2311.13590v9}{Triangle-free 2-matchings}.
arXiv:2311.13590v9, 2025. First version, 2023.

\bibitem{PW}
K.~Paluch and M.~Wasylkiewicz.
\href{https://doi.org/10.1016/j.ipl.2021.106146}{A simple combinatorial algorithm for restricted 2-matchings in subcubic graphs via half-edges}.
\emph{Information Processing Letters} 171, 106146, 2021.

\bibitem{PY}
C.~H.~Papadimitriou and M.~Yannakakis.
\href{https://doi.org/10.1287/moor.18.1.1}{The traveling salesman problem with distances one and two}.
\emph{Mathematics of Operations Research} 18(1), 1--11, 1993.

\bibitem{Rincon}
F.~Rinc\'on.
\href{https://doi.org/10.1016/j.jcta.2011.08.001}{Isotropical linear
spaces and valuated Delta-matroids}.
\emph{Journal of Combinatorial Theory, Series A} 119(1), 14--32, 2012.

\bibitem{Schrijver}
A.~Schrijver.
\emph{Theory of Linear and Integer Programming}.
Wiley, 1986. See Chapters~3, 7, 10 and~13.

\bibitem{SW}
A.~S.~Schulz and R.~Weismantel.
\href{https://doi.org/10.1287/moor.27.4.681.305}{The complexity of generic primal algorithms for solving general integer programs}.
\emph{Mathematics of Operations Research} 27(4), 681--692, 2002.

\bibitem{SWZ}
A.~S.~Schulz, R.~Weismantel, and G.~M.~Ziegler.
\href{https://doi.org/10.1007/3-540-60313-1_164}{0/1-integer programming: Optimization and augmentation are equivalent}.
In \emph{ESA 1995}, LNCS 979, 473--483, 1995.

\bibitem{SA}
H.~D.~Sherali and W.~P.~Adams.
\href{https://doi.org/10.1137/0403036}{A hierarchy of relaxations between the continuous and convex hull representations for zero-one programming problems}.
\emph{SIAM Journal on Discrete Mathematics} 3(3), 411--430, 1990.

\bibitem{VB}
E.~Vercesi and A.~Buchanan.
\href{https://doi.org/10.1287/ijoo.2025.0078}{The Dantzig--Fulkerson--Johnson TSP formulation is easy to solve for few subtour constraints}.
\emph{INFORMS Journal on Optimization}, published online September~25, 2026.

\bibitem{Vornberger}
O.~Vornberger.
Easy and hard cycle covers.
Preprint, Universit\"at Paderborn, 1980.

\bibitem{WenzelPfaffian}
W.~Wenzel.
\href{https://doi.org/10.1016/0012-365X(93)90494-E}{Pfaffian forms and
$\Delta$-matroids}.
\emph{Discrete Mathematics} 115, 253--266, 1993.
\end{thebibliography}
\end{document}